\documentclass[10pt,letterpaper]{article}
\usepackage[T1]{fontenc}
\usepackage[utf8]{inputenc}

\usepackage[letterpaper,hmargin=.60in,top=.68in,bottom=.62in,headheight=12pt,headsep=12pt]{geometry}
\usepackage{amsmath,amssymb,amsthm,mathtools}
\usepackage{booktabs,array,tabularx,float,caption,graphicx,xcolor}
\definecolor{Ink}{HTML}{163247}
\definecolor{RefBlue}{HTML}{174F82}
\usepackage{tikz}
\usetikzlibrary{arrows.meta}

\usepackage{url}
\usepackage[hyperfootnotes=false,unicode,colorlinks=true,linkcolor=RefBlue,citecolor=RefBlue,urlcolor=RefBlue,filecolor=RefBlue,
  pdfauthor={Zhiyi Wang, Xiaorui Xue, Xiaoxing Liu},pdftitle={Memory Lower Bounds for Reversible Monitors via Binary Test Trees},
  pdfdisplaydoctitle=true,bookmarksnumbered=true]{hyperref}
\makeatletter
\renewcommand*{\@cite}[2]{\textcolor{RefBlue}{[{#1\if@tempswa , #2\fi}]}}
\makeatother
\makeatletter
\renewcommand{\paragraph}{\@startsection{paragraph}{4}{\z@}%
  {1.7ex plus .35ex minus .15ex}{-.7em}{\normalfont\normalsize\bfseries}}
\renewcommand{\subsection}{\@startsection{subsection}{2}{\z@}%
  {-2.2ex plus -.35ex minus -.2ex}{.83ex plus .2ex}{\normalfont\normalsize\itshape}}
\renewcommand{\section}{\@startsection{section}{1}{\z@}%
  {-2.9ex plus -.5ex minus -.25ex}{1.2ex plus .2ex}{\centering\normalfont\large\mdseries}}
\newcommand{\reserveblock}[1]{\par\ifdim\pagegoal<\maxdimen
  \ifdim\dimexpr\pagegoal-\pagetotal\relax<#1\relax\newpage\fi\fi}
\newcommand{\printtitle}{\@title}
\newcommand{\printauthors}{\@author}
\makeatother
\AtBeginDocument{%
  \setlength{\abovedisplayskip}{5pt plus 2pt minus 1pt}%
  \setlength{\belowdisplayskip}{5pt plus 2pt minus 1pt}%
  \setlength{\belowdisplayshortskip}{4pt plus 1pt minus 1pt}%
  \setlength{\jot}{2pt}}
\newcommand{\tr}{\operatorname{tr}}
\newcommand{\eps}{\varepsilon}
\newcommand{\pos}[1]{(#1)_+}

\newtheorem{theorem}{Theorem}
\newtheorem{lemma}[theorem]{Lemma}
\newtheorem{proposition}[theorem]{Proposition}
\theoremstyle{definition}
\newtheorem{definition}[theorem]{Definition}
\title{Memory Lower Bounds for Reversible Monitors\\via Binary Test Trees}
\author{Zhiyi Wang\textsuperscript{1,3,*}, Xiaorui Xue\textsuperscript{1,3}, and Xiaoxing Liu\textsuperscript{1,2,3}}
\makeatletter
\def\ps@paper{\def\@oddhead{\footnotesize Z. WANG, X. XUE, AND X. LIU: MEMORY LOWER BOUNDS FOR REVERSIBLE MONITORS\hfil\thepage}%
\let\@evenhead\@oddhead\let\@oddfoot\@empty\let\@evenfoot\@empty}
\renewcommand{\@seccntformat}[1]{\csname the#1\endcsname.\enspace}
\makeatother

\newcommand{\authornotes}{\begingroup
\renewcommand{\thefootnote}{}\footnotetext{\hspace*{-1.8em}
\textsuperscript{1}School of Cyber Science and Engineering, Southeast University.\\
\textsuperscript{2}School of Economics and Management, Southeast University.\\
\textsuperscript{3}Laboratory of Philosophy and Social Sciences at Universities in Jiangsu Province-Fintech and Big Data Laboratory of Southeast University.\\
All affiliations share the address 2 Southeast University Road, Jiangning District, Nanjing 211189, China.\\
\textsuperscript{*}Corresponding author: Zhiyi Wang (\href{mailto:wangzhiyi924@gmail.com}{wangzhiyi924@gmail.com}).\\
Xiaoxing Liu acknowledges financial support from the Major Program of the National Social Science Fund of China (Grant No.~24\&ZD117).}\endgroup}
\date{}
\hypersetup{bookmarksdepth=2}

\begin{document}

\lefthyphenmin=2\relax
\righthyphenmin=3\relax
\pdfbookmark[1]{Title and abstract}{titlepage}
\begin{center}
{\fontsize{21}{24}\selectfont\printtitle\par}
\vspace{10pt}
{\large\printauthors\par}
\end{center}
\authornotes
\vspace{12pt}
\begin{center}\textbf{Abstract}\end{center}
\begin{list}{}{\setlength{\leftmargin}{18pt}\setlength{\rightmargin}{18pt}
  \setlength{\listparindent}{1.4em}}
\item\relax\small\hspace*{1.4em}
A reversible monitor processes a word by unitary updates and reports a Boolean answer after the final letter. Under an average error constraint, the monitor may concentrate errors on rare words. We derive a lower bound on its private memory dimension by aggregating individual test errors over a binary tree using a log-determinant potential. For finite Boolean tasks at fixed width, the certified error threshold is at most $4(2\ln 2-1)$ times the pathwise threshold for ordinary trees and at most twice the pathwise threshold when rank tests permit a discounted root. Both factors are sharp. At fixed error, tree certificates improve the certified memory bound by at most two bits. Indexed access attains this gain, and imposing a common encoding for all addresses yields stronger bounds. For nine-step strong-until monitoring under uniform inputs at $5.5$ parts per million, the minimum dimension is $17$. Discounted tree tests and local checks on every proper subset of the seven internal steps admit a common table of word probabilities and terminal ranks at dimension $16$ when each check chooses its own states and operators. Two checks that each link one accepting update across all seven steps exclude this dimension.
\end{list}
\begin{center}\small\textbf{Keywords}\end{center}
\noindent\hspace*{30pt}{\small Reversible computation, quantitative verification, memory lower bounds.}

\section{Introduction}
A monitor for a finite trace reads one input letter at a time and reports whether the trace satisfies a specification. For the strong-until formula $p_1\,\mathrm U\,p_2$, a conventional monitor can merge all histories with the same settled answer. A reversible monitor applies a unitary update for each time step and input letter. Such an update preserves inner products, so histories that lead to distinct private states remain distinct under a common continuation.

An average error budget changes the memory problem. A monitor may encode histories in nonorthogonal states and concentrate errors on rare words. To prove a memory lower bound, one must therefore relate the distinguishability of many histories to a single constraint on their average error. This relation depends on how often a proof uses each input word and on which states and measurements the proof requires different tests to share.

\paragraph{A nine-step example.}
Consider independent uniform valuations of $p_1,p_2$, a public clock, and a single binary measurement after nine steps. Set the average error budget to $5.5$ parts per million (ppm). A four-bit memory has dimension at most $16$. The minimum dimension with probabilistic output is $17$, so the exact memory cost is five bits. Table~\ref{tab:intro} compares the physical optimum with the conclusion of local verification.

\begin{table}[htbp]
\caption{Nine-step strong-until monitoring at $5.5$ ppm. The rank split in the last row belongs to a relaxed error table.}\label{tab:intro}
\centering\small
\begin{tabular}{@{}p{.25\linewidth}p{.38\linewidth}p{.30\linewidth}@{}}
\toprule
Question & Evidence & Conclusion\\\midrule
Dimension lower bound & Constraints shared by all updates of a single program & Every implementation has dimension at least $17$.\\
Achievability & Explicit unitary program & Dimension $17$ suffices.\\
Certificate strength & Discounted trees and checks omitting at least one internal step & A table with ranks $8+8$ passes every check.\\
\bottomrule
\end{tabular}
\end{table}

The last row of Table~\ref{tab:intro} illustrates the role of shared states and operators. The checks use the same wordwise output probabilities and terminal ranks, but each check chooses its own realization. Under this convention, the same table passes every check that enforces all updates at any six of the seven internal steps. By contrast, two checks that each enforce one accepting update at every internal step exclude dimension $16$ (Section~\ref{spec}).

\paragraph{From continuations to dimension bounds.}
After eight waiting letters and after seven waits followed by acceptance, an accepting final letter produces the same answer. A rejecting letter distinguishes these histories. A verifier can use both continuations by conjugating the terminal measurement with the unitary for a known suffix and its replacement. This conjugation defines a test on the final state of the one-pass monitor. Each test incurs the error of the word obtained by substitution, and the same word can occur in several tests.

\paragraph{Main contributions.}
We compare the memory requirements of reversible monitors with the lower bounds certified from the resulting tests.
\begin{itemize}
\item We establish a dimension inequality for a common binary test tree and determine the optimal linear loss coefficient over realizable programs (Section~\ref{sec:tree}). We also optimize the distribution of suffix probes for a fixed tree recognizing the substring $11$ (Section~\ref{sec:route}).
\item We quantify the gain from combining paths in a common tree. At fixed width, we prove sharp multiplicative bounds on the certified error thresholds. At fixed error, we prove a sharp two-bit bound on the increase in certified memory (Section~\ref{sec:added}). For the 32-step substring task, the tree certificates determine the exact cost of 23 bits throughout the interval from 13 to 17 ppm, while the optimized pathwise rules admit a 22-bit table (Theorem~\ref{uniform}).
\item We identify two forms of consistency that yield stronger bounds. Indexed access requires one encoding for all addresses at a single cut. For strong until, we separate the optimal program error from the pathwise threshold and determine how many update constraints a local check must connect in the nine-step examples (Section~\ref{spec}).
\end{itemize}

\section{Model and Verification Objectives}\label{sec:model}
Let $\Sigma$ be a finite alphabet, $g:\Sigma^n\to\{0,1\}$ a Boolean specification, and $P$ a probability distribution on input words. A monitor of width $W$ starts in a fixed density operator $\rho_\varnothing$ on a common $W$-dimensional space. At step $t$ it reads $x_t$ and applies a unitary $U_{t,x_t}$. The clock and the current letter are public. The memory budget includes all private information retained between steps. The monitor restores any temporary workspace outside this space within the update and leaves the input letter unchanged.

For a word $x$, let $U_x=U_{n,x_n}\cdots U_{1,x_1}$ and $\rho_x=U_x\rho_\varnothing U_x^\dagger$. The final binary POVM $(M_0,M_1)$ is the only measurement. We write
\[
  e_x=\tr(M_{1-g(x)}\rho_x),\qquad
  \mathcal E=\left\{e\in[0,1]^{|\Sigma|^n}:\sum_x P(x)e_x\le\eps\right\}.
\]
We assume $W\ge1$. The memory cost is $\lceil\log_2 W\rceil$ bits. Both models permit arbitrary unitary updates. Model Q allows a probabilistic output. Model D requires a deterministic output on each word, so $e_x\in\{0,1\}$. The error criterion concerns classical input words.

\paragraph{Verification objectives.}
For a fixed task, input distribution, access policy, error budget, output model and width, we distinguish three certificate types.
\begin{description}
\item[Exclusion (\texttt{EXCLUDE}).] A dimension lower bound rules out every implementation of width at most $W$ under the specified assumptions.
\item[Realization (\texttt{REAL}).] An explicit program of width at most $W$ certifies feasibility. A permutation program with deterministic readout applies to both models.
\item[Certificate ceiling (\texttt{CEILING}).] An upper bound on the strength of a specified proof system shows that the system admits width $W$. The witness specifies a common error table subject to the constraints of that system.
\end{description}
The checker returns \texttt{UNKNOWN} for any question left unresolved by missing evidence, a failed check or a gap between the bit bounds. On supported instances it verifies finite arithmetic conditions. The mathematical reductions, the interpretation of the source and the specification of the verification query form the trusted assumptions.

\paragraph{Reductions and input assumptions.}
For a lower bound we may take a pure initial state. Some pure component of any initial mixture has average error at most that of the mixture. A deterministic output is preserved on every component of positive weight. In Q, optimizing the binary readout for the full input distribution also permits a projective measurement~\cite{hel}. These reductions preserve the optimum, although they may change the output probabilities on individual words.

The comparison of certificate systems and the linear summaries in Appendix~\ref{app:signed} allow arbitrary fixed input distributions. The construction below uses independent letters with full support and a single public vertex per layer. Section~\ref{spec} specifies additional assumptions for strong until. Appendix~\ref{forward} extends the local comparison method to a public graph.

\section{Technical Overview and Construction}\label{sec:overview}
The same selected histories yield upper and lower bounds on memory. Their number determines the width of a permutation implementation. Their distinguishing continuations define binary tests on the private space of any monitor for the task.

\paragraph{Selected histories.}
At depth $t$, two prefixes belong to the same residual class if they give identical answers on every suffix of length $n-t$. A letter may encode a valuation of several propositions read together. Starting with the empty prefix, we select histories recursively. For each child class we choose an incoming letter that maximizes the number of selected parent prefixes extending to that class. We break ties first by incoming probability mass and then by letter index. Retaining all extensions along the chosen letter in each class gives the next layer. We denote the final set of selected words by $C$.

A slot is a basis state of the permutation implementation. We allocate one slot for each selected prefix in a class. For each fixed letter, the number of incoming slots at a child class is at most the number allocated there, by the maximizing choice of letter. We inject the incoming slots into the child slots and extend each partial injection to a permutation on a space of the maximum layer size. Since extending all selected prefixes by a fixed letter preserves their number, the selected layer sizes are nondecreasing. The required width is therefore $|C|$. Reading the final class label gives the correct answer on every word, including words outside $C$. The lower-bound argument may assign zero weight to some selected leaves.

\paragraph{One tree for all codewords.}
The root tests the terminal answer. Knowing a child class determines the entering letter chosen during selection. For its possible parent classes $S$, each suffix specifies a column of Boolean answers on $S$. We identify columns that differ by global complementation and choose a separating list of nonconstant columns. Such a list exists because distinct residual classes have distinct rows. For each column the verifier samples a representative suffix and corrects for complementation. The implementation uses a shortest separating list in a fixed order, continuing through the list even if a row has already been identified. A singleton requires no test.

The \emph{ideal transcript} follows the correct answer at each node. Recursion on the identified parent recovers the entire codeword, so distinct words reach distinct ideal leaves. Inconsistent transcripts may reach unused leaves. A random tape sampled independently of the word specifies all suffix choices in advance. For each fixed tape, all histories reaching a node face the same test, even when several columns refer to the same cut.

\begin{lemma}[Suffix replacement]\label{lem:replace}
Suppose the ideal transcript has identified the suffix $s$ of $x=x_{1:t}s$. Let $z$ be a replacement of the same length, and write $U_s,U_z$ for the corresponding products of updates at steps $t+1,\ldots,n$. With $A=U_zU_s^\dagger$, the test obtained by conjugating the oriented final effect $M$ to $A^\dagger M A$ has error $e_y$ on the original state $\rho_x$, where $y=x_{1:t}z$.
\end{lemma}
\begin{proof}
The operator $U_s^\dagger$ restores the state at cut $t$, and $U_z$ maps that state to $\rho_y$ under conjugation. Thus $\tr(A^\dagger M A\rho_x)=\tr(M\rho_y)$. The known orientation of the column identifies the corresponding wrong-answer effect.
\end{proof}

For occurrence $j$ on the ideal path of $x$, let $q_{xj}(y)$ be the probability of testing word $y$. The matrix $B_{xy}=\sum_j q_{xj}(y)$ counts terminal identity probes and repeated tests with multiplicity. The expected sum of individual errors on the undisturbed state is $(Be)_x$.

\paragraph{Role of the access model.}
The common private space makes the comparison possible. If a public terminal vertex reveals the last letter, a one-step identity task needs only one private dimension. Two perfectly distinguishable leaves on a common private space require two dimensions. Similarly, transferring the private state to a departing input letter would invalidate the unitary cancellation in Lemma~\ref{lem:replace}. For a distribution with incomplete support, a verifier must either restrict probes to supported words or allow error up to one on words of zero probability.

\paragraph{Three levels of consistency.}
A pathwise certificate lower-bounds the success of sequential tests using only the errors along one path. The tree inequality instead assigns a trace potential to every node. Each split bounds the sum of its two child potentials by the parent potential, so the contributions of all leaves can be combined before estimating the dimension. A physical implementation imposes further constraints. All queries at one cut act on the same encoding, and a single update must transport every prefix state and suffix test for a given time and letter. The indexed-access and strong-until examples distinguish these two requirements.

\section{A Dimension Inequality for Binary Test Trees}\label{sec:tree}
For a binary test, the wrong-answer effects on the two ideal branches are complementary operators $E$ and $I-E$. For each selected word $x$, let $C_x$ be the sum of the wrong-answer effects along its ideal path and let $L_x=\tr\rho_x C_x$. Thus $L_x$ measures the cumulative loss evaluated on the original state. Define $d=2\ln 2-1$ and
\[
 f(t)=\frac{t-1+2\ln(2/(1+t))}{d}\quad(0\le t\le1),\qquad f(t)=0\quad(t>1).
\]
\begin{theorem}[Tree dimension]\label{tree}
Consider a finite binary test tree on a common $W$-dimensional space. Assign arbitrary density operators $\rho_x$ to distinct ideal leaves. Then $W\ge\sum_x f(L_x)$. For the monitor construction of Section~\ref{sec:overview}, averaging over the random tape gives $W\ge\sum_x f((Be)_x)$.
\end{theorem}
The proof uses a log-determinant estimate that relates the interaction of two positive operators to their minimum binary discrimination cost. The operators may fail to commute even when both have rank one.
\begin{lemma}\label{det}
Let $A,B\succeq0$ satisfy $\|A-B\|_{\rm op}\le1$.
Put $T=A+B$ and $R=(I+T)^{-1}$. Then
\[
 2\ln\frac{\det(I+A)\det(I+B)}{\det(I+T)}
 \le 2\tr ABR
 \le\min_{0\preceq P\preceq I}\tr(PA+(I-P)B).
\]
\end{lemma}
\begin{proof}
Set $X=A(I+A)^{-1}$, $Y=B(I+B)^{-1}$ and $D=A-B$.
The eigenvalues of $XY$ are those of $X^{1/2}YX^{1/2}$, in $[0,1)$.
Since $(I+A)(I-XY)(I+B)=I+T$, the scalar bound
$-\ln(1-u)\le (1-u)^{-1}-1$ gives
\[
 -\ln\det(I-XY)\le\tr((I+B)R(I+A)-I)=\tr ABR.
\]
For each unit eigenvector $v$ of $D$ with eigenvalue $s$, inverse order
applied to $I+T+\delta I\succeq I\pm D+\delta I$ with the sign of $s$
and $\delta\downarrow0$ gives $v^*Rv\le1/(1+|s|)$.
Thus $\tr(I-D^2)R\le\tr(I-|D|)$ since $|s|\le1$.
Since $AB-BA=AT-TA$ and $TR=RT$, $\tr ABR=\tr BAR$.
Consequently
\[
 4\tr ABR=\tr(T^2-D^2)R\le\tr(T-|D|).
\]
The minimum is half this last trace, by taking the negative spectral
projection of $D$. Scalars $A=1$ and $B\downarrow0$ force the factor two.
\end{proof}
\begin{proof}[Theorem~\ref{tree}]
For $X\preceq I$ set $\Phi(X)=\tr\phi(X)$ where $\phi(x)=0$ for $x\le0$ and $\phi(x)=-x-2\ln(1-x/2)$ otherwise. Spectral alignment followed by scalar maximization gives
\[
 \Phi(X)=\max_{A\succeq0}\{\tr AX-H(A)\},\qquad H(A)=2\tr(A-\ln(I+A)).
\]
The optimizer has eigenvalues $x_+/(2-x_+)$ and is a contraction. Let $A$ and $B$ be the respective optimizers for $X-E$ and $X-I+E$. Since both are positive contractions, $\|A-B\|_{\rm op}\le1$. Lemma~\ref{det} bounds $H(A+B)-H(A)-H(B)$ by their test cost. Consequently
\[
 \Phi(X-E)+\Phi(X-I+E)\le\tr(A+B)X-H(A+B)\le\Phi(X).
\]
The variational formula allows any positive semidefinite matrix, so $A+B$ is admissible even when it exceeds the identity. At the root we set $X=I$. Along each edge we subtract the wrong-answer effect of that branch. Summing the inequalities over internal nodes cancels the intermediate potentials. The root contributes $\Phi(I)=Wd$ and the leaf of $x$ contributes $\Phi(I-C_x)=d\,\tr f(C_x)$. All other leaf contributions are nonnegative. In an eigenbasis of $C_x$, Jensen's inequality gives
\[
 W\ge\sum_x\tr f(C_x)\ge\sum_x\tr(\rho_x f(C_x))\ge\sum_x f(L_x).
\]
The argument includes trees of variable depth and a tree consisting of a single leaf. Averaging over the common tape and applying convexity to each $L_x$ gives the program bound, with arbitrary dependence among the tests.

\end{proof}

\subsection{Sharpness of the loss coefficient}
The coefficient $1/d$ is approximately $2.589$. We prove optimality over scalar leaf bounds by constructing a sequence of realizable monitors. The argument applies independently of the potential used to derive a candidate bound.

\begin{theorem}[Program sharpness]\label{sharp}
Let $g$ be real with $g(0)=1$ and $\sum_x g(L_x)\le W$ for every common binary program tree with deterministic probes. Then
$c=\limsup_{u\downarrow0}(1-g(u))/u\ge1/d$.
If $c$ is finite, $g(t)\le cd f(t)$ for $0\le t\le1$.
Hence $f$ is pointwise greatest there among rules attaining the best initial coefficient. Uniformly over all finite leaf counts $N$, the least coefficient in
$N-W\le c\sum L_x$ is $1/d$.
\end{theorem}
\begin{proof}
Write $F=df$. Its tangent at zero suffices for the linear bound.
We construct a tree with $m+2$ leaves in dimension $m+1$. The initial projection $P_0$ onto $e_0$ identifies the first leaf with zero loss. The continuing branch has cumulative error operator $C=P_0$. At each next test $j=1,\ldots,m$, the continuing branch has one active eigenvector of $C$ with eigenvalue $a=1-(j-1)h$ where $h=(1-t)/m$. Pair it with an unused zero-eigenvalue direction $e_j$. Project onto $(\sqrt p,\sqrt{1-p})$ in this plane, $p=h(1-a+h)/a\in[0,1]$.
By trace and determinant, $C+P_j$ has plane eigenvalues $a-h,1+h$. The eigenvector for $a-h$ becomes the next active direction. We assign the exiting leaf an eigenvector for the smaller eigenvalue of $C+I-P_j$ in this plane. Its total loss $b_j$ satisfies
\[
 b_j(1+a-b_j)=h(1-a+h),\qquad 0\le b_j\le h.
\]
The left side is increasing up to $h$ and at $h$ dominates the right side. The final leaf receives the last active eigenstate and has loss $t$.
For $h>0$ subtract $(1-a)/(1+a)$ from $b_j/h$. The difference equals
$((1+a)h+(1-a)b_j)/((1+a)(1+a-b_j))\in[0,2h]$.
Thus $\sum b_j\to\int_t^1(1-a)/(1+a)\,da=F(t)$.

One program realizes all these tests. It reads $n=m+1$ pairs one bit at a time and accepts exactly when every odd-position bit is zero. In the selected histories each even step chooses zero by a tie break (zero has probability $2/3$), while an odd one can merge both residuals. Thus $x_j=(00)^{n-j}(10)^j$ for $0\le j\le n$. Write $V_j e_0$ for leaf state $j$, $V_0=I$, with $V_j$ orthogonal. Every update on input zero is the identity. In pair $n-j+1$ the odd one gate is $V_{j-1}^*V_j$, so gates telescope on $x_j$. For $1\le j<n$ the even one gate $D_j$ satisfies $D_j^*e_0=V_j^*p_j$ where $P_j=p_jp_j^*$. Take $D_n=I$. Read out $P_0$. Once $(10)^j$ is known, substitute $01(00)^{j-1}$, which tests whether all earlier odd-position bits are zero. Its pullback is $V_jD_j^*P_0D_jV_j^*=P_j$. After exit the remaining prefix is forced. The earliest odd bit has a unique predecessor. Each gate depends only on the input bit and its position.

Hence $g(t)\le\sum_j(1-g(b_j))$. For any finite upper slope above the limsup use its linear inequality for every sufficiently small positive $b_j$ and equality at zero. Taking $t=0$ rules out $c<1/d$, even $-\infty$. Taking general $t<1$ and decreasing the upper slope proves the claim for finite $c$. At $t=1$ take $h=0$. This is a uniform statement. For example, at $N=2$ a common separating test already gives coefficient one: the only nontrivial width is one and the two scalar errors sum to one. The coefficient concerns the sum of path losses. The conversion from a source error budget to that sum depends on the probe distribution.
\end{proof}
\section{Dimension Certificates from Wordwise Error Bounds}\label{sec:load}
Assume $P(y)>0$ for every word used by a probe. Each column of $B$ records the expected multiplicity of one input word across the leaf tests. We assign weights to leaves and normalize the resulting load by the probability of that word. This accounts for the effect of reusing rare inputs.
For leaf weights $0\le a_x\le1$, define the load $c_y=\sum_x a_x B_{xy}$ and its maximum normalized value $\Gamma=\max_{y:P(y)>0} c_y/P(y)$. Since $\sum_x a_x(Be)_x=\sum_y c_y e_y\le\eps\Gamma$, the supporting line to $df$ at $(1-a_x)/(1+a_x)$ gives
\[
 dW\ge\sum_x(2\ln(1+a_x)-a_x)-\eps\Gamma .
\]
Alternatively $W\ge M f(\eps\Gamma/M)$ for $M=\sum a_x>0$, by the weighted Jensen inequality and $a_x\le1$. For $M=0$ the bound reduces to $W\ge0$. We certify logarithmic comparisons using $2\sum_{j<k}z^{2j+1}/(2j+1)$ with $z=(x-1)/(x+1)$ for $\ln x$, $1\le x\le2$. The missing positive tail is at most $2z^{2k+1}/((2k+1)(1-z^2))$.

\subsection{A 23-bit certificate for the 32-step R2 monitor}
R2 accepts a binary word exactly when $11$ occurs as a contiguous substring. Write $F_0=0,F_1=1,F_{j+2}=F_{j+1}+F_j$. The automaton has two safe states, denoted by $0$ and $1$, for prefixes avoiding $11$ and ending in the corresponding bit. State $0$ is also initial. The absorbing state $H$ records a hit, that is, an occurrence of $11$. Before the final merge their selected counts at $t$ are $F_{t+1},F_t,F_{t+1}-1$, by taking respectively letters $0,1,1$. At the end the safe states merge with chosen letter zero. Thus $M_n=2F_{n+1}-1$. Selected words either avoid $11$ and end in zero or remain all ones after the first hit.

The terminal probe tests the answer. Here $t$ counts letters before the edge being undone, so $\ell=n-t$ includes that edge.
\begin{itemize}
\item At a selected zero edge ($t\ge1$), the two possible parents are the safe states $0$ and $1$. Exactly $F_\ell$ suffixes distinguish them by starting with $1$ and avoiding $11$. For a fixed eligible safe prefix, the test occurs $2F_\ell-1$ times, once per selected continuation after the zero.
\item At an edge entering $H$ on letter $1$ ($t\ge2$), the possible parents are $1$ and $H$. The selected continuation is unique. The $F_{\ell+1}$ distinguishing suffixes start with $0$ and avoid $11$.
\end{itemize}
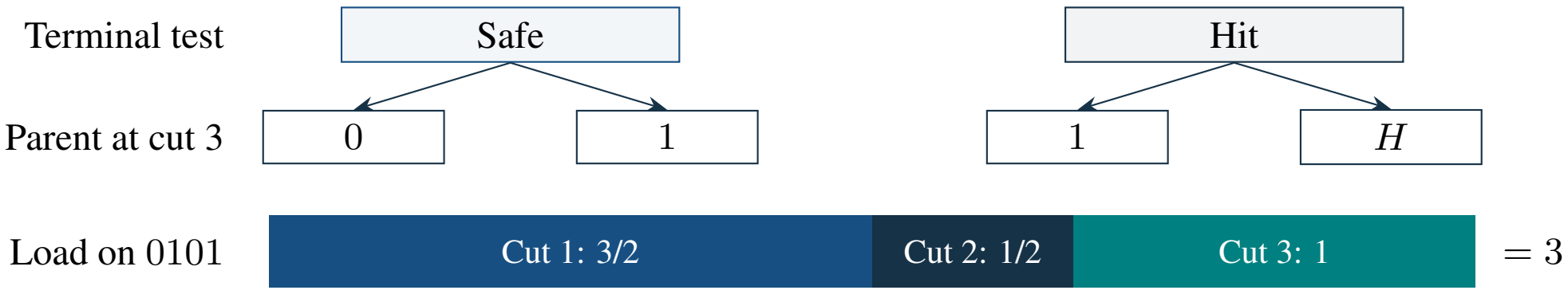
\begin{figure}[htbp]\centering
\begin{tikzpicture}[x=1cm,y=1cm,every node/.style={font=\small}]
\node[anchor=east] at (-.25,0) {Terminal test};
\node[draw=RefBlue,fill=RefBlue!5,minimum width=2.8cm] (a) at (2,0) {Safe};
\node[draw=Ink,fill=Ink!6,minimum width=2.8cm] (b) at (8,0) {Hit};
\node[anchor=east] at (-.25,-.85) {Parent at cut 3};
\foreach \source/\x/\state in {a/.7/0,a/3.3/1,b/6.7/1,b/9.3/H}{
\node[draw=Ink,minimum width=1.5cm] (child) at (\x,-.85) {$\state$};
\draw[-{Stealth},Ink] (\source.south) -- (child.north);}
\node[anchor=east] at (-.25,-1.8) {Load on $0101$};
\foreach \l/\r/\col/\txt in {0/5/RefBlue/{1: 3/2},5/6.667/Ink/{2: 1/2},6.667/10/teal/3: 1}{
\fill[\col] (\l,-2.10) rectangle (\r,-1.50);
\node[white,font=\footnotesize] at ({(\l+\r)/2},-1.8) {Cut \txt};}
\node[anchor=west] at (10.1,-1.8) {$=3$};
\end{tikzpicture}
\caption{Decoding and probe loads for R2 on four independent fair bits. The terminal test separates safe words from hits. The next test identifies the parent state at cut three. The word $0101$ lies outside the selected code, yet suffix substitutions at three cuts give it a total load of $3$.}\label{small}

\end{figure}
For a uniform source of length $n$, write $g=\Gamma/2^n$. We now set $n=32$ and $\eps=10^{-5}$. A source-conditional probe draws proportionally to the source suffix mass within its column. For uniform draws within each probe, we restrict the selected words to those containing at most fourteen ones. The checker counts completions by remaining length, residual and remaining allowance. At a zero edge with $w$ ones so far, charge the number of completions from safe zero in $\ell-1$ steps with allowance $14-w$, divided by $F_\ell$. At a hit edge charge $1/F_{\ell+1}$ only if $w+\ell\le14$. Both charges require the actual prefix and suffix to qualify. Each selected terminal word incurs one additional unit of load. Figure~\ref{small} illustrates why the maximum ranges over all actual words. The checker obtains $M=6\,787\,726$ and
\[
 g=\frac{825503454038880333637331}{32164986727493552928996}<26,\quad
 W\ge\left\lceil M f\left(\frac{26\cdot2^{32}}{10^5 M}\right)\right\rceil=4\,326\,058.
\]
Using the exact fraction gives the stronger lower bound $4\,352\,866$. Both bounds exceed $2^{22}$. The permutation realization uses $M_{32}=7\,049\,155<2^{23}$ dimensions, establishing an exact memory cost of 23 bits.

\section{Optimal Routing of Suffix Probes}\label{sec:route}
We minimize the maximum load by varying the distribution of distinguishing suffixes. We fix the full R2 code, the probe occurrences of Section~\ref{sec:load}, and unit leaf weights. The optimization retains every occurrence, including tests whose outcomes may be implied on a subcode. Each distribution must be compatible with a common tree.

\begin{theorem}[Balanced routing]\label{balance}
For fair R2 and $n\ge4$, fix the full code, probe occurrences and unit weights above. Over compatible suffix distributions, the least possible maximum load $g$ equals $\max_{\mathcal T} D(\mathcal T)/N(\mathcal T)$, where $\mathcal T$ ranges over rooted subtrees consisting of a node and all its descendants in the trie of $11$-free words, $N(\mathcal T)$ counts their leaves, and $D(\mathcal T)$ is the total demand confined to those leaves. It is computable with $O(n)$ rational operations. At $n=32$ it is $25\,003\,509/1\,346\,269$.
\end{theorem}
\begin{proof}
\par\smallskip\noindent\textit{Routing on the safe subtree.} At each safe trie node ending zero, place demand $2F_\ell-1$ on the cone of leaves reached via one if $t\ge1$. At each node ending one, place demand one on its zero cone if $t\ge2$. Give leaves ending zero one terminal unit. These are unavoidable demands, since every allowed replacement stays in the indicated cone. Count for each subtree its leaves $N$, total demand $S$ strictly inside (including leaf units), and least peak $p$ before its incoming demand. At a leaf $p=S$. Incorporating an incoming demand $b$ gives
\[
 p'=\max\{p,(S+b)/N\}.
\]
Then sum counts and augmented demands and take the larger augmented peak at the parent. Necessity follows from the child peaks and averaging. For sufficiency distribute $b$ in proportion to $p'-l_y$ over the existing loads $l_y$ in the child. These slacks sum to at least $b$. For $b=0$ do nothing. Subtrees depend only on remaining length and last bit. Thus the normalized allocation gives a common suffix law for every occurrence of a given test at a cut, without knowing the actual prefix. A leaf probability can be evaluated from the bottom up.

\par\smallskip\noindent\textit{Inputs containing $11$.}
A zero-edge probe can contribute only at the crossing of a unique occurrence of $11$, since its prefix and suffix both avoid $11$. A hit-edge probe requires an eligible hit prefix and a safe suffix starting with zero. It can contribute only immediately after the run of ones producing the first hit.
\begin{itemize}
\item If both types contribute, the run has length two. Replacing all bits through the first one of the run by zeros gives a safe word with the same suffixes and both loads at the same cuts.
\item For a zero-edge contribution alone, the same replacement suffices. For a hit-edge contribution alone, replace the prefix by zeros followed by one.
\item A terminal hit contribution excludes a hit-edge contribution. If a zero-edge contribution is also present, the crossing occurs at the last letter and the combined load is two.
\end{itemize}
The safe subtree beginning with $01$ has $F_{n-1}$ leaves, demand $2F_{n-1}-1$ and at least one terminal unit. Its maximum load is therefore at least two, which also covers the terminal case.
\end{proof}

\paragraph{Independent calculation of the maximum load.}
Below an edge leaving $l$ letters after bit $s$ there are $F_{l+2-s}$ leaves. At relative depth $i$ there are $F_{i+1-s}$ safe prefixes ending zero out of $F_{i+2-s}$. Count their two demands by the rules above and add the incoming demand and $F_{l+1-s}$ terminal charges. Maximizing these ratios recovers the theorem independently. At $n=32$, the subtree beginning with $01$ determines the optimum. Optimal routing reduces the maximum load from $31$ under uniform probes to approximately $18.57$.

\section{Limits of Sequential Decoding}\label{sec:seq}
For a fixed tree, sequential decoding bounds the probability of obtaining every ideal answer in order. We dilate each binary effect to a projection using a separate workspace initialized in a fixed pure state. The individual error of each projection is evaluated on the original input and the initial workspace states. The sequential success probability includes the disturbance from all preceding projections. The resulting decoded leaf effects compressed back to the input space sum to at most the identity. Thus the sum of successes is at most $W$. The quantum union bound~\cite{gao,ov} gives success at least $1-4t$ for total individual loss $t$. O'Donnell and Venkateswaran (OV)~\cite{ov} give the success bound
$h(t)=((1-t)_+/(1+t))^2$.
The quadratic bound applies for $0\le t\le1$ and extends by zero for $t>1$. The bound is convex on the nonnegative axis. Purification extends the bound to mixed inputs, and Jensen's inequality permits averaging the losses over tapes. The single-qubit alternating projections of~\cite[Sec.~3.6]{ov} establish sharpness of the coefficient four for sequential decoding.

For paths of length at least two, let $a$ denote the error of the first (terminal) test, $b$ the sum of the interior errors, and $c$ the error of the last test. The Khabbazi Oskouei--Mancini--Wilde (KMW) inequality~\cite{kmw} charges $(2+1/r)a+(2+r+1/r)b+(1+r)c$. Minimizing over $r>0$ gives
$2a+2b+c+2\sqrt{(a+b)(b+c)}$, including limiting endpoints. The error bound is exact for a single test and zero for the empty path. We allow per-leaf choice of the larger of OV and this optimized success bound, called the envelope. This gives a convex rule on the vector of individual losses. The fixed-probe comparison below applies these rules \emph{after} averaging each probe error. Averaging the nonlinear success bounds over tapes defines a different comparison.

A proof using only whole-word prices can optimize over all errors in
$\mathcal E=\{e\in[0,1]^{|\Sigma|^n}:P\cdot e\le\eps\}$.
A feasible vector gives an upper bound on the strength of the rule. If the individual success guarantees lie in $[0,1]$ and sum to at most $W$, their prior-weighted sum is bounded by the sum of the $W$ largest prior weights. For the fixed 32-step R2 tree at ten ppm, the OV/KMW envelope applied to tape-averaged losses admits width $2^{22}$ under source-conditional probing, even with individual word prices (Appendix~\ref{word}). Balanced probing excludes this width.
\subsection{Adaptive pathwise certificates}\label{sec:adaptive}
To distinguish a limitation of sequential inference from a limitation of a particular decoder, we allow arbitrary subcodes and adaptive trees of suffix probes. At an ideal transcript the proof may undo any common suffix, ask the monitor about any replacement of the same length and branch on its answer. It may restore a longer cut by prefixing the replacement with the needed known letters. Abandoned histories can be removed at the outset. Retained leaves must be distinct. A test can start from any cut with any common completion, including the empty suffix. A whole-space test may stop without a query.

\begin{definition}[Pathwise certificate system P]\label{def:path}
Each test occurrence may use a fresh projector, including repeated tests of the same word. For each leaf, a pathwise rule assigns a lower bound in $[0,1]$ on sequential success using only the list of individual undisturbed errors. The bound must hold for every finite-dimensional sequence of projections with those errors. A whole-space test bounds the sum of the success guarantees by $W$. For a prior on the leaves, the corresponding weighted sum is bounded by the sum of the $W$ largest prior weights.

A rank test fixes an output $y$ and begins with a compulsory test of that output on a chosen prefix code with a common completing suffix. Each selected history has ideal answer $y$. Further tests decode the history within this branch. The sum of decoded effects is bounded by the pulled-back terminal projection, so the capacity is its rank $r_y$, with the analogous bound for the $r_y$ largest prior weights. The two outputs may use different cuts, codes and trees.

A table passes P at width $W$ if a single error vector $e$ and one pair of nonnegative integer ranks $r_0+r_1=W$ satisfy all these inequalities. At budget $\eps$ we additionally require $e\in\mathcal E$.
\end{definition}
The rank bounds can be rounded up separately. The reduction to a single optimal projective readout uses binary discrimination on the two aggregated input classes~\cite{hel}. The scalar effect $.4I$ in dimension one illustrates why optimizing the average error can change the wordwise probabilities.

\paragraph{Optimal success bound for a single path.}
For undisturbed errors $z_i$, minimize $s_m$ from $a_0=s_0=1$ subject to
\[
\begin{pmatrix}1-z_i&a_i\\a_i&s_i\end{pmatrix}\succeq0,\qquad
\begin{pmatrix}z_i&a_{i-1}-a_i\\a_{i-1}-a_i&s_{i-1}-s_i\end{pmatrix}\succeq0.
\]
This optimization gives the exact minimum success probability when the individual errors are the only constraints. To prove necessity, purify the initial state $u=v_0$ and put $v_i=P_i v_{i-1}$. The blocks are real Gram matrices of $u,v_{i-1}$ projected onto the range and kernel of the success projector, with $a_i=\Re\langle u,v_i\rangle$ and $s_i=\|v_i\|^2$. Conversely realize the blocks on orthogonal real planes. The two direct-sum vectors have the Gram matrix of the existing pair $u,v_{i-1}$. An orthogonal map aligns the pairs and transports the first plane's projector. Reuse four real dimensions even at rank drops, leaving old tests fixed. This builds on the geometry of~\cite[Secs.~3.5--3.6]{ov}. Compactness gives attainment. The minimum is convex in the list by joint feasibility under mixing. Appendix~\ref{app:list} solves the list problem. Shared labels or geometry need separate arguments.

\subsection{A common error table for adaptive R2 tests}
In R2 put $e_x=z=\min(1,\eps 2^n/F_{n+2})$ on every word avoiding 11 and zero elsewhere. These errors meet the budget. A test costs $z$ exactly on its safe answer. On a path with $k$ such answers insert identity at every other position and alternate projections onto lines at angles $\pm\arcsin\sqrt z$ from the input~\cite[Sec.~3.6]{ov}. Any universal guarantee on the path is bounded above by
\[
 V(0)=1,\qquad V(k)=(1-z)(1-2z)^{2(k-1)}\quad(k>0).
\]
The same word-error table determines all the lists. The minimizing projector sequences may differ across paths because each pathwise rule uses only its own list. For fixed leaves and aligned tests, a rule applied after averaging over the public tape is also covered. Use an orthogonal direct sum of the adverse sequences, with input amplitudes scaled by square roots of tape masses. Both the single-test errors and success average exactly. Pad shorter paths by identities. There are only finitely many relevant charge patterns for a bounded tree. For changing leaf sets we allow averaging certificates after each tape is evaluated. The comparison concerns marginal error lists on ideal paths. A common physical realization imposes additional constraints on the states and projections across paths.

\paragraph{Optimization over selected histories.}
For any nonnegative nonincreasing reward $\psi(k)$ let $J_t(S,k)$ maximize the sum on any subset of length-$t$ prefixes reaching states in $S$ with $k$ previous charges. Here $t$ counts letters left before the next undo. We intersect $S$ with the set of reachable states at depth $t$. The empty set gives $J_t(\varnothing,k)=0$. For nonempty sets, the three alternatives are stopping, undoing a letter and splitting by a test. We take the maximum over the applicable expressions
\begin{align*}
 &\psi(k),\qquad J_{t-1}(T_b^{-1}S,k) \quad(t>0,\ b\text{ any letter}),\\
 &J_t(S\cap L,k+1)+J_t(S\setminus L,k)
 \quad (L\text{ any nontrivial charged column}).
\end{align*}
Here $L$ contains the states with charged output on one common length-$(n-t)$ suffix. Pull the final label back through each letter to generate all columns. A constant query can be dropped. By induction on $(t,|S|)$ every strategy is covered, including erasing letters before finding a unique state. Conversely a stop keeps one word, undoing attaches the same letter to all selected shorter words, and the children of a split have disjoint states so their optimal subcodes can be united. Thus the recurrence is exact for this reward. For $s$ states, a reduced path has at most $(n+1)(s-1)$ splits, giving $O(n^2 s2^s)$ rows before enumerating actions.

\begin{lemma}[Simultaneous optimality]\label{optimal}
Write $A_0=A_1=\psi$, $C_1=0,C_2=\psi$ as functions of $k$, and $X^+(k)=X(k+1)$. Put $A_t=A_{t-1}^++A_{t-2}$ for $t\ge2$ and $C_t=C_{t-1}+A_{t-2}^+$ for $t\ge3$. For R2, $n\ge2$, the optimal total is $(A_n^++C_n)(0)$, achieved on the selected tree. The best separate rank totals are $A_n^+(0)$ and $C_n(0)$.
\end{lemma}
\begin{proof}
We use $H$ for the hit state and concatenate state names to denote sets, so $01=\{0,1\}$ and $1H=\{1,H\}$. For $1\le t<n$ the possible nonconstant safe columns are $0$ and $01$ in set notation. For the pools needed here, in order $0,1,H,01,1H,01H$, the values are
\[
 A_t,\quad A_{t-1},\quad C_t,\quad A_{t+1},\quad C_{t+1},
 \quad A_t^++C_{t+1}.
\]
At $t=1$, we omit the unreachable state $H$. The six pools are closed under nonempty letter preimages and both children of each proper split. We optimize over subcodes already, so no separate $0H$ row is needed. Both sequences increase weakly with time and decrease weakly with charges. Using $T_0=(0,0,H)$ and $T_1=(1,H,H)$, singletons undo to $01,0,1H$ respectively (undoing zero from hit is weaker). Splitting $01$ gives $A_t^++A_{t-1}$ and undoing gives at most $A_t$. Splitting $1H$ gives $A_{t-1}^++C_t$, tied by undoing one. On all three states, splitting off $0$ gives the displayed value, splitting off $01$ gives $A_t^{++}+C_{t+1}$ and undoing gives $C_{t+1}$. These checks establish the table inductively for $t\ge2$.

At $n$ only the terminal split is available. Its children must undo or stop, giving $A_n^+$ and $C_n$, together at least the undo value $C_{n+1}$. These choices reproduce the selected tree. At an earlier root for the safe rank the largest pool is $01$, worth at most $A_n^+$ including the charge. For hit, a nonconstant column leaves at most $1H$, worth $C_n$. A constant hit suffix needs two positions, so even the entire pool is worth at most $A_{n-2}^++C_{n-1}=C_n$ for $n\ge3$. At $t=0$ one prefix suffices for the bound. Both optima are attained at the terminal cut.
\end{proof}

\begin{theorem}[Separation under adaptive decoding]\label{uniform}
For the 32-step R2 task with independent fair bits, the minimum private memory cost is 23 bits at every average error budget from 13 to 17 ppm. Throughout this interval, P admits an error table at width $2^{22}$, even with separate constraints on the two terminal ranks.
\end{theorem}
\begin{proof}
At 16 ppm Theorems~\ref{tree} and~\ref{balance} give $4\,279\,788>2^{22}$, and the permutation construction uses fewer than $2^{23}$ dimensions. At 17 ppm the prefix certificate of Appendix~\ref{prefix} gives $4\,213\,450>2^{22}$ on the same probes. We give leaves sharing their first fourteen bits one common tangent weight and bound the resulting loads on both safe and hit words. Unit weights give only $4\,138\,268$. At 13 ppm substitute $V$ into Lemma~\ref{optimal}. The ceilings for safe and hit are $2\,028\,248$ and $2\,161\,533$. Their sum $4\,189\,781$ is below $2^{22}$. Thus a common relaxed error vector and an integer rank split satisfy all the specified demands, including arbitrary priors. Extra rank can be allocated to either side. The table at 13 ppm remains admissible at every larger budget. The dimension exclusion at 17 ppm applies at every smaller budget. The intersection gives the full interval in the theorem.
\end{proof}
The 13--17 ppm comparison followed the initial experiment at ten ppm. At ten ppm, balanced routing with the OV bound gives $4\,474\,175$. On the original full tree, keep the terminal and last charge flags as well as the count and evaluate the per-leaf OV/KMW envelope at this witness. Its 13 ppm ceiling is $4\,073\,122$, for this fixed tree. The first ceiling concerns all admissible pathwise tests, whereas the second concerns the envelope on one fixed tree.

\paragraph{Verification of the pathwise ceiling.}
The verification query specifies the full monitor, alphabet order, horizon, uniform source, budget, width and rule. The witness gives a label, a budget-feasible rational $z$ and integer upper bounds in units of $10^{-24}$. The checker constructs its own masks and reachable sets. It checks the stop inequality by cross multiplication and every undo and split by integer comparison, including unchosen actions. The checker rejects missing dependencies and accepts non-tight bounds that satisfy every required inequality. This follows the local-certificate approach of~\cite{mdp} on a well-founded graph. The rank checker requires a row for each nonempty initial column side at every cut, including the root charge, and bounds it by the declared rank cap. Threshold counts independently check both optima. An inconclusive table establishes neither feasibility nor success of the competing calculus.

\begin{table}[htbp]\centering
\caption{Fair R2, 32 steps. Signed margins over $2^{22}$ for balanced lower bounds and two ceilings. A nonpositive rank margin blocks the path proof. At 17 ppm the prefix certificate has margin $+19\,146$ and establishes the 23-bit lower bound.}\label{prices}
{\small\setlength{\tabcolsep}{3.5pt}\begin{tabular}{rrrrrr}\toprule ppm & OV & Unit tree & Fixed cap & Rank cap & Bits\\\midrule
10 & +279871 & +1007310 & +426765 & +526745 & 23\\
11 & +79094 & +844671 & +236430 & +342356 & 23\\
12 & -113210 & +685728 & +53900 & +165368 & 23\\
13 & -297423 & +530408 & -121182 & -4523 & 23\\
14 & -473906 & +378640 & -289153 & -167608 & 23\\
15 & -643004 & +230354 & -450331 & -324166 & 23\\
16 & -805041 & +85484 & -605011 & -474465 & 23\\
17 & -960325 & -56036 & -753484 & -618761 & 23\\
\bottomrule\end{tabular}} \space
\end{table}
At budgets of order $M_n/(n2^n)$ the two proofs have distinct limiting fractions on R2 (Appendix~\ref{scale}). Fixed positive budgets eventually permit a constant answer.
\section{Sharp Comparisons between Path and Tree Certificates}\label{sec:added}
We compare three nested systems for arbitrary finite Boolean tasks with a single public vertex per time step. The input distribution may have incomplete support. We distinguish the error threshold at fixed width from the number of bits certified at fixed error.

\subsection{Error thresholds at fixed width}
System P uses the pathwise rules of Definition~\ref{def:path}. The additional constraint on repeated labels considered for R2 in Appendix~\ref{app:list} is separate. System F adds Theorem~\ref{tree} on the same trees, counting the root of each rank test once. System Dsc further allows any weight $\lambda\in[0,1]$ on the compulsory root. For a rank-$r$ test with $m\ge r$ leaves, the resulting capacity is $r+(m-r)f(\lambda)$ (Lemma~\ref{discount}).

For a system $S$, let $T_S$ be the infimum of $\sum_xP(x)e_x$ over tables $e\in[0,1]^{|\Sigma|^n}$ and integer rank splits passing every test of $S$ at width $W$. We call $T_S$ the \emph{certified error threshold}. An error budget strictly below $T_S$ excludes width $W$. In the proofs, the \emph{price} of a table refers to its probability-weighted error, with any normalization indicated explicitly.

\begin{theorem}[Sharp threshold comparison]\label{thm:price-limits}
For $d=2\ln 2-1$,
\[
 T_{\rm P}\le T_{\rm F}\le 4d T_{\rm P},\qquad
 T_{\rm F}\le T_{\rm Dsc}\le2T_{\rm P}.
\]
Both upper factors are sharp, even for power-of-two widths and binary product inputs.
\end{theorem}

\paragraph{Proof outline.}
The lower inequalities follow from nesting. For the first upper bound we transform a table passing P into one passing F.

We multiply each entry by $4d$ and truncate at one.
Independent extra projections preserve list feasibility.
At original path cost $t$, the ordinary tree reward is bounded by
$f(4dt)\le h(t)$. For a root of error $a$, remaining cost $b$
and minimum list success $s$, doubling suffices because
$1-f(2(\lambda a+b))\ge(1-f(\lambda))(1-s)$.
Appendix~\ref{proofprice} proves both scalar inequalities and sharpness.

\paragraph{Effect of discounting the root.}
Consider a uniformly random row in $\{1,2,3\}$. With probability $p=32$ ppm the query accepts every row (the wildcard). Otherwise it asks whether the row equals 1 or 2, each with probability $q=(1-p)/2$. With two dimensions per output, assigning error $1-\sqrt{2/3}$ to wildcard queries and zero elsewhere gives a table passing F with average error below $5.873$ ppm. A branch containing all three rows requires a further probe, so the corresponding path construction can project onto a line and then back. Discounting the rare root and applying Jensen's inequality gives a threshold of at least $qG^{-1}(G(p/q)/3)>10.666$ ppm, where $G(t)=2\ln(1+t)-t$ on $[0,1]$. At ten ppm the minimum cost is three bits.

\subsection{Certified memory at fixed error}
For a fixed task, distribution and error budget, let $b_S$ be the least integer $b\ge0$ for which $S$ admits a table at width $2^b$. Thus $S$ certifies a requirement of $b_S$ bits.
\begin{theorem}[Sharp additive comparison]\label{thm:bits-limits}
Over all such problems,
\[
 0\le b_{\rm F}-b_{\rm P}\le b_{\rm Dsc}-b_{\rm P}\le2,
 \qquad 0\le b_{\rm Dsc}-b_{\rm F}\le1.
\]
All three upper bounds are attained.
\end{theorem}

\paragraph{Proof outline.} Removing the compulsory root leaves a whole-space test. For root error $a$ and remaining loss $b$, for $\lambda>0$ the positive excess divided by $1-f(\lambda)$ is at most $h(b)+2h(a+b)$. Thus a table passing P at width $W$ with ranks $r_y$ passes Dsc with ranks $W+2r_y$ and width $4W$. From F the excess is bounded by $f(b)$, so ranks $W,W$ suffice. For 32 independent fair data bits followed by a uniform address, the task of returning the addressed bit at error $1/27$ has certified costs of 16 bits under P and 18 under F and Dsc (Appendix~\ref{app:bit-limits}).

\subsection{Extremal tasks and the common-encoding requirement}
At width $2^b$, $b\ge1$, Dsc accepts constant error $1/(b+1)$ on any task. Long transcripts contribute zero excess, while the number of short transcripts is bounded by prefix counting. For each system, the maximum certified error threshold over tasks and input distributions is $1/(b+2\log_2 b+O(1))$. For each system, uniform indexed access with sufficiently many data bits attains the extremal threshold. We query distinct random coordinates and average the sum of the two rank inequalities. Each queried word has the source marginal, so the convex bound also applies to nonuniform error tables.
At two percent error on 128 independent fair data bits with a uniform address, P certifies 38 bits, and F and Dsc certify 39. A program must encode the data before it receives the address. Any common encoding at the data cut needs at least 110 bits by entropy~\cite{nayak99} and 111 by a finite moment bound~\cite{akibue}
(Appendix~\ref{app:indexprice}).
\section{Exact Memory Bounds for Strong-Until Monitoring}\label{spec}
We interpret Uright02 from the SYNTCOMP finite-trace synthesis suite~\cite{sy} as a recognition problem. A word specifies a joint valuation of all propositions, including outputs, at each time step. This fixes the output sequence that a strategy would choose in the original synthesis game. We use fixed versions of the specification files and validate their manual interpretation on short traces.

The monitor observes the current step and the letter $p_1+2p_2$. While the answer is pending, letter $1$ preserves the pending state, letter $0$ triggers rejection, and letters $2$ and $3$ trigger acceptance. The first trigger determines the answer. The monitor rejects if the answer remains pending at the end of the input.

\subsection{Rank bounds from prefix completion}
For this section take $n\ge1$. Let $w_i,\rho_i,\alpha_i$ be the probabilities of wait, reject and accept on step $i$, independently across steps, with $0<w_i\le\min(\rho_i,\alpha_i)$. Put $C_k=\prod_{i=1}^k w_i$. Conditional on the pending state at cut $k$, let $h_k$ denote the smaller of the two final answer probabilities ($h_n=0$).
\begin{lemma}\label{cut}
In model D the minimum memory dimension is one if $\eps\ge h_0$. Otherwise the minimum is $2s$, where $s$ is the smallest index satisfying $C_sh_s\le\eps$. In Q both ranks of a projective readout optimal for the full input distribution are at least $k+1$ if $\eps<dC_kh_k$.
\end{lemma}
\begin{proof}
For D use the more likely constant when possible. Otherwise reserve pairs $(R_i,A_i)$ through $s$ and start in $R_s$. On an earlier trigger swap $R_s$ with the corresponding fresh slot of that step. At $s$ swap $R_s,A_s$ on acceptance or on waiting if guessing accept (break ties arbitrarily). All other operations are identity. Read the A slots. The error is $C_sh_s$.

For the lower bound, fix a pure initial state and one complementary projection pair, optimal on the entire input distribution in Q, extending the two orthogonal output supports in D. For each label $y$ use prefixes of $i$ waits and $k-i$ triggers of $y$, $0\le i\le k$. Sample the letter within each class conditionally, once per time step and class on a common tape. Complete so that pending gives $y$, sampling the conditional suffix. If $k>0$, replace with the opposite conditional suffix to isolate all-wait. Undo the last known trigger on the rest. At cuts $t=k-1,\ldots,1$ probe with an opposite trigger followed by an unconditioned tail. This isolates $i=t$ and leaves a known last trigger for the next undo. The resulting tree is a \emph{comb}. Each split isolates one history and continues on the remaining histories.

Completion supports are disjoint by suffix outcome from pending and prefix role. Each has density at most $1/(C_k h_k)$ against the source when $h_k>0$. An early probe has its first opposite trigger at $t+1\le k$ and its initial wait run identifies $i$. These supports are mutually disjoint and avoid completions. Each has density at most $1/C_{t+1}$. Thus the total expected original loss per side is at most $\eps/(C_kh_k)$. If rank is below $k+1$, in D every tape has at least one whole error, since perfect leaves are pairwise orthogonal in the root space. Use $k=s-1$. In Q compress all effects to the span of the prefixes. The correct root compresses to a contraction $P$ of rank at most $r_y$. Start the subtree proof at $X=P$ instead of identity. Its potential is at most $d r_y$. Thus the unit tangent gives $r_y\ge k+1-\eps/(d C_k h_k)$. At $k=0$ only the root is needed.
\end{proof}

\subsection{Pathwise and realizable error thresholds}
Fix $n\ge3$. Put $h=n-2$, $k=n-1$, $C=C_k$, $B=\eps/C$. Assume uniform letters on the last two steps and $\alpha_h\ge2w_h$. At width $2k$, let $M$ be the minimum average error of a model Q program divided by $C$. A minimum exists by compactness after padding. Put $T=T_{\rm P}/C$. P here uses only marginal lists, with arbitrary priors, one common error table and one complementary integer rank split. Its path minima can use fresh projections for each occurrence. The comparison $T\le M$ follows because every optimal program induces a table passing P. A strict gap identifies budgets at which P admits a table but every program exceeds the budget.
\begin{theorem}[Two thresholds]\label{main}
At width $2k$, the normalized thresholds satisfy $.30609<T<.30610$ and $M>.4185$. For $1-1/\sqrt2\le B\le .4185$ the minimum dimensions are $2n-1$ in Q and $2n$ in D. If the letter at step $h$ is also uniform then $M<.418716$ and $1.367<M/T<1.368$.
\end{theorem}

\begin{proof}
\emph{Rank reduction.} The claim for D follows from Lemma~\ref{cut}. For Q we choose a pure component with error at most that of the original mixture. Fix its optimal complementary projections in the original space on the full input distribution before drawing any representatives. For $B<1/2$, $C_h\cdot h_h=1.5C$ forces ranks $k,k$ in dimension $2k$ by Lemma~\ref{cut}. Apply the rank test before any padding to exclude smaller widths.
\emph{Spectral estimate for successive splits.} We first bound the loss incurred by isolating one history at each split of the comb. For $m$ old pure states let $G$ sum their positively weighted outer products and let $a$ be its $m$th eigenvalue in descending order, padding with zeros. Add a unit vector with weight $t$ and squared projection $p$ into the old span. The new $(m+1)$st eigenvalue $a'$ and original-state discrimination loss $e$ of any split isolating this vector satisfy
\[
 a'\ge z=\tfrac12(a+t-\sqrt{(a-t)^2+4atp}),\quad
 e\ge\tfrac12(a+t-\sqrt{(a+t)^2-4atp}).
\]
Replace $G$ by $a$ times its support projection. This decreases both the sum in positive order and the loss of any fixed test. Diagonalize the sum and the Helstrom difference in the plane of the projection and the residual. Other old eigenvalues equal $a$. The orthogonal and coincident cases follow directly. If $a=0$, $a'=0$ by rank and both bounds are trivial. Gram interlacing gives $a'\le\min(a,t)$. Hence
$e\ge atp/(a+t)=(a-z)(t-z)/(a+t)$.

For unit weights this last fraction is at least $df(z)-df(a)\ge df(a')-df(a)$. With $H=(a-z)/(1+z)$ the first comparison is
$2(1+H)\ln(1+H)\le2H+(1+z)H^2$, by differentiation. Thus successive splits cost at least $df(a')$ in total. A deficient root misses at least $a'$, so that the total including the root is at least $d$. This also proves the required comb rank test without the determinant inequality.

\par\smallskip\noindent\textit{Lower bound on the realizable threshold.}
In the following histories, $\mathsf{W}$, $\mathsf A$ and $\mathsf R$ denote waiting, acceptance and rejection, respectively. At cut $h$ use the waiting state $v$ and two families $\mathsf{W}^iy^{h-i}$, $i<h$, $y=A,R$. Sample one representative per time step and class. Write $1-u_y$ for the least Gram eigenvalue in family $y$. Write $\bar y$ for the opposite trigger. Put $m_A=2,m_R=1$. Comb probes at $1\le j<h$ use $\mathsf{W}^iy^{j-i}\bar y \mathsf{W}$ ($i\le j$), then a common source tail. The first adjacent trigger--wait pair identifies the probe. Each prefix weighs at least $m_{\bar y}C$, including $j=h-1$ by the step-$h$ hypothesis. Thus normalized early cost covers $m_{\bar y}u_y^2/4$ per family.

Pull the acceptance projector back through one final accepting and one nonaccepting letter, sampled conditionally once for \emph{all} rows. Denote the resulting projections by $P,Q$ and set $x=\lambda_{k+1}^{\downarrow}((P+Q)/2)$. The two-projection decomposition~\cite{jt} gives a pending cost at least $1/2-\sqrt{x(1-x)}$ on $\mathsf{W}^k$. For each penultimate trigger take the spectral threshold decomposition of the mean correct effect. On the top slice of length $p=\min(x,1/4)$ its rank is below $k$ almost everywhere. On the rest it must separate the pending input from the opposite family. Regrouping by old family gives, with $a=m_y(1-u_y)$ and $z$ from the comb estimate at $t=1$,
\[
 B\ge {\mathbb E}\left[\tfrac12-\sqrt{x(1-x)}+
 \sum_y\left(\tfrac{m_{\bar y}u_y^2}4+m_y pz+
 m_{\bar y}(1-p)\tfrac{(a-z)(1-z)}{1+a}\right)\right].
\]
In the normalized average error, each terminal trigger $y$ has weight $m_y$ for $v$ and at least $m_y m_{y'}$ for each old state of class $y'$, in units of $C$. Thresholds above $1-p$ charge the discarded eigenvalue for $v$ together with the matching family. Below it, use the split inequality at weight one against the other family. This uses disjoint slices even though both charges involve $v$. The terms in the sum for $R,A$ dominate $p-p^2/(2-2p^2)$ and $\min(2p,1/4)$ respectively. Minimizing gives the claimed strict lower bound (Appendix~\ref{twocert}). The principal-angle decomposition applies to the two sampled projections before averaging over the representatives.

\par\smallskip\noindent\textit{Lower bound on the pathwise threshold.}
Suppose a table passes P at $B<.307$. Applying Gao's bound to the same cut-$h$ combs gives $r_y\ge k-4B/1.5>k-1$, so both ranks equal $k$. Conditional on $\mathsf W^h$, the last two letters determine six cells. Write $X=(x,y,a,b,c,H)$ for their mean errors in row order,
\[
\begin{array}{c|cc}
\text{Class} & \text{Final acceptance} & \text{Other}\\\hline
\mathsf W & x & y\\
\mathsf A & a & b\\
\mathsf R & c & H
\end{array}
\quad D_{\rm late}=\frac{x+y+c+H}{2}+a+b .
\]
Here $D_{\rm late}$ is the contribution of the six cells to the normalized error. We use three combs at cut $k$, two accepting and one rejecting. Changing the completion separates the pending history. A two-step probe beginning with the opposite trigger then isolates the most recent trigger. The final classes of these probes are acceptance, nonacceptance and acceptance, respectively. Each probe depends only on the remaining group and the common random tape.

For a path starting in $u$, put $v_0=u$, $v_i=P_iv_{i-1}$, $s_i=\|v_i\|^2$ and $z_i=\|(I-P_i)u\|^2$. Telescope the real overlap from $s_1$ to $\Re\langle u,v_j\rangle$. Orthogonality and Young's inequality give for positive parameters
\[
 2s_1\le\sum_{i=2}^j (\ell_i z_i+(s_{i-1}-s_i)/\ell_i)
       +e_j(1-z_j)+s_j/e_j .
\]
Solving successively gives affine minorants $A_2,A_3$ of success. Hence the two late leaves contribute at least
\[
 F_1=A_2(x,y)+A_3(a,b,c),\quad
 F_2=A_2(x,y)+A_3(a,b,H),\quad
 F_3=A_2(y,x)+A_3(H,c,a).
\]
The $h$ early leaves lose at most four times their summed errors by Gao's inequality. With multipliers $\eta=(.1479552,\allowbreak .1841911,\allowbreak .1005851)$, rerouting one probe keeps the combined load within the available error weights on early words. Thus $B\ge D_{\rm late}+\sum_i\eta_i(F_i-1)>.30609$ by an affine cube check. In detail, let $G_i$ be four times the sum of probe errors over the $h$ early leaves of tree $i$, averaged over tapes. Then $h+F_i-G_i\le k$. For $h>1$ the early probe inserting rejection at $h$ on the accepting trees uses a tail conditioned on wait followed by anything, or accept followed by nonacceptance. This avoids the rejecting tree's costly terminal probes. Word by word $\sum\eta_iG_i\le B-D_{\rm late}$. With uniform fourfold charges the unmodified load can exceed $1.13$. An alternative estimate retains the original routing. Applying the KMW coefficient two to the last test of each early leaf reduces peak load below $.971$ (Appendix~\ref{twocert}).

\par\smallskip\noindent\textit{A table attaining the upper bound on $T$.} Assign zero loss to early triggers and constant errors within the six cells, with
\[
 X=10^{-7}(2490499,1441973,235795,390498,468469,468469).
\] A rank tree can have at most $n$ roles. At a cut before the final letter these roles are the first trigger times for the root answer and the pending prefix. A final cut needs a common letter to undo for any informative test. To reach $n$ roles, pending and the newest trigger must first separate by a last-letter replacement, since their penultimate letters differ. Undoing one common trigger now forces a two-step probe to separate the newest two trigger times. On the late leaves alternating lines give summed success below one for every last class choice. Inserting further tests on another tensor factor cannot raise this example's success. The other $h$ leaves contribute at most $h$. Smaller codes already fit the rank $k$ and no prior can improve the top-$k$ test. An unrestricted tree reduces at its first informative split to two such rank tests. This single vector therefore blocks rank and whole-space proofs at price below $.30610$. Appendix~\ref{twocert} details the routing, constants and universal quantifiers.

\par\smallskip\noindent\textit{Explicit realizations in model Q.} At width $2n-1$, reserve $n-2$ early pairs as above and three axes with the first pending and rejecting, the others accepting. On the penultimate letter leave wait at angle zero, rotate reject to $\pi/4$ in the first plane, and swap accept to the third axis. On the last letter rotate by $-\pi/8$ for a nonaccepting letter and $-3\pi/8$ otherwise. Both final updates act as the identity on the earlier pairs. The wait and reject rows each have mass $C$ and error $\sin^2(\pi/8)$, giving $C(1-1/\sqrt2)$.

For the smaller width and a uniform letter at step $h$, settle triggers exactly through step $h-1$ and use four axes for the final three letters. A small overlap between rejection and waiting at step $h$ reduces the error on the next rejection by more than the combined increase on the other branches. The rational rotations in Appendix~\ref{twocert} give the stated upper bound. Dividing opposite endpoints proves the ratio.
\end{proof}

\subsection{A three-step example}
Take three uniform letters and $B=.35$, so $C=1/16$.
For the accepting comb take prefixes $\mathsf{AA},\mathsf{WA},\mathsf{WW}$ and append $A$.
Changing it to $R$ isolates $\mathsf{WW}$. Undoing the common $A$ on the
other two and probing with $\mathsf{RA}$ separates $\mathsf{AA}$ from $\mathsf{WA}$.
The six-cell error vector, extended by zero on early triggers, meets the budget and passes every P test with the same rank split $2+2$. In contrast, every width-four program has average error greater than $.4185C$, since the same terminal projections act on all three histories. Width five suffices in model Q, and model D requires width six.

\subsection{Consistency across time steps}
A local check assigns a unit vector $v_{t,x}$ to each prefix and an acceptance projection $E_{t,z}$ to each suffix at each internal cut. These operators realize the prescribed word probabilities $p(xz)$. A \emph{group} consists of the constraints for one update at a fixed step $t$ and letter $a$. One unitary must simultaneously transport all relevant states forward and all tests backward,
\[
 v_{t,xa}=U_{t,a}v_{t-1,x},\qquad
 E_{t-1,az}=U_{t,a}^\dagger E_{t,z}U_{t,a}.
\]
All checks share the same probability table and terminal ranks. Each check may choose its own vectors, projections and unitaries. For example, let $J=\{2,\ldots,k\}$ and let $L_S$ enforce every letter update at steps in $S\subseteq J$. Passing all proper subsets means that for one fixed table and rank split,
\[
 \forall S\subsetneq J\quad \exists(v^S,E^S,U^S)\quad L_S(v^S,E^S,U^S).
\]
A global program provides a single witness for $L_J$.

Omitting one internal step allows two compatible representations of the word table on opposite sides of the omission. Before that step, each elapsed step has a pair of axes for settled histories, and a plane encodes the pending probability. Afterwards, histories with the same settled answer can be merged, and four final axes encode the two completion probabilities as bit marginals. The same optimal table passes every such check, including checks of 24 out of 28 groups at horizon nine.

Let $T_m$ be the infimum of the normalized average error in P with all local checks on at most $m$ groups. We choose the table and ranks first. For every such group set there must then exist a witness, possibly different for each set. Appendix~\ref{app:links} proves
\[
 T_{h-1}=T,\quad T_h\ge 2\ln(3/2)-1/2,\quad
 T_{2h}\ge .4185,\quad T_{3h}=M.
\]
The last equality uses substitution: keep both nonaccepting updates and one accepting representative per internal step. Use the representative for both accepting letters. Averaging over representatives restores the input law, so some fixed choice costs no more than the table. This substitution establishes equality of the optimal errors while allowing the wordwise probabilities to change.

\paragraph{Two nine-step instances.}
In U1 all letters are uniform and the budget is $4.72$ ppm. In U2 the first three letters have distribution $(r,r,1/2-r,1/2-r)$ with $r=.321$, the remaining letters are uniform, and the budget is ten ppm. The first two threshold relations imply that extending P requires exactly seven groups per check to exclude width 16 in either instance. The number of distinct checks needed for a particular certificate is a separate quantity.
Choose one accepting update at every internal step. This transports
the accepting comb at $k$, since a rejecting suffix is already a test
at the earlier cut. At these budgets, Gao's bound at cut $h$ forces both ranks to eight.
We assign weight $1/2$ to the pending leaf and weight one to every other leaf. Before we fix representatives, each triggered class paired with either completion class has mass at least $C$. The corresponding lower bound for the pending class is $C/2$. Domination holds on average over tapes.
The pending intercept is $2\ln(3/2)-1/2$, while the other eight leaves each contribute $d$. The disjoint probes of Lemma~\ref{cut} and the supporting lines
give $8d\ge8d+2\ln(3/2)-1/2-B$ after averaging scalar charges.
Only two choices of the seven updates in U1 and eight in U2 are
needed (Appendix~\ref{app:links}). In U1 one fair bit picks the same accepting letter on steps 2--8. In U2 use independent bits for step 2, step 3 and the block 4--8. The excess probability of acceptance over waiting in the uniform block preserves the load bound when these choices are coupled. This threshold concerns P extended by local checks. F already excludes width 16 on U1 and U2 via this ordinary tree tangent alone, without links.
\begin{center}\small
\begin{tabular}{lrrr}\toprule
Nine steps, ppm & Table (upper) & Budget & Seven groups (lower)\\\midrule
U1 & 4.670713 & 4.72 & 4.744418\\
U2 & 9.887311 & 10 & 10.043337\\\bottomrule
\end{tabular}
\end{center}
\paragraph{Separation with discounted trees.}
With $G$ as in Section~\ref{sec:added}, at normalized budget $.35\le B<2\ln(6/5)$ the following table separates the rules: use
$(.20,.20,.05,.05,.05,.05)$, with zero early errors. This table costs $.35C$ and passes Dsc and every omitted-step check. Any rank tree with $k+1$ leaves has two late lists with mandatory charges $(.20,.20)$ and $(.05,.05,j)$ with $j\ge.05$, giving $G((1+\lambda).20)+G((2+\lambda).05)-G(\lambda)>.001$ by strong convexity about $\lambda=.75$. The two contributions therefore fit within the remaining slot. The bound also holds when only one excess is positive. Each linked accepting comb uses a common set of states for the two completions. If $\ell$ is the least Gram eigenvalue of the triggered states, the cost is at least
$df(\ell)+\ell+1/2-\sqrt{\ell^2+1/4}\ge 2\ln(6/5)$ in units of $C$.
The first term bounds the cumulative loss from earlier splits. The remainder combines rank loss and the opposite split at one common overlap. For nine uniform letters at $5.5$ ppm the table has average error $5.34058$ ppm, but linking forces at least $5.56401$ ppm. For this family of local checks combined with Dsc, seven groups per check are necessary and sufficient. Reweighting the first six splits by $9/4$ within the same two checks raises the bound above $5.6518$ ppm (Appendix~\ref{app:gap26}).

\paragraph{A fixed ten-ppm budget.}
For a nine-step input, take letter probabilities $(r,r,1/2-r,1/2-r)$ at each of the first three steps and uniform probabilities thereafter, so $C=r^3/1024$. For this family $B=.01024/r^3$. 
\begin{center}{\small\setlength{\tabcolsep}{3.5pt}\begin{tabular}{crrcr}\toprule Source $r$ & Min Q & Min D & P excludes $16$ & Grid points\\\midrule
$[.280,.290]$ & 16 & 18 & no & 11\\
$[.291,.322]$ & 17 & 18 & no & 32\\
$[.323,.326]$ & 17 & 18 & yes & 4\\
\bottomrule\end{tabular}}\end{center}
Appendix~\ref{twocert} locates the crossings. The stronger separation holds with six checks even for three distinct biases in $[.304,.308]$. Minimum dimensions of 17 in Q and 18 in D both correspond to five bits.
\section{Evaluation}\label{sec:eval}
\subsection{Benchmarks and evaluation criteria}
We evaluate the dimension bounds on strong-until monitoring, conjunctions with side conditions (GFand), and binary substring tasks. A bit-complexity decision is exact when the dimension lower bound and the width of a feasible implementation give the same rounded bit cost. We report separately the strength of a particular inference rule, the outcome of the generic checker, and the best available mathematical bounds. Appendix~\ref{panel} describes the development panel, sensitivity analysis and computational costs.

\subsection{Rank bounds and structural restrictions}
Table~\ref{tab:ranks} compares the rank bounds for U1 and U2. Changing the cut improves the sequential bounds. At cut eight, halving the weight of a single pending leaf in the accepting tree increases the dimension lower bound from 16 to 17. The optimized ceiling for P applies to all admissible probes, independently of the search used for this comparison.
\begin{table}[htbp]\centering\small
\caption{Lower bounds on the two terminal ranks for U1 and U2. The pair reduction uses the tested weights in Appendix~\ref{moreu}.}\label{tab:ranks}
\begin{tabular}{@{}lcrrr@{}}\toprule
Method & Cut & Reject & Accept & Sum\\\midrule
First-separation reduction & $1$--$8$ & 6 & 6 & 12\\
Gao or OV & 8 & 7 & 7 & 14\\
KMW & 8 & 7 & 8 & 15\\
Gao or OV & 7 & 8 & 8 & 16\\
Tree, unit weights & 8 & 8 & 8 & 16\\
Tree, adjusted weight & 8 & 8 & 9 & 17\\\bottomrule
\end{tabular}
\end{table}

For the uniform nine-step distribution at width 16, the pathwise threshold $TC$ lies between $4.6707$ and $4.6708$ ppm, and the realizable threshold $MC$ lies between $6.3858$ and $6.3891$ ppm. Requiring exact decisions on triggers through step seven raises the optimal error at this width to $C(2-\sqrt{5/2})$. The restriction therefore requires a fifth bit even at $6.3905$ ppm (Appendix~\ref{early}). At ten ppm the uniform task needs four bits in both models. With $r=.280$, the minimum dimensions are 16 in Q and 18 in D. Three distributions with identical eight-step marginals give distinct conclusions at width 16. System P excludes this width for the first distribution. For the second, P admits a table while the physical lower bound exceeds 16. For the third, a deterministic program attains width 16 (Appendix~\ref{app:interaction}).

\subsection{Effects of routing, weights and feasible constructions}
For R2 we tested 183 combinations of lengths 4--64 and budgets of 1, 10 and 100 ppm. The rounded alternating-projection ceiling and the balanced tree bound give different bit counts at $(40,1)$, $(23,100)$ and $(25,100)$, where each pair specifies length and budget in ppm. Seven additional budgets at length 32 (11--17 ppm) yield four further separations at 13--16 ppm before prefix reweighting. Appendix~\ref{prefix} gives the prefix-weighted certificate at 17 ppm.

On the 72 development instances, stronger lower bounds and one additional feasible construction increase the number of instances with an exact bit count in model Q from 52 to 58. Refined sequential methods recover all six additional decisions with the corresponding upper witnesses. Theorem~\ref{uniform} establishes a separation for the distinct 13--17 ppm regime of the 32-step task.

\subsection{Certificate validation}
For R2 at $(32,13)$ the generic checker verifies 1,647 rows. At ten ppm the generic checker returns \texttt{UNKNOWN} for 32-step R2, the occurrence of $111$ at length twelve (target width 512), Uright02 at length eight (15), and GFand02/03 at length sixteen (8). The checker rejected 23 certificate mutations and accepted a valid certificate with bounds with slack. Propagation of the full density matrix also detected two faulty GFand programs for which a reduced check omitted returning amplitude. At seven steps, GFand02 has minimum dimension 35 in Q (Appendix~\ref{gf}). The finite verification procedure relies on the arithmetic kernels and mathematical reductions described in Appendix~\ref{panel}.

\section{Related Work}
\paragraph{Reversible computation and quantitative verification.}
Sauerhoff and Sieling~\cite{ss} allow erasures under a zero-error requirement. Osipov~\cite[Sec.~5]{os} imposes average unitality and wordwise guarantees. Our model uses unitary updates for each letter and bounds the error under a fixed input distribution. Yang and Yuan~\cite{yy} instrument repeated assertion checks, whereas our monitor measures only at the end. Specification and relational verifiers~\cite{auto,popl,pldi} analyze supplied programs. A dimension exclusion certificate here applies to every implementation of a prescribed width.

\paragraph{Decoding and discrimination.}
Serial decoding~\cite[Sec.~4.1]{antv} exploits knowledge of later bits, and adaptive decoding~\cite{online} bounds conditional entropy. Our construction uses recovered suffixes to define binary tests and assigns a trace potential to each ideal leaf. Weng et al.~\cite{weng} average over measurement pairs. Our tests follow a prescribed order on each path and use individual errors on the original state. Pairwise discrimination methods~\cite{cl,ll} compare pairs of histories. The binary tree aggregates the losses along each transcript. Our arguments also use affine bounds~\cite{pep} and two-projection decompositions~\cite{jt}.

\paragraph{Dimension bounds and shared representations.}
Memory bounds for channel discrimination~\cite{oh}, repeated-copy estimation~\cite{ts,fano24}, and temporal witnesses~\cite{bud} involve different forms of access to the source. Discrimination profiles~\cite{wei} optimize readout on subensembles. Fixed-spectrum methods~\cite{mk} inform the forward comparison in Appendix~\ref{forward}. Dimension-constrained operator methods~\cite{nv,nv15} can impose a common realization by minimizing the average squared norm of the wrong-output component over products of shared unitaries and a terminal projector. Our certificate ceilings quantify the consequences of retaining particular subsets of these constraints.

\section{Conclusions and Open Problems}
A common binary test tree yields a dimension bound through a trace potential with a sharp linear loss coefficient. At fixed error, replacing pathwise tests by the tree systems studied here increases the certified memory requirement by at most two bits. Indexed access attains this bound and also illustrates the additional information available when all addresses must use a common encoding.

For strong-until monitoring, the distinction between a passing table and a realizable program persists even when checks enforce all updates on every proper subset of internal time steps. Linking selected updates across the entire interval suffices for the nine-step examples. For independent letters, two signed matrices expressed in a common frame preserve average loss when the blocks are chosen consistently. Correlations can reverse a comparison based on those summaries even at unchanged cut rank (Appendix~\ref{app:signed}).

Two questions remain open. The first is to characterize the minimum collection of shared updates needed for dimension exclusion beyond the local checks analyzed here. The second is to determine how closely efficiently checkable certificates can approximate the optimum over common operator realizations.

\subsubsection*{Data Availability}
The experimental archive for separate distribution contains the benchmark inputs, certificate checks, search code and reproduction instructions. The command \texttt{sh key.sh} reproduces the introductory example and the fixed-budget certificates. Appendix~\ref{panel} describes the computational protocol and the arithmetic checks.

\clearpage
\appendix
\section{Certificates for the Strong-Until Thresholds}\label{twocert}
Theorem~\ref{main} compares two minima at width $2n-2$. In words describing strong-until traces, $W$, $A$ and $R$ abbreviate the waiting, accepting and rejecting classes. We first bound the error of a physical implementation using its common terminal projections. We then bound the pathwise threshold by a dual certificate and an explicit table. The remaining subsections establish uniqueness, analyze correlated inputs and quantify the effect of sharing update constraints.
\paragraph{A common last pair of projections.}
In the setting of Theorem~\ref{main}, any program
of width at most $2n-2$ needs $B>837/2000$. It suffices to treat
$B<1/2$. Put $h=n-2$, $k=h+1$. Fix a pure initial state and one optimal
projective readout of ranks $k,k$ as in that theorem. Sample
representatives conditionally within each letter class at each time
on a common tape. At cut $h$ let $v$ be the all-wait vector. For
$y=R,A$ let $H_y$ sum the outer products of the $h$ vectors reached
by $W^i y^{h-i}$, $0\le i<h$. Let $a_y$ be their least Gram
eigenvalue and $u_y=1-a_y$.

\emph{Disjoint charges.}
For $1\le j<h$ use comb probes with prefixes through step $h+1$
\[
 W^i y^{j-i}\bar y W\,*^{h-j-1},\qquad 0\le i\le j,
\]
where stars and the final letter are unrestricted and $\bar y$ is
the opposite trigger. The first trigger followed immediately by a wait
identifies $j+1$ and $\bar y$. Initial waits determine $i$.
Each class has mass at least $C_{j+2}$. For $j<h-1$ this is at
least $4C$. For $j=h-1$ and $y=R$ the trigger $A$ on step $h$
gives at least $2C$ by assumption. Sample a common tail per split.
Undoing the known $y$ suffix inside each subset and using the unit
comb estimate gives a total charge at least $u_A^2/4+u_R^2/2$,
since $df(a)\ge(1-a)^2/4$. When $h=1$ both deficits vanish.
All remaining charged prefixes contain no trigger followed by a wait
through step $h+1$, so the charges are disjoint.

\emph{Terminal spectrum.}
Sample one last accepting and one other letter conditionally, using
the same pair for all rows. Pull the readout back to acceptance
projections $P,Q$. Put $F=(P+Q)/2$ and $x=\lambda_{k+1}^{\downarrow}(F)$.
Principal vectors for their two ranges give $k$ planes with eigenvalues
$(1\pm t_i)/2$ for $F$ and $\pm\sqrt{1-t_i^2}$ for $P-Q$,
where $t_i$ are the singular values of the cross-Gram matrix.
Common axes pair with unused axes. Hence $0\le x\le1/2$.
The $W^{h+1}$ row costs at least
$\lambda_{\min}((I-P+Q)/2)=1/2-\sqrt{x(1-x)}$.

Write $m_A=2,m_R=1$, $b_A=2,b_R=1$. In the row with penultimate
trigger $y$, the vector $v$ and each old vector of class $z$ have
multipliers at least $m_y$ and $m_y b_z$ in units of $C$,
because every old word ends in $z$ on step $h$. The prefixes are distinct.
Pull $F$ (or $I-F$ on rejection) back through this row's unitary.
The resulting correct-$y$ effect is the integral of its spectral
threshold projections for uniform threshold on $[0,1]$.
Set $p=\min(x,1/4)$. On the top interval of length $p$ the
projection has rank at most $k-1$ except at an endpoint, so its
loss on $b_y H_y+vv^*$ is at least the $k$th eigenvalue.
On the remaining interval of length $1-p$ retain only the loss of
separating $v$ from $b_{\bar y}H_{\bar y}$.
These are different slices of the same loss. The opposite trigger row
uses another unitary but preserves the same input overlaps.

Regroup by old class $y$. Let $a=b_y(1-u_y)$ and let $z$ be the
spectral lower bound in Theorem~\ref{main} for adding $v$ at unit
weight to $b_y H_y$. Thus $0\le z\le\min(a,1)$ and the corresponding
split loss is at least $(a-z)(1-z)/(1+a)$. Including earlier probes,
each side contributes at least
\[
 D_y=\frac{m_{\bar y}u_y^2}{4}
      +m_y pz + m_{\bar y}(1-p)\frac{(a-z)(1-z)}{1+a}.
\]
These inequalities hold on each tape and expected charges are bounded
by $B$. The readout does not depend on the tape.

\emph{Scalar verification.}
For $R$ set $l=1-z$, $u=u_R\le l$. Then
\[
 D_R\ge u^2/2+p(1-l)+(1-p)l(l-u)
 \ge p-p^2/(2-2p^2).
\]
For $A$, $a=2(1-u_A)$. We have $D_A\ge\min(2p,1/4)$ by affinity
in $p$, checking $0,1/8,1/4$. At $1/8$ reduce the split
coefficient to $3/4$. Multiply the resulting difference from $1/4$
by $16(1+a)$ to get
\[
 a(a^2-3a+8)+12z^2-8(1+a)z .
\]
For $a\le1/2$ the constrained minimum at $z=a$ is $a^2(1+a)$.
Otherwise the unconstrained minimum is $(a-2)^2(3a-1)/3$.
At $p=1/4$ reduce the split coefficient to $1/2$ to get
$a(a^2-3a+4)+8z^2\ge0$ after the same scaling.

For $1/8\le x\le1/4$ the total is at least
$1/2-\sqrt3/4+1/4+1/8-1/96>837/2000$,
using $D_R\ge p-2p^2/3$. For larger $x$, $1/4+1/4-1/24$
suffices. For $0\le x\le1/8$ the total is at least
\[
 1/2-\sqrt{x(1-x)}+3x-32x^2/63>837/2000.
\]
Set $q(x)=.0815+3x-32x^2/63>0$ and $b=.026$.
In $q(x)^2-x(1-x)$ the constant at $b$ exceeds $.000006$,
the linear coefficient has modulus below $.002$, and the coefficient
multiplying $(x-b)^2$ is
$(3-32(x+b)/63)^2+1-64q(b)/63>9$.
The resulting quadratic lower bound is positive.
The artifact also checks positivity by exact Bernstein subdivision. The representation of $F$ above follows directly by taking singular vector bases of the two ranges. Each pair of unit vectors of overlap $t_i<1$ spans a reducing plane. For $t_i=1$ pair the common direction with one in the joint kernel, of equal multiplicity by dimension. The smallest $t_i$ determines both $x$ and the norm of $P-Q$. This includes complex spaces. For the rank slice, the $k$th eigenvalue of the mean correct effect is $1-x$ also after complementing. The old family with a zero Gram eigenvalue requires no estimate on $z$ beyond zero. For the early probes $i=j$ the opposite trigger itself is the first trigger. Removing the forced wait creates overlapping charges, for example on $WR^7$ among length-eight prefixes at $n=9$.

\paragraph{A realization within $.000216$ of the lower bound.}
For a uniform letter at step $h$, use pairs through step $h-1$ and four axes $R,A,r,a$ with $r$ pending and $A,a$ accepting. All settled pairs stay fixed. Put $J(q)=(1-q^2,2q)/(1+q^2)$ and
\[
 (b,d)=J(.4109),\ (t,L)=(b^2-d^2,2bd).
\]
Also put
\[
 (Y,X)=J(.00284),\ (w,z)=J(.414214),\ (c,s)=J(.08114).
\]
Use columns. On step $h$ leave wait unchanged, swap $r,A$ on acceptance and rotate $(R,r)$ with first row $(t,L)$ on rejection. Day $h+1$ fixes $A$. Its reject, wait and accept matrices on $(R,r,a)$ are respectively
\[
\begin{pmatrix}d&b&0\\-b&d&0\\0&0&1\end{pmatrix},
\quad\begin{pmatrix}L&t&0\\-tw&Lw&-z\\-tz&Lz&w\end{pmatrix},
\quad\begin{pmatrix}Y&X&0\\0&0&1\\-X&Y&0\end{pmatrix}.
\]
Finally rotate $(r,a)$ with first row $(c,-s)$ on acceptance and $(c,s)$ otherwise. Summing squared wrong components, the three penultimate classes give
\[
 m=s^2(1-t)+\tfrac12-2cswzL^2+2(s^2+X^2c^2+(tY-LX)^2c^2)
 <.418716 .
\]
The old reject vector $(L,t,0)$ goes to $R$ on waiting, and its leak on acceptance is $tY-LX$. No error is possible unless the first $h-1$ letters are waits. In particular the same nine-step program has only one nonzero conditional cost among all 64 three-letter prefixes. We also verify the 36 matrices and price every word by integer propagation.

\paragraph{Dual certificate from three trees.}
For mixed inputs one may purify each path. The overlap drop on step $i$ is at most $\sqrt{z_i(s_{i-1}-s_i)}$, since $v_{i-1}-v_i$ lies in the kernel. The terminal overlap is at most $\sqrt{(1-z_j)s_j}$. Set $l=\ell_2$, $m=\ell_3$, $e=e_2$, $f=e_3$. With $V=(2-1/l)(1-z_1)-lz_2$ use
\[
 A_2=\frac{V-e(1-z_2)}{1/e-1/l},\qquad
 A_3=\frac{V+(1/l-1/m)A_2-mz_3-f(1-z_3)}{1/f-1/m}.
\]
Use the following rows divided by $10^7$. In the triple rows recompute $A_2$ with that row's first pair. Substitution preserves direction since $m\ge l>e>0$, $m>f>0$. Negative values remain valid lower bounds.
\begin{center}
\begin{tabular}{lrrrr}\toprule
Arguments & $l$ & $e$ & $m$ & $f$\\\midrule
$x,y$ &18045047&5734330&&\\
$y,x$ &14657999&6534995&&\\
$a,b,c$ or $a,b,H$ &17291293&9458330&17353454&8682791\\
$H,c,a$ &19063062&9063062&20962379&8340877\\\bottomrule
\end{tabular}
\end{center}
In the affine price in the proof, the intercept exceeds $.3060996$ and each of the six slopes exceeds $5/10^8$, directly by substitution. This also checks the minimum at all $2^6$ vertices.

Here are the word prices justifying that calculation. In tree $i$ with trigger $Y=A,A,R$ respectively, use $W^jY^{k-j}$, $0\le j\le k$. Test the root completion giving $Y$ from pending, then the opposite completion. Undo one $Y$ on the triggered branch, insert $\bar Y$ and end with class accept, other, accept respectively. These are actual paths of lengths two and three for the late leaves. Each subsequent probe undoes a further $Y$ on the remaining group, inserts $\bar Y$ at position $j+1$ for $j=h-1,\ldots,1$, and uses an independent source tail. In the accepting trees only, at $j=h-1\ge1$ condition that tail on $(W,*)$ or $(A,\text{other})$, equal probability. This preserves all answers. Sample individual letters within classes on a common tape. Affinity thus permits arbitrary variation within each cell.

Write $\eta=(p,q,b)$. If $G_i$ is four times the expected sum of early path errors, $h+F_i-G_i\le k$. For $\sum\eta_iG_i$ compare the coefficient of every early word to its source mass divided by $C$. Within each tree the first three calls use distinct terminal class pairs on prefixes $W^jY^{h-j}$, $j<h$. The rest are identified by the first opposite trigger at or before $h$ and the initial wait run.
\begin{itemize}
\item For the accepting trees the early prefix mass is at least $8C$, hence the first two calls each have mass at least $2C$ and the third at least $C$. The third calls are disjoint. Load is at most $\max(2(p+q),4p,4q)<.737$. For the rejecting tree the corresponding prefix mass is at least $4C$, giving at least $C/2$ per call and load at most $8b<.805$. The two prefix types are disjoint.
\item Later rejecting-tree calls weigh at least $4C$ so load is at most $b<.101$. The exceptional accepting probe weighs at least $2C$, hence load at most $2(p+q)<.665$. Its allowed tails avoid all three initial rejecting calls. The other accepting probes weigh at least $C_{h-1}\ge12C$ since $w_h\le1/3$. Load is then at most $(p+q)/3<.111$.
\end{itemize}
Thus even the combined load is below one. It follows that $\sum\eta_iG_i\le B-D$. Without the exceptional conditioning the ratio reaches $1.1368271$ on $W^6RR$ followed by nonacceptance at U1 and U2. With it the maximum is $.887717375$ on $W^5RRR$ followed by nonacceptance. In digits the two maxima are attained at $111111000$ and $111110000$, respectively, also with final digit 1. With the seven-digit multipliers and only the last charge halved, the original maximum becomes $.97075395$ on $111111002$ and the conditioned maximum $.8461990875$ on $111110002$. These finite values illustrate why a pointwise argument matters.

The exceptional conditioning can be avoided using KMW~\cite{kmw}.
Use unconditioned tails and price only the last probe on each early
leaf at two instead of four, by taking the KMW parameter one.
For a later accepting-tree probe $W^i A^{j-i}R$ to meet an initial
rejecting prefix $W^lR^{h-l}$, one needs $i=j$. This is the last probe
on leaf $i$: the descending cuts reach $j=i$ and isolate it there.
For $i=0$ they end at one, so this collision is impossible.
Interchanging the trigger names gives the reverse collision. When $h=1$
there are no later calls. A shared probe still costs four on any leaf
where it is internal. Later calls
have support mass at least $4C$ and are disjoint within a tree.
Thus the load is bounded by
\[
 \max\{8b+(p+q)/2,\ \max(2(p+q),4p,4q)+b/2,\ p+q+b\}<.971 .
\]
The same inequality holds throughout the multiplier box of Appendix~\ref{app:contact}.

\paragraph{A common feasible error table.}
We use the six-cell vector specified to seven decimal places in the proof of Theorem~\ref{main}. Define
$G(i,j)=(\sqrt{(1-i)(1-j)}-\sqrt{ij})^2$ and
$S(i,j)=(1-i)G(i,j)$, $S(i,j,l)=S(i,j)G(j,l)$.
A rank root at cut $t<n-1$ has at most $t+1$ roles (first trigger time or still pending). Two prefixes with the same role on this side have the same residual answer at every common earlier cut. At $n$ no split is possible without a common last letter to undo. Thus there are at most $n$ roles. To attain $n$, the completion at $n-1$ must give the root answer from pending. Pending and the newest trigger differ at that step, so one must separate pending by an opposite completion before undoing further. All triggered leaves stay together. To distinguish the newest trigger from the preceding one, step $n-1$ must now be common and step $n-2$ cannot be undone because the two letters differ. An opposite two-step probe is forced at this cut.

Assign alternating lines on these mandatory probes. With the notation of the proof this bounds the late sum by
\[
 S(x,y)+S(a,b,j),\ j\in\{y,c,H\},\qquad
 S(y,x)+S(H,c,j),\ j\in\{x,a,b\},
\]
respectively. Here a pending probe at the earlier cut can also use wait followed by the opposite answer. All six sums are below $.999999795$ by enclosing each radical between consecutive multiples of $10^{-45}$ and rounding out. Use a separate tensor factor for extra probes, with lines giving their own marginal losses. Thus no deletion monotonicity is assumed. For repeated labels on fixed tapes see Appendix~\ref{moreu}. A nonnegative success vector bounded entrywise by one with sum at most $k$ passes every top-$k$ prior test. An unrestricted tree gives two rank problems at its first informative split. Aligned tape averages use the direct sum of the separate path examples, and changing subcodes are evaluated before averaging. Nothing combines these geometries into one program.

As a second check we generate the entire truth and charge table and merge prefixes only by identical residual tables. At every cut maximize over stop, undo of a common letter and splits by all nonconstant columns, carrying the list of prior charges for each retained role. On nine steps the $262144$ words give 364 memo entries including empty maps. Directed roots give upper bounds $7.999999795$, $7.999999667$ and $15.999999461$ on the two rank sums and unrestricted sum. This checks the mandatory-path argument on these instances.

\paragraph{Continuous comparisons.}
Write $L$ for the affine intercept and $U=.3060998$ for the constructed price. For $B(r)=.01024/r^3$ one has
\[
 B(.29026)>m,\quad B(.29032)<.4185,\quad
 B(.32221)>U,\quad B(.32222)<L .
\]
Throughout, $1-1/\sqrt2<B<1/2$. These comparisons alone give the three rows. Uniqueness needs a separate argument below. In ppm the two threshold intervals rounded out are
\begin{center}
{\small\setlength{\tabcolsep}{3.5pt}\begin{tabular}{lll}\toprule Case & $M C$ (ppm) & $T C$ (ppm)\\\midrule
U1 & [6.38580322, 6.38909358] & [4.67070940, 4.67071229]\\
U2 & [13.51794275, 13.52490803] & [9.88730471, 9.88731081]\\
\bottomrule\end{tabular}}
\end{center}

\paragraph{A single implementation at the worst corner.}
Keep the last three letters uniform. Vary $d\le n-3$ earlier steps
independently, each with distribution
$(r_i,r_i,1/2-r_i,1/2-r_i)$ and $.280\le r_i\le .326$.
Freeze all other steps as in Theorem~\ref{main}.
For either optimization, $M$ or $T$, the minimum \emph{raw} loss
increases strictly in each $r_i$. Moreover, for $d\le3$ one fixed
optimizer at the coordinatewise maximum of any closed subbox
is minimax on the entire box.

Write $t_i=1/r_i-2\in[a,b]=[174/163,11/7]$ and
$C=C_0\prod_i r_i$, where $C_0$ is fixed. Every fixed program or
admissible word-error profile has normalized price
$P(t)=\sum_S b_S\prod_{i\in S}t_i$ with $b_S\ge0$.
Each varied letter contributes $r_i$ or $r_i t_i/2$ before
normalization. The admissible set does not depend on prices. Unlike region analysis for a given parametric chain~\cite{lift}, here the optimizer may itself change.
Take all programs before optimizing the binary readout, or
all profiles before pricing their budget, since the path tests
already allow all priors and tapes.

Use the respective uniform bounds $L,U$ of Theorem~\ref{main}.
For an optimizer at any point $t^*$, $P(t^*)\le U$ and
$P(\mathbf 1)\ge L$ at $r_i=1/3$, where the three class masses tie on those earlier steps.
Thus $\sum_{S\ne\emptyset} b_S\le K=(U-L)/(a-1)<.00321$.
If $d\le3$, at every point in the box and for each $i$,
writing $P=A+Bt_i$ gives $A\ge L-K$ and $0\le B\le b^2K$.
Consequently
\[
 CP=C_0\prod_{j\ne i}r_j\,[B+(A-2B)r_i],
 \qquad A-2B\ge L-(1+2b^2)K>0.
\]
Every such fixed optimizer has strictly increasing raw cost
on the box. Hence optimizing at its upper corner attains
\[
\min_X\max_r E_r(X)=\max_r\min_X E_r(X),\qquad E_r=CP.
\]
For contrast, constant rejection has raw error $1-2r_1+r_1 p$ with $p$ the conditional acceptance probability after waiting. This strictly decreases.
For arbitrary $d$ freeze all but one varying step and apply the
same one-step proof to an optimizer at the larger $r_i$. Its cost
at the smaller $r_i$ already strictly improves upon the larger
optimum, proving the pointwise assertion.

\paragraph{Endpoints.}
By the two Gram constraints in Section~\ref{sec:adaptive}, the minimum success is lower semicontinuous as a function of its list. Any sequence of minimizers admits a convergent subsequence on the compact domain, with a feasible limit at the limiting list. Requiring the sum of these minima to be at most a fixed rank is a closed condition, as are all nonnegative prior tests and aligned tape averages. Intersect over the tests and take the finite union over rank splits. The resulting compact profile set attains its minimum.
Both raw optima are continuous since prices are continuous and
the fixed feasible sets compact. Thus on the nine-step diagonal
the comparisons give unique crossings $r_M\in(.29026,.29032)$
and $r_T\in(.32221,.32222)$. At ten ppm within the stated domain,
width sixteen is feasible through $r_M$. On $(r_M,r_T]$ it is
infeasible but cannot be excluded by the path calculus.
For $r>r_T$, system P excludes width 16. By Lemma~\ref{cut}, the minimum dimension in model D is 18 throughout the interval. The width-17 construction applies throughout, so the minimum in model Q is 16 for $r\le r_M$ and 17 for $r>r_M$.

\subsection{Algebraic characterization of the pathwise optimum}\label{app:contact}
The rational bounds above follow without isolating algebraic roots. We now identify the minimizing word-error profile for the pathwise system of Section~\ref{sec:adaptive}. The normalized threshold $T$ is algebraic and independent of the horizon and of the input distribution under the assumptions of Theorem~\ref{main}. For each horizon, exactly one word-error vector attains it. Uniqueness here concerns the error vector, allowing different projectors, decoders and dual solutions.

For each label in $(x,y,a,b,c,H)$ write its proposed error as
$Z(t)=t^2/(1+t^2)$. For an ordered list of tangents let
\[
 J(u,v)=\frac{(1-uv)^2}{(1+u^2)(1+v^2)},\qquad
 S_*(t)=\frac{\prod_{i<|t|}J(t_i,t_{i+1})}{1+t_1^2}.
\]
Use the five lists $xy,yx,abc,abH,Hca$.
At a pair $(u,v)$ or triple $(u,v,w)$ set
\[
 l=\frac{u+v}{(1+u^2)v},\quad e=\frac{1-uv}{1+u^2},
 \qquad m=\frac{e(v+w)}{(1+v^2)w},\quad f=\frac{e(1-vw)}{1+v^2},
\]
omitting $m,f$ for pairs. On input $(1,0)$ project onto the lines
$(1,u),(1,-v),(1,w)$ in that order. At the second and third steps
the projected vectors are $eP_2(1,0)$ and $fP_3(1,0)$ and the lost
lengths are $l\sqrt{Z(v)},m\sqrt{Z(w)}$. Thus the affine minorants
in this appendix touch $S_*$ exactly, provided the Young parameters
satisfy the required inequalities.

Use nine unknowns, the six tangents and three multipliers $\eta=(p,q,\beta)$.
For each of the list pairs
$(xy,abc),(xy,abH),(yx,Hca)$ set the sum of its two $S_*$ values to one.
For the remaining six equations freeze the corresponding Young parameters
and set every slope of $D+\sum_i\eta_i(F_i-1)$ in the error variables
to zero. These are rational equations in the nine unknowns. To specify a
root, take the closed sup-norm box of radius $10^{-12}$ about the vector
\[
 10^{-15}\left(\begin{array}{rrr}
 575887355512153&410479683522027&155399198129335\\
 201585215366330&221696611172330&221696611172330\\
 147955211533156&184191122550608&100585137558775
 \end{array}\right)
\]
read by rows. For the system $\mathcal F$ in the order just given,
with left sides minus right sides, let $R$ be the inverse Jacobian at
the center rounded to seven decimal places. Using the two affine
formulas directly, rational interval evaluation gives center displacement
$\|R\mathcal F\|_\infty<10^{-14}$ and a uniform row-sum bound
$\|I-R\mathcal F'\|_\infty<10^{-4}$ on the box. The center displacement plus the Lipschitz bound times the radius is less than the radius. Thus the preconditioned
fixed-point map contracts the box into itself and $R$ is nonsingular.
Clearing the nonvanishing denominators gives an isolated algebraic
solution. The same interval check gives positive multipliers,
$l>1>e>0$, $m>l$, $m>f>0$ and
\[
 \rho=\max\{\max(2(p+q),4p,4q)+\beta,\ 8\beta+(p+q)/3\}<.916 .
\]
The other three mandatory pairs $(xy,aby),(yx,Hcx),(yx,Hcb)$
have line sums strictly below one. The checks use rational endpoints
throughout, with the executable calculation supplied separately.

Write $X^*$ for the six errors at this root.
The every-word routing bound above gives
$\sum_i\eta_i G_i\le\rho E$, where $E=B-D(X)$.
For $B<.307$ both ranks are forced, so
\[
 B\ \ge\ D(X)+\sum_i\eta_i(F_i(X)-1)+(1-\rho)E
     \ =\ D(X^*)+(1-\rho)E.
\]
Here the last identity uses vanishing slopes and exact contact.
Conversely put zero on early words and $X^*$ uniformly on the six late
cells. In each of the six mandatory cases use the indicated alternating lines, with arbitrary extra probes on separate factors. This gives a feasible profile since
the six pair sums are at most one. Hence
$.30609966849<T=D(X^*)<.30609966850$. This identifies the proof
crossing on the nine-step diagonal as $(.01024/T)^{1/3}$.

\paragraph{Global optimality and uniqueness.}
The interval calculation isolates the candidate parameters. We establish global optimality and uniqueness using the equality conditions.
Strict slack in the word prices forces zero error on every early word at
equality. As all multipliers are positive, all three trees are tight.
Apply the attained Gram minimum on each late list and retain the
early bound. Any strict improvement on even one tape of positive mass
would violate a rank constraint after averaging (the tapes here are
finite). Thus on every such tape the two late lists attain their
respective affine bounds.

For a pair, equality in both applications of Young's inequality forces
$s_2=e^2(1-z_2)$ and $1-z_1-s_2=l^2z_2$, since both square-root
bounds enter with positive coefficients. The overlap identity then gives
$e(1-e)(1-z_2)=l(l-1)z_2$, fixing both errors.
For a triple, the coefficient $1/l-1/m$ of the pair bound is strictly
positive. Thus the pair must again be tight. Equality also gives
$s_3=f^2(1-z_3)$ and $s_2-s_3=m^2z_3$, fixing $z_3$.
The first two trees cover both waiting cells and every accepting
penultimate letter with either last answer class. The third covers both
rejecting cells. Conditional sampling has full support in each cell.
Hence even individual word errors are forced.

\paragraph{Reduced system of equations.}
Adjacent line factors are strictly decreasing in the second tangent on
the box, so the first two contacts force the tangents of $H,c$ to agree.
In this paragraph letters in $S_*$ denote tangents. The difference of the line price and the frozen affine bound is locally
nonnegative with zero value at contact. Their gradients agree, and
$Z'>0$ transfers stationarity between the two coordinate systems.
Identify the two tangents, combine $p+q$, and solve five stationarity
equations with the first and third contacts. Recover $p$ from the
original $c$ derivative (the third partial of $S_*(a,b,c)$ is nonzero),
then $q$ by subtraction. The missing derivative follows by the chain
rule. The artifact checks this reduced system separately. Interval
certification follows the general approach of~\cite{roots}. Algebraicity
uses isolation in a rational semialgebraic set.
\subsection{Minimum sequential success for a prescribed error list}\label{app:list}
Keep the notation of Section~\ref{sec:adaptive} and put $b_i=1-z_i$.
The four-dimensional alignment extends an isometry of spans even for
singular blocks. Only the new projection is transported. For a fixed
family of trees and integer ranks one can therefore use separate blocks
per leaf with common word errors, imposing a sum of final $s_m$ at most
the rank per tree. This is exact for these rules: choose all leaf minima
for necessity, and use $0\le s_m\le1$ and the sum constraint to pass
every top-rank prior test for sufficiency. Convexity covers aligned averages.
Extra nonbranching probes outside a required rank root cannot strengthen a list rule. Realize them on independent tensor factors, retaining the same allowed changes of cut. The construction optimizes over projection sequences separately for each list. A shared geometry would couple these choices across lists.

\paragraph{Elimination.}
Use $0/0=0$ and a positive numerator over zero as infinity. Feasibility
in the overlaps alone is equivalent to
\[
 L_i=\sum_{q=1}^i (a_{q-1}-a_q)^2/z_q+a_i^2/b_i\le1.
\]
Telescope the second block and use the first. Conversely take
$s_i$ equal to one minus the partial sum for $i<m$, then
$s_m=a_m^2/b_m$. The second block has rank at most one before the last
step and the first has rank at most one at the last step. The alignment
thus needs only three real dimensions for the minimum.
An empty list gives one. If $\sum z_i\ge1$, take
$a_i=(1-\sum_{q\le i}z_q)_+$. Before crossing, $a_i\le b_i$.
At crossing the last squared drop divided by $z_i$ costs at most
the remaining overlap. This gives zero success.
Otherwise Cauchy--Schwarz forces $a_i>0$, and $a_1=b_1$ by $L_1$.
Interior zeros preserve the overlap and impose a weaker constraint.
A final zero copies the overlap but changes the objective to $a_{m-1}^2$.
For instance $(.1,0)$ gives $.81$. With two entries $.1$ the answer is
$.576$ but a repeated identical projector gives $.9$ by idempotence.

\paragraph{Block algorithm.}
Remove nonfinal zeros and set aside a final zero as above. If no positive entry remains return one. Start at
$j=1$ with $L_j=1$. From each contact try a constant slope
$a_{q-1}-a_q=c z_q$ to every $i>j$. With $D=\sum_{q=j+1}^i z_q$,
the condition is
$c^2D+(a_j-cD)^2/b_i\le a_j^2/b_j$.
All intervals contain $a_j/b_j$ since $0<b_j-D\le b_i$.
Take the smallest upper endpoint
\[
 c=\min_{i>j}\frac{a_j}{D+b_i}
 \left(1+\sqrt{\frac{b_i(D+b_i-b_j)}{b_jD}}\right)
\]
and stop this block at the earliest minimizer. Repeat there.
Each endpoint is feasible up to contact. The previous slope remains
feasible for the rest by construction, hence slopes never decrease.
At contact $i$, $c_i>a_i/b_i$ by the positive radical, with $c_i$
the incoming slope.

For any feasible perturbation $\delta$ of the overlaps, $\delta_1=0$.
Convexity at each contact yields
\[
 0\ge\tfrac12\nabla L_i\cdot\delta
 =\sum_{q=2}^{i-1}(c_{q+1}-c_q)\delta_q-(c_i-a_i/b_i)\delta_i .
\]
All nonzero jumps follow earlier contacts. Induction gives
$\delta_i\ge0$ at each contact, including the endpoint. This minimizes
the positive terminal overlap and therefore the objective, also when
the final zero was set aside. For rational data each comparison cancels
$a_j$ and compares rational numbers plus square roots by sign checks
and squaring. There are quadratically many candidates at most. This
counts arithmetic operations. For $(.1,.01,.2,.1)$ the answer is about
$.2140$ versus $.2676$ for alternating lines.

\paragraph{Repeated words on one path.}
For R2 only, we consider an additional requirement outside P. For each fixed tape, the pathwise upper bound continues to hold when repeated occurrences of a replacement word use a common projection. Its change of coordinates from a full word $x$ to $y$ is $U_y U_x^\dagger$ regardless of cut (extend prefixes by a fixed suffix). A repeat after an earlier test is constant on survivors. They share both removed suffixes, so equality of the two replacements for one implies equality for all. Keep the compulsory rank root and informative splits. If they have $k$ charges, the original walk has $j\ge k$ distinct charged labels. For $j>0$ skip free labels and color a spanning tree of the walk graph with two colors. At least $j-1$ edges traversed change color. Assign the two lines by color and identity success to free probes. The original success is at most $V(j)\le V(k)$. Safe projections can be padded outside the plane and free hit projections can contain the plane for ranks at least one and two respectively. The construction enforces the projection identities within each path for a fixed tape. Sequences for different leaves remain independent choices.
\subsection{Memory requirements under identical proper marginals}\label{app:interaction}
For this proposition we allow correlated input distributions with full support. Only the probability weights of the words change. The monitor still observes the time step and the current letter, and the proof system retains all tapes, priors and probes of Section~\ref{sec:adaptive}. The problem is related to extremal probabilities under limited

independence~\cite{peled} and optimization with fixed
marginals~\cite{chenm}. The construction below uses an elementary
centered product.

\begin{proposition}
At nine steps and ten ppm, three laws with identical eight-step marginals yield distinct conclusions at width 16. Under the first law, system P excludes this width. Under the second, P admits a table, whereas every model Q program requires a larger dimension. Under the third, a deterministic program attains width 16. The minimum dimensions $(Q,D)$ are respectively

$(17,18),(17,18),(16,16)$. One program required to cover every
coupling with those eight-step marginals needs exactly 17 dimensions
in Q or 18 in D.
\end{proposition}
\begin{proof}
Take the independent example of Section~\ref{spec} at $r=13/40$ as $P_0$,
so $C=2197/65536000$ and $B=16384/54925$.
On letters $0,1,2,3$ set $u=(-1,1,0,0)$ and $v=(1,1,-1,-1)$.
For $0\le s\le9/20$ put
\[
 P_s(x)=P_0(x)\left(1+s\,v(x_9)\prod_{i=1}^8u(x_i)\right).
\]
Summing out any one letter cancels the perturbation by centering.
In particular $C$ is unchanged. The total variation from $P_0$ is
$128sC$ since the first eight letters all lie in $\{0,1\}$ with
probability $2^8 C$.

Before pricing, the path constraints depend only on ideal answers,
the rank split and the error table. In particular a choice of probe
distribution at one price is also available at any other price, since
the rules quantify over all tapes and priors. No independence of
source letters is needed for this observation.

Price any fixed program or path profile in units of $C$. Its cost
at $s$ is at least $1-s$ times its cost at zero.
Apply the independent-letter results \emph{only at zero}.
Theorem~\ref{main} excludes width 16 in Q whenever
$(1-s)\cdot .4185\ge B$. In dimension at most 15,
Lemma~\ref{cut} at cut seven forces cost at least
$(1-s)\cdot 1.5d>B$ throughout, where $d=2\ln2-1$.
For D at either width 16 or 17 the minimum is exactly $(1-s)/2$.
The lower bound follows from Lemma~\ref{cut} at zero.
Equality follows by recording all decisions through step eight and rejecting every pending history.
Its only error is $W^8$ followed by acceptance. The opposite
tie break has price $(1+s)/2$, exceeding 24 ppm in raw units at $s=9/20$.

The Q construction of width 17 has error $\sin^2(\pi/8)$ exactly on
prefixes $W^7W,W^7R$, independently of the last letter, and zero
elsewhere. Thus its price $1-1/\sqrt2$ applies to every coupling.
Width 18 admits the exact D program. The independent member supplies
both matching lower bounds for a single program covering the class.

At zero, $T>.30609>B$. Reuse the seven-digit vector of
Theorem~\ref{main} unchanged. The $A$ row has zero perturbation,
and in the $R$ row $c=H$. Its new price is
$.3060998-s(x-y)/2=.3060998-.0524263s$. Hence at $s=1/5$
the vector meets the budget, whereas model Q requires dimension greater than 16. At $s=9/20$
the deterministic cutoff meets the budget. For ten ppm even the coarser profile
of Appendix~\ref{moreu} meets the budget at $s=1/5$, at price $.3065-.0495s$.
The three conclusions using the seven-digit profile hold for every
$B\in[.296,.306]$.
\end{proof}

\paragraph{Checking the three decisions.}
The table reports unnormalized errors in ppm, rounded for display. The first two numerical columns give the errors of two common pathwise tables before the budget constraint is imposed. Q16 and D16 denote model Q and model D at dimension 16, respectively. We report a lower bound for Q16, the optimum for D16 and the error of a dimension-17 witness for Q.

\begin{center}\small
\begin{tabular}{crrrrrl}\toprule
$s$ & Seven digits & Three digits & Q16 bound & D16 & Q17 witness & Path excludes 16\\\midrule
$0$    &10.26155&10.27497&14.02961&16.76178&9.81882&yes\\
$1/5$  &9.91005&9.94309&11.22369&13.40942&9.81882&no\\
$9/20$ &9.47067&9.52823&7.71629&9.21898&9.81882&no\\\bottomrule
\end{tabular}
\end{center}
The first yes uses the universal lower bound on $T$, since overpricing
one table would prove nothing. For the coarser table the same 286
local checks apply with a new price. Enumerating all $4^9$ words and
pulling the effects backwards give the same program prices.
Replacing the swap by the identity on the eighth wait changes the deterministic prediction to rejection. For negative $s$, acceptance has lower error. The same domination argument gives $(1-|s|)/2$. On $[-9/20,9/20]$, a deterministic program of width 16 is feasible exactly for

$|s|\ge22157/54925$, including equality.

There is also a continuous transition. The Q and path optima at
width 16 are concave in $s$, being infima of fixed affine prices,
and continuous by the uniform total-variation bound. The feasible
profile set before pricing is compact. For each fixed tape and finite
list, the minimum success is lower semicontinuous by compactness of the
Gram representation. Its upper constraints on success sums are closed,
as are their intersections, with finitely many rank splits.
Thus both optima are attained. On $[0,9/20]$ each crosses $B$ once, the path price
strictly before $1/5$ and the Q price strictly after it. Indeed any
secant from zero to an equality has negative slope, and all subsequent
secants have no larger slope. This argument makes no assumption that
either optimal profile stays fixed as $s$ changes.
\subsection{Consistency of states and tests across layers}\label{app:links}
We impose the full matrix of prefix--suffix probabilities at every cut and vary the collection of updates that must transport the corresponding states and tests. This formulation combines the local consistency perspective of~\cite{atserias} with state Gram matrices from state conversion~\cite{lmrs}. Separate checks share the entire word table and the terminal rank split.

Work under all hypotheses of Theorem~\ref{main}. Write $k=n-1$, $h=k-1$ and $J=\{2,\ldots,k\}$. Write $p(w)$ for the probability
of acceptance specified by an error table and the true label.
For a set $S\subseteq J$ ask for unit vectors $v_{t,x}$ for every
prefix $x$ of length $1\le t\le k$ and acceptance projections
$E_{t,z}$ for \emph{all} suffixes of length $n-t$. Use one space of
dimension $2k$ and one fixed acceptance rank. Require
\[
 \langle v_{t,x},E_{t,z}v_{t,x}\rangle=p(xz).
\]
For each retained step $t\in S$ and letter $a$ require a single
unitary $U_{t,a}$ such that simultaneously for all $x,z$
\[
 v_{t,xa}=U_{t,a}v_{t-1,x},\qquad
 E_{t-1,az}=U_{t,a}^\dagger E_{t,z}U_{t,a}.
\]
Call this condition $L_S$. Passing all proper sets means
$\forall S\subsetneq J\ \exists(v^S,E^S,U^S)$, with the same $p$
and ranks everywhere. It suffices to test all single omissions.
Each omission admits an independent choice of latent states.

\begin{proposition}\label{prop:links}
At width $2k$ the minimum normalized price in Theorem~\ref{main}
is still $T$ if the path calculus is augmented by \emph{every}
$L_S$ for $S\subsetneq J$. Adding $L_J$ instead gives $M$.
\end{proposition}
\begin{proof}
A pure program with projective output passes $L_J$ by pulling back
the output. Conversely, prepare any first-letter vector by a
letter-dependent unitary. Use the retained updates and realize each
last-letter projection by conjugating a fixed output of the same rank.
Thus $L_J$ realizes the whole table. Pure inputs and projective
readout suffice for the minimum by optimizing on the full law.
For the minimum take an optimal program in the padded space. Its
word table and rank split pass both the path and the transport tests.
An arbitrary mixed program or general final effect need not preserve
its table under this reduction.

For the other direction use any six-cell table in the proof of
Theorem~\ref{main} with zero early errors, including the optimum of
Appendix~\ref{app:contact}. Use ranks $k+k$. Omit step $j\in J$.
Before it keep a fresh orthogonal reject--accept pair per step,
swapping the pending axis on a first trigger. At cut $j-1$,
each suffix projection accepts the $j-1$ accepting axes, rejects
the rejecting ones and realizes the required pending probability on
a spare plane by projecting on $\sqrt p\,|{\rm pending}\rangle+\sqrt{1-p}\,|{\rm spare}\rangle$ for desired acceptance $p$. Pad to rank $k$ and pull back to all earlier cuts.
This is possible because $j-1\le k-1$.

After the missing update, if $j\le h=k-1$, use a single pair for
all histories already settled at $j$. Allocate a fresh pair per
remaining step through $h$. At most $1+h-j\le k-2$ pairs are used.
Reserve four further axes indexed by $00,01,10,11$.
Keep a pending axis there until step $k$. For each penultimate
letter, let $a,b$ be the desired acceptance probabilities for an
accepting and a nonaccepting last letter, respectively. Send the
pending axis by a unitary on these four axes to a state with squared
coordinates
\[
 ((1-a)(1-b), (1-a)b, a(1-b), ab).
\]
These four numbers can equally be replaced by
$(1-a-b+c,b-c,a-c,c)$ with $c=\min(a,b)$, as in our executable
witness. The prepared vector is the image of one pending axis, so
extend it unitarily inside these four dimensions. Test the first
or second bit on this space, keep the earlier answers
and pad to rank $k$. Pull back through the retained updates.
If $j=k$, assign each prefix its four-axis state directly, including
the deterministic rows. This also handles $n=3$. In this case and whenever $j=k$,
padding takes place outside the four axes. On the left the padded
projection contributes one accepting direction per occupied pair,
one on the pending plane and $k-j$ unused directions. On the right
the four axes contribute two and the other $k-2$ pairs one each.
Pullback preserves ranks and the same probabilities at every split.
Thus all proper tests pass on exactly the same table.
\end{proof}

There is a short way to see which extra information would invalidate
this construction. If one simultaneous family of cut witnesses shares the entire prefix Gram
matrix at each overlap, and each step preserves it on every
fixed-letter block, equality of Grams gives an isometry on the
corresponding spans. Extend each to a unitary, use the terminal
projections of the last witness, and recover the table by forward
execution. Sharing the full prefix Gram matrices therefore strengthens the interface in the proposition. The separation measures the information required by the specified checks, independently of the time needed to perform them.

\paragraph{Minimal inconsistent groups for a fixed table.}
For the seven-digit profile fix ranks $k+k$ and keep the state,
projection and word-probability requirements as background.
Group the update constraints by (step,letter), one group imposing
the two displayed equations for all prefixes and suffixes at that
step and letter. In the sense of minimal unsatisfiable subsets
\cite{mus}, the smallest conflicting collection of these groups has
size exactly $n-2$. There are at least $2^{n-2}$ such collections.
The unit of this count is a group of scalar equations.

Any smaller collection omits an entire step. Conversely, choose one
accepting letter at each internal step. Use these letters for all
common accepting suffixes in the accepting comb (fix an arbitrary
accepting first letter). At cut $k$, let $E$ be the span of the $k-1$
prefix vectors with a first acceptance before $k$ followed by these
chosen letters. They are orthonormal since one can undo their common
letters and use a rejecting suffix to distinguish any pair with zero
error. Write $u,v$ for the vectors of $W^k$ and $W^{k-1}A$ with the
chosen last trigger. Projections $P,Q$ for an accepting and rejecting
completion both fix $E$. Thus $\|\Pi_E u\|^2\le y$ by $Q$.
Undoing the last chosen update on $E,v$ and asking for rejection
followed by nonacceptance gives $\|\Pi_E v\|^2\le H$.
Since $P-\Pi_E$ has rank one, splitting along this line, $E$ and
the kernel of $P$ gives, as in Appendix~\ref{moreu},
\[
 \sqrt{(1-x-y)(1-a-H)}-\sqrt{yH}-\sqrt{xa}
 \le|\langle u,v\rangle|
 \le\sqrt{y(1-b)}+\sqrt{(1-y)b}.
\]
The right inequality uses $Q$. The left side exceeds $.59219$
while the right side is below $.55506$. Only the chosen forward
state equations and the background probabilities were needed.
This contradiction excludes this table. The spectral argument in
Theorem~\ref{main} excludes all implementations with sufficiently small average error.

\paragraph{Group budget for excluding all feasible error tables.}
Write $\mathcal P$ for the path constraints before pricing at
total rank $2k$. Unused dimensions can be added to either rank.
For $S\subseteq J\times\{0,1,2,3\}$ now impose the two transport
equations only for the listed pairs, retaining all cut constraints.
Write $\mathcal W_S(p,r)$ for the resulting witness space. Define
\[
 T_m=\min_{(p,r)\in\mathcal P}
 \left\{\frac{1}{C}\sum_w\Pr(w)|p(w)-f_{\rm spec}(w)|:
 \ \forall S,\ |S|\le m\ \Longrightarrow\
 \exists\,Z_S\in\mathcal W_S(p,r)\right\},
\]
where $f_{\rm spec}$ is the Boolean label and $r$ the acceptance rank.
All matrix variables range over compact sets and the equations are closed.
Projecting away the witnesses preserves compactness. For paths use
the closedness argument of Appendix~\ref{app:interaction}. The sets
are nonempty by restriction of a program. This is the path optimum
with all tests
using at most $m$ time--letter groups, with fresh states and
projections per test, one rank split and one word table. Put $h=n-2$.
Then
\[
 T_{h-1}=T,\qquad T_h\ge 2\ln(3/2)-1/2,\qquad
 T_{2h}\ge .4185,\qquad T_{3h}=T_{4h}=M .
\]
These bounds quantify the minimum admissible error for each system. The computational cost of solving its tests is a separate quantity.
The endpoints $h-1,4h$ follow from Proposition~\ref{prop:links}.
The other steps need less information.

For a candidate of price below $1/2$, both ranks are $k$ once $h$
groups are available. For each side run the comb of Lemma~\ref{cut}
at cut $h$. After fixing each tape, only the selected trigger at each
step $2,\ldots,h$ must be undone. The suffix tests themselves are
already present at the earlier cuts. Choose the corresponding
local witness, pull these tests to cut $h$ and apply the root
inequality there. Its left side is the same rank on every tape.
Its costs use the same word probabilities on every tape. Average
to obtain the lemma's rank conclusion since $1.5d>1/2$.
For $h=1$ this needs no update.

Next take the accepting comb at cut $k$. Each tape requires only the
$h$ selected accepting updates, one per step. In the local witness
use the actual cut-$k$ projections for the two completions and
undo the chosen accepting updates for all earlier probes. No
reject update is needed to \emph{ask} a rejecting suffix at a cut.
The pending leaf has weight $1/2$, all others weight one.
The two tangent intercepts are $2\ln(3/2)-1/2$ and $d$.
Both completion costs and all earlier costs have combined density at
most $1/C$, by disjointness and the penultimate accepting mass $1/2$.
Thus the root inequality gives
$dk\ge dk+2\ln(3/2)-1/2-B$ after averaging, as in
Appendix~\ref{moreu}. In particular $h=7$ is the least group
budget ruling out U1 and U2 when starting from P. With the original conditional tape one can even use the
one-sided bound $(3-\sqrt 5)/2$ from Appendix~\ref{moreu}:
the same accepting updates suffice for its two final splits, including
the common overlap used on both completions. We next show that the
simpler half-weight proof can use very few distinct checks.

\paragraph{Two and eight checks for U1 and U2.}
A group counts one update. A check here selects one accepting update
per internal step. There are $2^7$ possible selections at horizon nine.
Two selections suffice for U1 and eight for U2.
These numbers are minimal for pointwise domination with this comb
and these leaf weights.

If $B<2\ln(3/2)-1/2<3/8$, the original path rules alone
force ranks $8+8$ by the cut-$h$ Gao argument in Theorem~\ref{main}.
No extra rejecting check is needed. Write $a_t$ for one selected
accepting letter at step $t$. In U1 use one fair coin for all
$a_2,\ldots,a_8$ (all 2 or all 3). In U2 use three independent
fair coins for $a_2$, $a_3$ and the entire block $a_4,\ldots,a_8$.
Sample the first letter within class and the completions as before.
These coins select proof obligations, not program randomness.

To check domination compare with the original independent tape.
For a charged prefix containing $l>0$ selected letters in the tied
block, the concentration factor on a surviving word is $2^{l-1}$.
The mass of that run of accepting classes relative to waits is $2^l$.
Thus even after paying for the concentration a factor two remains
for the half-mass final class. Outside the tied block any accepting
class has at least the wait mass. Every triggered completion touches
the block and the pending leaf has half weight. An earlier rejection probe
needs no factor two, as its support before tying already has mass
at least $C$ and contains the same run factor. Disjointness is unchanged.
This reasoning also gives two checks at arbitrary uniform horizons.

For necessity let $\pi$ be the law of the selected internal sequence.
On prefix $W^7a_8$ the two completions have total charge
$2\Pr_\pi(a_8)$ against capacity one in units of $C$.
Hence each ending has probability exactly $1/2$. On prefix
$Wa_2\cdots a_8$ the same two charges give
\[
 2\pi(a_2,\ldots,a_8)\le ((1/2-r)/r)^2 .
\]
Here $r$ denotes the source parameter. In U1 this allows one atom per
ending. In U2 three atoms cannot supply half since
$3(179/321)^2<1$. This proves necessity even with arbitrary
distributions over the permitted final letters. The executable check
finds peak one on 91,072 charged words for U1 and 104,096 for U2,
versus 110,248 each with independent choices. Reusing the U1 tape
on U2 overloads a word by a factor $(321/179)^2$.

\paragraph{Recovering stronger bounds.}
Next select both triggers per internal step on the same tape.
For the spectral proof of Theorem~\ref{main}, the two old families
at cut $h$ can now be undone on either side. The selected triggers
at $k$ transport the old families and the same pending vector into
their respective rows. The pending prefix at $k$ needs no wait
update, since the spectral minimum applies to any unit vector.
The probes with a wait marker at earlier cuts are available as
suffix projections. The two last-letter projections are common to
all rows within this witness. The disjoint charging and spectral
estimates thus hold before averaging. Their scalar lower bounds
are uniform in the witness, so sharing the word table suffices to
average them and obtain the stated price.

At $3h$, retain the rejecting letter, the wait and one accepting
representative per internal step. Draw each representative independently
from its conditional law given acceptance. For a fixed draw take its
local witness. Realize the first and final steps as in
Proposition~\ref{prop:links}. At each internal step use the selected
accepting unitary for both accepting letters. On every word the
program now realizes the table entry for the word with internal
acceptances replaced by their representatives. The true label is
unchanged. Averaged over the draw and an independent input, the
replaced word has the original product law. Hence some fixed draw gives
a genuine program at most as expensive as the table. This proves
$T_{3h}\ge M$. The reverse inequality follows by restriction.
The representatives are fixed in the chosen program, with no private
random seed. The argument permits witnesses to vary across draws and allows arbitrary dependence among word errors.

The averaging argument requires only invariance under this
replacement kernel. The correlated family in
Appendix~\ref{app:interaction} retains that invariance: on an internal
acceptance the contrast vanishes and its two letters remain equiprobable.
Uniform single-step marginals alone are insufficient. From the uniform
three-letter product multiply masses by $1+f(x_2)g(x_3)/2$, with
$f=(0,0,1,-1)$ and $g=(1,-1,0,0)$. Replacing internal acceptances
by a fair representative changes the probability of $(x_2,x_3)=(2,0)$
from $3/32$ to $1/16$. This refutes that averaging argument on
arbitrary sources, without deciding their minimum width.

\paragraph{Matrix checks.}
We used Householder completions and checked every word at every
cut for each omission at lengths three through five, for the
seven-digit profile and a second asymmetric table including zero
and unit errors. Independent complex basis changes at each cut
preserved the equalities to within $10^{-12}$. Deleting a transport
equation can conceal a change of inner product: before the omitted
step compare all accepts with all waits. After a common acceptance
their states coincide in our construction if $j<k$, or have positive
overlap at $j=k$ for the seven-digit table. This rules out this
particular gluing only. Separately, reconstruction from complex Grams
reproduced all 256 words of a four-step program. Absolute inner
products do not suffice: conjugating the normalized vectors
$(1,0),(1,1),(1,i)$ reverses the nonreal cyclic product of overlaps,
which is invariant even under individual changes of phase.
The nine-step integer check covers all $7\cdot4^9$ gap--word pairs.
It checks the probability identities, leaving unitary extension to
the proof above.

\subsection{Minimum support of half-weighted local certificates}\label{app:support26}
Use $k=n-1$ and $W$ for the waiting letter locally.
Keep the accepting comb, its two complete final-class probes,
the half-weight pending leaf, unit weights elsewhere and
pointwise domination by the source in units of $C$.
The first letter within class and free completions are sampled as in the comb proof. Count distinct choices of one accepting update at each
internal step. Assume independent letters with
$(r_i,r_i,1/2-r_i,1/2-r_i)$ on steps $i\le b$,
$1/4\le r_i\le1/3$, and uniform letters thereafter,
where $b\ge1$ and $n\ge2b+1$. Put
\[
 \gamma_i=(1/2-r_i)/r_i,\qquad
 G=\prod_{i=2}^b\gamma_i,\qquad K=\lceil 1/G\rceil .
\]
The minimum support for this proof is exactly $2K$.
The minimum is taken over certificates using the specified comb, leaf weights and pointwise domination rule.
For U1 and U2 the rank split already follows from
the path tests ($4B<1.5$).

To see necessity, let $\pi$ be the law on internal selections.
Both completions on $W^{k-1}a_k$ cost a full unit for this
triggered leaf. Their sum gives $2\Pr(a_k)\le1$ for each ending,
hence each has probability $1/2$. On $Wa_2\cdots a_k$ the
same two charges give $2\pi(a_2,\ldots,a_k)\le G$.
Each ending needs at least $K$ atoms.

For sufficiency, draw the ending fairly and independently choose
one of $K$ distinct binary strings of length $b-1$ uniformly.
Use its bits to choose among the two accepting letters on
steps $k-b+1,\ldots,k-1$. All other internal choices are fixed
accepting letters. There is room since $K\le2^{b-1}$ and the code
starts strictly after step $b$. Sample the first letter within
class and all free suffixes as before.

Compare actual charged words to all waits up to step $k$.
A charged run starting after step $b$ has relative mass one at
each specified accepting letter. Its final completion costs at most
the available half per class thanks to the fair ending, and an
earlier rejection costs at most one. The pending leaf has half weight
on each completion. A run starting on steps $2,\ldots,b$ has
relative mass at least $G$. If it reaches step $k$, it specifies
the whole code and ending, so its charge per class is at most
$1/(2K)\le G/2$. Otherwise let its rejecting probe be on step
$j+1\le k$ and put $d=k-1-j$. At most $2^d$ codewords can share
the observed part, and the unused steps through $k$ contribute
at least $3^d$ in relative mass. Thus the charge is at most
$2^d/K\le 3^d G$. For a run starting on step one its additional
factor of $1/2$ is covered by $\gamma_1\ge1/2$.
An empty run in an early probe costs at most one.
The original comb supports remain disjoint.
In particular U1 and U2 need two and eight checks, respectively.
The tied-coin choices in the text attain the same counts with
a different choice of code. Reusing the U1 choice on U2 overloads
a word by $(321/179)^2$. \space

\subsection{Separation under discounted tree tests and local consistency checks}\label{app:gap26}
Use the assumptions and notation of Theorem~\ref{main}. Write
$\mathcal L_m$ for all local checks on at most $m$ time--letter groups,
and $\mathcal O$ for all checks omitting at least one entire internal step.
For every
\[
       7/20\ \le B < 2\ln(6/5)
\]
there is a common budget-feasible table and rank split passing Dsc and
$\mathcal O$ simultaneously. Yet P with $\mathcal L_h$ excludes
width $2k$. Consequently even starting from Dsc, the least group
budget for exclusion is $h$, since every set of at most $h-1$
groups omits a step. This counts groups \emph{per check}.

\begin{proof}
Give rank $k$ to each answer. Use zero error through the early
triggers, in the sense that every word with a trigger by $h$ is
correct. In the six remaining cells of Theorem~\ref{main} put
\[
        (x,y,a,b,c,H)=(1/5,1/5,1/20,1/20,1/20,1/20).
\]
The normalized price is $7/20$. The omitted-step construction in
Proposition~\ref{prop:links} realizes the very same probabilities.
Fix a deterministic rank test.
To count roles at a cut $t<n$, partition its prefixes by the
position of their first trigger or absence of a trigger.
A settled trigger must have the compulsory answer. Two prefixes
in the same part cannot be distinguished: before reaching that
position all undone symbols are common, and if the trigger itself
can be undone the remaining prefixes coincide. Inserted letters
are common on the branch and do not change the argument.
This gives at most $t+1$ leaves. At a terminal cut with several
leaves the last symbol must be common to make any informative
replacement. Delete that symbol for counting, retaining its cost
as the compulsory completion. Thus overflow requires all roles
at $k$. The wait and newest-trigger histories cannot both undo
their different last letters. A changed final class must first
isolate waiting. To separate the newest two triggers one must
then undo their common last trigger and use an opposite outcome
from pending on the final two steps. The newer history is still
pending before this query, so this costs $.05$ or $.20$ as defined
below. These arguments apply after any subcode restriction.
 Up to $k$ leaves all its bounds
are automatic. With more leaves the mandatory-probe argument in
Appendix~\ref{twocert} leaves exactly $k+1$ roles. Bound each of
the $h$ earlier leaf rewards by one even if an extra probe charges
it. The two remaining lists include $(s,s)$ and $(t,t,j)$ in this
order as subsequences, with $s=1/5$, $t=1/20$, $j\in\{s,t\}$ and the first
entry the compulsory root. Alternating lines on these occurrences
give at most
$(1-s)(1-2s)^2+(1-t)(1-2t)^4=182259/200000<1$.
$j=t$ gives the larger last factor. Extra occurrences use
fresh factors, proving all P bounds.

For $j=s$ monotonicity of $f$ suffices once $j=t$ is handled. For the root discount it remains to prove
$f((1+\lambda)s)+f((2+\lambda)t)\le 1+f(\lambda)$.
Write $G(u)=2\ln(1+u)-u$ for $u\in[0,1]$ and
\[
 J(\lambda)=G((1+\lambda)s)+G((2+\lambda)t)-G(\lambda).
\]
Throughout $[0,1]$, $J''\ge 1/2-2s^2-2t^2=83/200$.
At $3/4$, $J'=-85/9828$ and $J>11/10000$.
To verify this use ten terms of
$\ln(1+x)=2\sum_{i\ge0}v^{2i+1}/(2i+1)$,
$v=x/(2+x)$, with tail at most $2v^{21}/(21(1-v^2))$.
The quadratic lower tangent gives
$J\ge J(3/4)-J'(3/4)^2/(2\cdot83/200)>1/1000$.
This covers all discounts including one. The two contributions to the normalized positive excess sum
to at most one: both arguments are below $\lambda$ or at most
one excess is positive. For ordinary F use $\lambda=1$.
For priors use the unit cap and all subcodes. For the ordinary whole-space test split at its first
informative query and count that query once in each respective
rank branch. Additional unary probes preserve this upper bound. Take scalar bounds
before averaging over the tape, using convexity for aligned lists.

Here is an explicit failed alternative. Set $(s,t)=(.22,.04)$.
Use prefixes $W^i A^{k-i}$ and a compulsory accepting completion.
Replace that letter by rejection to isolate $W^k$. For
$j=k-1,\ldots,1$ undo the common accepts to cut $j$ and
insert rejection followed by accepts. These are legal probes.
The two charged lists are $(s,s)$ and $(t,t,t)$ and every other
list costs zero on this tape. At $\lambda=.77$ the corresponding
$J<-.00425$ rejects this table of price $.34$, without deciding
the budget. In general earlier leaves can pay: for $n=4$ at cut
three use $AAA,WAA,WWA,WWW$, then after separating the two
late leaves undo to cut one and ask $WRR$. On $W$ this first
triggers at step three.

Conversely $4B<1.5$ forces rank $k$ on each side by P at cut $h$: the sum of the undisturbed costs is at most $B/1.5$ in expectation per side, and Gao loses at most four times that. Hence both integer ranks exceed $k-1$.
Use the accepting comb above, retaining the chosen acceptance
update on steps $2,\ldots,k$. In each local witness give unit
weight to every triggered leaf and half to the pending leaf.
The two completions use the same states.
Each trigger has a common chosen suffix on its surviving branch. Cancel it to express every earlier split on these very vectors. No rejection update is needed for a suffix query. Let $\ell$ be the smallest Gram eigenvalue of the $k$ triggered
states. The splits among them cost at least $d f(\ell)$ by the
unit comb estimate in Theorem~\ref{main}. For the two last-letter
projections the common squared overlap of the pending state with
their triggered span is $p$. The deficient accepting projection
and the opposite split together cost at least
\[
 \ell+\tfrac12-\tfrac12\left(
 \sqrt{(\ell-1/2)^2+2\ell p}+
 \sqrt{(\ell+1/2)^2-2\ell p}\right)
 \ \ge\ \ell+\tfrac12-\sqrt{\ell^2+1/4}.
\]
Use the two eigenvalue bounds in Theorem~\ref{main} at weight
$1/2$ and concavity of the square root. The inequality remains
valid for a dependent family. Total cost is therefore at least
\[
 \min_{0\le\ell\le1}\{df(\ell)+\ell+1/2-\sqrt{\ell^2+1/4}\}
 =2\ln(6/5),
\]
with the scalar minimum at $\ell=2/3$ since the derivative is $\ell(2/(1+\ell)-1/\sqrt{\ell^2+1/4})$. At rank loss take $\ell=0$ and retain only the comb bound $d$. The scalar minimum is a lower bound on the error of any feasible program. Average these costs. Their
word charges are exactly those of the half-weight comb. Hence
the cost cannot exceed $B$, a contradiction.
\end{proof}

For nine uniform letters at $5.5$ ppm, $B=.360448$ and the same
two tied choices as in U1 suffice. For a fixed ten ppm take the first
three biases in $[.304,.308]$ independently and all later steps
uniform. Then $.35046<B<.36449$. The six choices of
Appendix~\ref{app:support26}
(use three two-bit codes followed by either ending) suffice for
this entire box. The minimum support size refers to the specified charging rule. In both examples Theorem~\ref{main} gives dimensions 17 in Q and 18 in D. The seven-group threshold applies to the local checks defined above.

\paragraph{Stronger bounds from reweighting the same checks.}
Reweighting the initial splits strengthens the bound obtained with unit weights.
For the full independent tape, the one-sided calculation in
Appendix~\ref{moreu} already yields $(3-\sqrt5)/2$ with the
same number of groups per check. For sparse tapes we choose weights adapted to the support and obtain a bound above $.3704$ with two or six choices. In the uniform case, fixing steps two through seven and randomizing only step eight suffices. The resulting separation extends to $5.6$ ppm.

For clarity, a split at $j$ compares the $j+1$ histories beginning
$W^i A^{j-i}$, $0\le i\le j$, by inserting rejection at $j+1$
with a free tail. Multiply its charges by $9/4$ for $1\le j\le6$
only. For uniform letters the original load on each such cylinder is
at most $1/4$, since at least one uniform step remains through step eight.
In the box put $G_*=(48/77)^2$. Relative to waiting, the first
acceptance on step one costs at most one after sampling its representative.
The specified accepts on steps two and three together cost at most
$1/G_*$. Rejection costs one and a free step through step eight costs
at most $1/3$. For $j\le5$ the last two such steps are uniform and
free, giving load at most $1/(16G_*)$. For $j=6$ a nonempty run
specifies the step-six bit, with probability at most $2/3$ on the
codes $00,01,10$. An empty run costs at most $1/4$. Thus the
new peak on early splits is bounded by $9/(24G_*)=5929/6144$.
Weight $5/2$ would fail on $W222220$ at the upper corner.
The step-seven split and both completions keep their original weights.
These are word bounds since a free tail has its source law.

Let $1-u$ be the least Gram eigenvalue before adding the newest
trigger and $1-l$ the least afterwards. Then $0\le u\le l\le1$.
The first six splits cost at least $9u^2/16$. The seventh costs at
least $l(l-u)/(2-u)$. Completing the square gives at least
$7l^2/18$ together. Write $g(t)=t+1/2-\sqrt{t^2+1/4}$.
As in Appendix~\ref{moreu}, the secant slope
$(g(1)-g(1-l))/l$ is bounded by $.106+.146l$ on the first half
and by $-.024+.406l$ on the second. Adding the terminal cost
$g(1-l)$ gives at least
\[
 g(1)-\frac{.106^2}{4(7/18-.146)}>.3704.
\]
For $l=0$ take the continuous limit. At these budgets $4B<1.5$
still forces the ranks by P. This refinement changes neither the
number of groups per check nor the stated scope of support minimality.

\paragraph{Decision map at width 16.}
Here + means existence of a passing table, and $-$ excludes all
affordable tables. O adds all proper-step checks to Dsc. L adds
all seven-group checks to P. S denotes exclusion by the common
spectrum of the global program, with + indicating a real witness
instead. An implementation can be optimized on average before
forming its table.
\begin{center}
\begin{tabular}{lrrrrrrrr}\toprule
Law and budget (ppm)&P&F&Dsc&O&L&S&Q&D\\\midrule
U1, uniform 4.72&+&$-$&$-$&$-$&$-$&$-$&17&18\\
U2, $.321$, 10&+&$-$&$-$&$-$&$-$&$-$&17&18\\
Uniform 5.5 or 5.6&+&+&+&+&$-$&$-$&17&18\\
Uniform 10&+&+&+&+&+&+&16&16\\
Three biases in $[.304,.308]$, 10&+&+&+&+&$-$&$-$&17&18\\
\bottomrule\end{tabular}
\end{center}
Theorem~\ref{main} brackets the optimum for P. For F, Dsc and the linked systems, the bounds determine the width decisions at the specified budgets. In the box the table

cost is largest at $.308$ throughout (below $9.987$ ppm), whereas
the weakest lower guarantee is at $.304$ throughout (above $10.16$
ppm after repricing). One group on step $t$ covers $4^{t-1}$
prefixes and $4^{9-t}$ suffixes in its two transport equations. \space\space
\section{Rank Bounds and Joint Realizability}\label{moreu}
\paragraph{A one-sided comparison.}
Return to the assumptions of Lemma~\ref{cut} with $n\ge3$ and uniform last two steps. Take $\beta=2$ if $\alpha_{k-1}\ge2w_{k-1}$ and one otherwise. Define $L_1=.3723$, $L_2=(3-\sqrt5)/2$. For $B<1/2$ and width $2k$ the two ranks are again forced. The following argument gives $B\ge L_\beta$.
Write $W,A,R$ for wait, accept and reject. On the accepting tape at $k$ write $u_i$ for the state after $i$ waits and $k-i$ accepts. Each undo is common on its current subset, so previous tests can all be expressed at this cut. Let $\mu$ be the least Gram eigenvalue for $u_0,\ldots,u_{k-2}$ and $\lambda$ that after weighting these states by $\beta$ and adding $u_{k-1}$ at unit weight. The following charges in units of $C$ have expected sum at most $B$.
\begin{itemize}
\item Splits isolating $u_j$, $1\le j\le k-2$, cost at least $4df(\mu)\ge(1-\mu)^2$. Every prefix class $W^i A^{j-i}R$, $i\le j$, has mass at least $C_{j+1}\ge4C$. For a singleton $\mu=1$.
\item At $j=k-1$, the old prefixes accept on step $k-1$, with weight $\beta$ each. The new prefix has weight one. Thus this split costs at least $(\beta\mu-\lambda)(1-\lambda)/(1+\beta\mu)$.
\item Each last-letter completion has the same weights on triggered histories and half for $u_k$. Acceptance loses at least $z$ by the rank constraint. Nonacceptance costs at least the split bound. Both use $a=\lambda,t=1/2$ and the \emph{same} $p$. Concavity of the square root gives a combined cost at least
$g(\lambda)=\lambda+1/2-\sqrt{\lambda^2+1/4}$.
\end{itemize}
All supports are disjoint as in Lemma~\ref{cut}. These are costs on undisturbed states. Bounding their sum from below on each tape gives $L_\beta$ as a lower bound as shown next, proving the exclusion.

\paragraph{Error contributions of the final two splits.}
Write $u=1-\mu$, $l=1-\lambda$. The cost preceding the two completions is at least
\[
 u^2+l\,\frac{\beta(1-u)-1+l}{1+\beta(1-u)}.
\]
For $\beta=1$, $u\le l$ by interlacing. The fraction is
$l/2-u(2-l)/(2(2-u))\ge l/2-u/2$, giving at least $7l^2/16$ overall.
For $\beta=2$ the bound follows immediately if $u\ge2/3$, since $u^2>g(1)$ and the split cost is nonnegative. Otherwise the fraction equals
$(1+l)/3-2(2-l)u/(3(3-2u))\ge(1+l)/3-0.8u$.
Completing the square gives $l/3+(1/3-0.16)l^2$.

The slope $S(l)=\int_0^1 g'(1-xl)\,dx$ is convex because $g'''\ge0$ on the unit interval. At $0,1/2,1$ it is bounded above respectively by $.106,.179,.382$ (square the radicals). For $\beta=2$, the chord $.106+.276l$ lies below $1/3+(1/3-.16)l$ at both ends. Thus the cost covers the entire deficit $lS(l)=g(1)-g(\lambda)$. For $\beta=1$ interpolate separately on each half. On the second, $S(l)\le-.024+.406l\le7l/16$. On the first the total is at least
\[
 g(1)+(7/16-.146)l^2-.106l
 \ge g(1)-.106^2/(4(7/16-.146))>.3723.
\]
Even charging every triggered prefix just once at every split gives
$\min_{0\le x\le1}(df(x)+g(x))=2\ln(6/5)$. The derivative is
$x(2/(1+x)-1/\sqrt{x^2+1/4})$, changing sign at $2/3$ in the interior. The improvement uses the higher probability of earlier probes.

\paragraph{Comparison of rank bounds.}
Use the prefixes and completions of Lemma~\ref{cut} at cut eight, on both U1 and U2. Enumerating the $3^9$ class words recovers all 53 probe occurrences on each side, each with unit conditional mass. Scaled by $C$, peaks on triggered completions, pending completions, and earlier probes are $(2,2,1/2)$ on rejection and $(1,2,1)$ on acceptance. The last two categories on the trigger comb are charged on different actual words. We obtain the following certified rank lower bounds.
Table~\ref{tab:ranks} reports the resulting rank bounds. We give the calculation and the range of the weight search below.

Use $2B$ as total charge for either side at cut eight. At cut seven use $B/(4h_7)$ with $h_7=3/8$. KMW uses a common parameter from 0.10 to 4.00 in steps of 0.01. Price root, last wait separator and all other tests at first, last and interior rates respectively (conservative for a final interior test). The unit parameter already obtains this result. The search gives constructive rank lower bounds. The ceiling requires a witness that satisfies all admissible tests.

For the pair reduction form the subnormalized pure states $P u_i$ inside the correct root projection. For each pair use the first separating column on their common path. With wrong projector $E$, root loss $a_i$ and split loss $l_i$,
\[
 \|EPu_i\|^2\le (1+\eta)l_i+(1+1/\eta)a_i
\]
by the triangle inequality and Young's inequality. Sum both sides of each pair error, multiply by the pair constant, and add $\sum a_i$ once to account for missing trace. This bounds $m-r$ from above since correct discrimination mass cannot exceed rank. The separator at cut $t$ is charged $t$ times on the isolated leaf and once per other remaining leaf. A root appears $m-1$ times. Use the maximum weighted density over the disjoint actual supports. We minimize that price with common $\eta$ from 0.01 to 12 in steps of 0.01. Constants eight and four from~\cite[Thm.~3.1]{cl} and~\cite[Thm.~1]{ll} both give the displayed best bounds. Using 3.543 throughout as a sensitivity approximation to the nine-state coefficient in the independent manuscript~\cite{kol} gives the same integers. No theorem depends on that manuscript.

\paragraph{An intermediate tree comparison.}
For the half-weight bound put $b=2\ln(3/2)-1/2$, $k=n-1$. Weight the triggered leaves by one and the pending leaf by half on the accepting side. Both completions and every earlier probe now cost at most $1/C$ in load. The supporting lines of $df$ with slopes $-1,-1/2$ have intercepts $d,b$ respectively. With rank $r_A$ the root argument gives $dr_A\ge(n-1)d+b-B$. With clipping the exclusion extends to $B<b_n=b+nq(1/(2n))$, where $q(u)=u-2\ln(1+u/2)$. For $n=9$ the resulting necessary costs on U1 and U2 exceed 4.84846 and 10.26358 ppm. Use the rejection rank at cut $k-1$ in both cases. Both thresholds lie below $d$ since $q(u)\le u^2/4$.

To strengthen this last inequality, suppose $r_A\le n-1$. On each tape send the pure density of each leaf, times its weight, up the comb below the compulsory root. For cumulative wrong effect $L$ including the root, value a message $A$ at
$\tr((I-L)A)-H(A)$.
By Lemma~\ref{det}, summing child matrices does not decrease the sum of values at the parent. Clip each eigenvalue $1+u>1$ to one. This gains at least $q(u)$ since $L\succeq0$. At most one eigenvalue overflows per merge by rank-one interlacing, as one child is a leaf. Pad the final spectrum to $n$ with zeros. With smallest eigenvalue $v$, the top value is at most
$(n-1)d-2(v-\ln(1+v))$
by the rank bound on $P$ and spectral alignment. The initial trace $n-1/2$ implies $\sum u+v\ge1/2$. As $2(v-\ln(1+v))=q(2v)\ge q(v)$, convexity over $n-1$ possible overflows and $v$ gives a deficit of at least $nq(1/(2n))$. The expected initial value is at least $(n-1)d+b-B$, a contradiction.

\paragraph{A common error profile at reduced precision.}
Use zero word error except after $n-2$ initial waits. With rows wait, accept, reject on step $n-1$ and columns accept, other on step $n$, use
\[
 \begin{pmatrix}x&y\\a&b'\\c&h\end{pmatrix}
 =10^{-3}\begin{pmatrix}240&141\\26&41\\49&49\end{pmatrix}.
\]
The six masses divided by $C$ are $(1/2,1/2),(1,1),(1/2,1/2)$, hence total price $0.3065C$. Let $S(z_1,\ldots,z_l)=(1-z_1)\prod_{j<l}G(z_j,z_{j+1})$, where
$G(u,v)=(\sqrt{(1-u)(1-v)}-\sqrt{uv})^2$.
This is success on alternating lines and decreases in each argument here. Extra probes act on a separate tensor factor with the prescribed individual losses. They can only multiply this constructed success by at most one. This avoids any monotonicity assumption about deleting projections.

The role count in Appendix~\ref{twocert} applies to either terminal rank. A tree attaining all $n$ roles must separate the pending prefix from the newest trigger by an opposite completion at cut $n-1$. Distinguishing the two most recent triggers then requires an opposite two-step probe at cut $n-2$.

The $n-2$ early roles contribute at most one each. For pending and the newest trigger these mandatory probes together give
\[
 \begin{array}{ll}
 A:& S(x,y)+S(a,b',\min(y,c,h)) < 0.999562,\\
 R:& S(y,x)+S(h,c,\min(x,a,b')) < 0.999025 .
 \end{array}
\]
Hence $n-1$ suffices on either side even with arbitrary priors. For an unrestricted tree the first informative split gives two such root problems. Earlier constant tests can again use separate factors. Single leaves are trivial. For aligned leaves an average keeps the same sum bound. With changing subcodes apply the bound before averaging. A single word-error vector satisfies all these bounds, with a separate minimizing geometry for each path. Aligned tape averages use the direct sum argument above.

\paragraph{Concrete checks.}
For the coarse profile and one-sided bound use U1 and U2 as defined in Section~\ref{spec}. Both were selected within the comparison interval during development. The table gives ppm for $C=1/65536$ and $33076161/1024000000000$. Round lower bounds down and all other computed costs up.
\begin{center}
{\small\setlength{\tabcolsep}{3.5pt}\begin{tabular}{lrrrrr}\toprule Case & Budget & D cutoff 8 & Q17 & Q16 necessary & Path price\\\midrule
U1 & 4.72 & 7.62939454 & 4.46919585 & $\ge 5.82833879$ & 4.67681885\\
U2 & 10 & 16.15046924 & 9.46072585 & $\ge 12.33786062$ & 9.90023765\\
\bottomrule\end{tabular}}
\end{center}
The minimum dimensions of 17 in Q and 18 in D both require five bits. The vector used for the ceiling is a simultaneous solution of the relaxed inequalities. The optimization permits a separate minimizing projection sequence for each leaf. The separation at width 16 concerns the strength of the certificates. An exploratory distribution family gives a difference between four and five bits between Q and D (Appendix~\ref{moreu}). At ten ppm under uniform letters both minima are sixteen. Requiring perfect decisions on every trigger through step seven can itself cost a bit. At a separate illustrative budget of 6.3905 ppm, width sixteen suffices only if earlier errors are allowed (Appendix~\ref{early}).

We independently reconstruct the ceiling by propagating suffix columns of (answer, error) backwards through the reference machine, remembering the late row when needed. A Bellman key stores the cut and a map from possible residual states to ordered lists of positive charges. At stop dominate each list's $S$ separately. At undo pull the map back by each letter. At split append each state's charge and dominate the sum for both answer restrictions. Constant optional tests can be assigned the extra factor above. Check every rank root with its own first charge and every unrestricted start. The 286 nonempty rows give upper bounds $7.999025,7.999562,15.998586$ by directed integer roots. Literal enumeration of prefixes and completions agrees at three to five steps. The witness is specific to individual inference. Even two late states contradict it if required to fit the same geometry as the early leaves (Appendix~\ref{moreu}).
\paragraph{Joint realizability of the two leaf states.}
Discrimination profiles~\cite{wei} suggest retaining compatibility constraints. Here is an explicit obstruction for the two error assignments tested. Use the fixed accepting tape with seven early trigger states, the waiting state $u$ and newest trigger $v$ at cut eight. The early states are orthonormal since every separating test between them is perfect. Their span $E$ is accepted by the root $P$, by the second completion and by a two-step reject probe (reject then nonaccept). The latter acts after canceling the common trigger on the triggered branch. Thus $\|\Pi_Eu\|^2\le y$ by the second completion and $\|\Pi_Ev\|^2\le h$ by the two-step test. If $P$ has rank eight then $P-\Pi_E$ has rank one. Split the overlap along this line, $E$ and the rejected space. The second completion gives the other inequality:
\[
 \sqrt{(1-x-y)(1-a-h)}-\sqrt{yh}-\sqrt{xa}
 \le|\langle u,v\rangle|\le\sqrt{y(1-b')}+\sqrt{(1-y)b'} .
\]
The lower side exceeds 0.59457 and the upper side is below 0.55539. The alternative six entries $(250,143,24,40,48,48)/1000$ cost $0.3085C$ and give Bellman caps below $7.994517,7.994462$ but also violate the overlap constraint ($0.59022$ versus $0.55567$ with outward rounding). The overlap constraint thus excludes both specified profiles under a common pure-state realization. The certificate ceiling involves optimization over all budget-feasible profiles.

\paragraph{Identity constraints with unequal charges.}
Fix a tape. Use the distinct mandatory replacement labels in their order of first occurrence. Repeats cannot have split a surviving set. The compulsory root is first. The first mandatory opposite completion is the first informative split and the two-step separator is the next one on the triggered branch. All other labels use a separate plane with one line per label, fixed on repetitions. On the mandatory plane the first two labels with charges $i,j$ have opposite signs. For the third, of charge $l$, use the sign opposite the immediately preceding mandatory label. If this predecessor is the second, the original bound follows. Otherwise there is an extra return to the first. In both coarse profiles and the seven-place profile
$G(i,j)G(i,l)\le G(j,l)$
for these triples (substitute the three possible charges, or evaluate with directed square roots). Subsequent projections cannot increase the norm. In a whole-space proof the initial constant probes cannot duplicate a mandatory informative label. Both planes fit by tensor product, with rank-two success projections padded to $k$ outside the active four-space in dimension $2k$ ($k=8$ here). This refinement is per tape and per path. With unrestricted width, a program can retain a reversible word register, XOR each letter into its own position and choose a readout block per replacement word, acting on the same auxiliary state. This realizes a single path's assignment with arbitrary readout. It gives neither simultaneous adversaries for different paths nor optimal readout nor a small program. The Bellman numbers use the simpler marginal comparison.

\paragraph{Distribution transfer.}
Let the first proposition be fair and the second independently true with probability $a\in[.472,.478]$ each step (U3). Write $w=(1-a)/2$. At nine steps, $w^8a>10$ ppm forces D18. Also $dw^7(1-a(1+w))>12.61$ ppm forces Q16. For a matching upper bound use the same seven pairs but a planar tail. Send reject, accept and wait to angles $0,\pi/2,\pi/4$. Pull the final reject axis back to $+\delta$ for nonaccept and $-\delta$ otherwise with $2\delta=\arctan(1/3)$. The trigger and wait errors are $(1-3/\sqrt{10})/2$ and $(1-1/\sqrt{10})/2$. For $t=1/w-1$ the risk is
$w^8(1+t-(3t+1)/\sqrt{10})/2$.
Using $w\le.264$ in the factor and $w\ge.261$ in $t$ gives less than 9.782 ppm. This proof uses fixed actions across the interval and lies outside our executable angle syntax.

\paragraph{Checking programs.}
Bind the source files, transition semantics, length, readout model, ordered letter law, budget and width before loading any actions. Allow real plane rotations by integer multiples of $\pi/8$, swaps and identities, with an identity tail. Accept only permutations in the D witness language. Validate dimension, indices, start, acceptance and every row. For each reference state $s$ keep its unnormalized density $D_s$. Add $p_i(a)U_{ia}D_sU_{ia}^*$ to its successor for every letter. Use integer coefficients in $1,\sqrt2,X,X\sqrt2$ where $X=\sqrt{2+\sqrt2}$, scaling each action by two and clearing the law denominator. Check trace and symmetry. Separate opposite signs by squaring in the quadratic tower. Sum terminal diagonal errors. A second implementation uses pure word states in $\mathbb Z[z]/(z^8+1)$ with a common denominator. It checks all $4^9$ inputs per until program and source in seven buckets including early decisions. At GFand it explicitly enumerates the $2^{16}$ first streams and integrates the independent side propositions when the actions ignore them.

\subsection{Memory cost of exact early decisions}\label{early}
\paragraph{An exact restricted optimum.}
Suppose that errors are forbidden whenever there is a trigger by step
$k=n-2$, and that the last two letters are independent and uniform.
For width at most $2n-2$, the minimum error is exactly
$C(2-\sqrt{5/2})$. Thus the \emph{entire} face of error vectors
supported only on the late histories is impossible below this price,
even if their errors vary within cells.

Embed into $2k+2$ dimensions and take a pure initial state. At cut $k$, the
$2k$ prefixes $W^i y^{k-i}$, $0\le i< k$, $y\in\{A,R\}$, using fixed
representatives, give orthogonal states. Opposite classes are perfectly
distinguished by a common completion. For $i<j$ in the same class undo
their common suffix to cut $j$ and insert the opposite trigger at
$j+1\le k$. Both tests are again exact. Resolve the all-wait state at
cut $k$ along the two $k$-dimensional spans and their two-dimensional
complement, with masses $a,r,c$.

On step $n-1$, every letter maps the two spans into the simultaneous
one and zero spaces of the effects $P,Q$ for acceptance pulled back
through the last step, averaged respectively over accepting and other
last letters. The restriction of the pair to the remaining plane is
unique up to a common change of basis for each letter after removing $k$ copies each of $(1,1)$ and $(0,0)$ from the joint

eigenspaces. Write $P,Q$ now for this plane. Dividing error by $C$ gives
at least $3a/2+5r/2+cF$, where
\[
 F=\tfrac12\lambda_{\min}(I-P+Q)+\tfrac12\lambda_{\min}(P+Q)
 +\lambda_{\min}(2I-P-Q).
\]
The three terms are the costs for waiting, rejecting and accepting
on the penultimate step, with relative masses $1,1,2$. By concavity in
the pair it suffices to minimize on projections. If either is scalar,
$F\ge1/2$ by the eight rank cases. For two rank-one projections with
axis overlap $t$, $F=2-(3t+\sqrt{1-t^2})/2\ge2-\sqrt{5/2}$.
The planar tail of the distribution transfer above attains equality. Use penultimate angles $0,\pi/2,\pi/4$ for reject, accept and wait, with final rejecting axes $+\delta$ on nonacceptance and $-\delta$ on acceptance, where $2\delta=\arctan(1/3)$. This argument uses exactness on early triggers.
\paragraph{Effect of allowing errors on earlier triggers.}
Suppose the last three steps are uniform. Let $s,c>0$ satisfy
$s^2=(1-3/\sqrt{10})/2$, $c^2=1-s^2$. Reserve early pairs
through step $n-3$ and four orthogonal axes $R,A,r,a$ with $r$
pending and $A,a$ accepting. On step $n-2$ send $r$ to $r,A$ or
$v=\sqrt{1-t^2}R+tr$ on wait, accept or reject, respectively.
On the next step keep $A$ fixed. On rejection map $r,v$ to
$\sqrt{(1+t)/2}R\pm\sqrt{(1-t)/2}r$, respectively. Their inner
product stays $t$, so this extends to a unitary. On acceptance
swap $r,a$. On waiting rotate $r$ to $(r+a)/\sqrt2$ fixing $R$.
On the last step pull the rejecting axis on the plane back to
$cr+sa$ for nonaccept and $cr-sa$ otherwise. Leave the common
axes fixed. All early pairs remain untouched.
In units of $C$, errors grouped by the penultimate letter class
are $s^2(1-t)$ for reject, $2(s^2+c^2t^2)$ for accept and
$1/2-cs+t^2/2$ for wait. Consequently
\[
 B(t)=2-\sqrt{5/2}-s^2t+(2c^2+1/2)t^2.
\]
Every sufficiently small $t>0$ gives a lower error than the restricted optimum.
The rank cut at $n-2$ excludes width $2n-3$ throughout the
resulting interval, while the three-axis construction is exact
on all early triggers. At $n=2^j+1$, this changes the minimum
by one bit. The construction gives an upper bound $B(t)$ on the unrestricted optimum.

For the restricted converse, full support makes the zero constraints hold for every pure component of positive weight. Each joint eigenspace used above reduces both Hermitian effects. Unitaries within those spaces identify any two choices of the deleted axes, even with degeneracy. On the accepting span the pending input loses $1/2+1$ and on the rejecting span $1/2+2$. On the plane each last-letter class average is an effect, and the concavity step uses that any effect is a convex mixture of projections by spectral thresholds. For ranks $(0,0),(0,1),(0,2),(1,0),(1,2),(2,0),(2,1),(2,2)$ the eight values of $F$ are respectively
$5/2,3/2,5/2,1,1,3/2,1/2,3/2$.

In the construction, on penultimate rejection both relevant states have plane mass $(1-t)/2$. On acceptance the earlier rejection carries wrong mass $c^2t^2$, and on waiting it carries $t^2/2$ after averaging the final letter. Thus the strict interval is $0<t<s^2/(2c^2+1/2)$. Fix $t=s^2/(4c^2+1)$ and write $B_0=2-\sqrt{5/2}$. For $B(t)\le B<B_0$ the minima are $2n-2$ and $2n-1$, respectively, without and with the restriction. Here $s^2<.026$, so $B(t)=B_0-s^4/(8c^2+2)>.41>1-1/\sqrt2$, and physical budgets shrink with $C$.

For a separate rational implementation use $(x,y)=((1-b^2)/(1+b^2),2b/(1+b^2))$ at $b=.4124,.414214,.08114$ for the two rejection coefficients, the waiting rotation and the last rotation. Then $t=x^2-y^2$ for the first pair. These actions lie outside the discrete angle language. Exact column checks on 36 matrices, integer evaluation of all words and independent density propagation give normalized cost between $.418797$ and $.418798$. At the uniform nine-step illustration the early and late errors are $.19850421$ and $6.19183992$ ppm to nearest, versus $6.39131424$ ppm in total at the restricted optimum. This budget was selected from the interval. The gain is a width decision, with a small absolute error difference.

\section{Prefix-Weighted Certificates at Seventeen ppm}\label{prefix}
The balanced probes of Theorem~\ref{balance} are fixed throughout this appendix. We refine the lower bound by varying the tangent weights with the selected prefix. The certificate must bound the load on every input, including those outside the selected code.
\paragraph{Prefix weights and safe inputs.} Assign a selected leaf the weight $a(p)$ for its length-$k$ prefix. Write $M(u)$ for the sum of leaf weights under $u$. In an eligible safe cone with $N$ leaves, internal load sum $S$, peak $g$ and incoming demand $D>0$, put $z=\max(g,(S+D)/N)$. For internal load $x$, assign probability $r=(z-x)/(Nz-S)$ and update $x$ to $x+Dr$ (zero demand makes no change). The updated load is an affine function of $x$. The loads at and below depth $k$ all have the same multiplier $a(p)$. For earlier cuts $t$ and a qualifying edge with actual bit $b$, add $r M(u(1-b))$ for the prefix $u$ at the cut. Thus two endpoint values of the load interval suffice even for a negative final slope.

\paragraph{Inputs containing $11$.} In the absence of a crossing zero-edge probe, only a hit-edge probe or the terminal test can contribute. Otherwise a unique crossing occurs at $t$ after safe prefix $u$ ending in one. At most the next hit probe or a last terminal charge can coexist. For $t<k$ bound the combined load by $r_{\max}M(u0)+r'_{\max}a(u1^{k-t})$, using the separate maxima at minimum internal load. For $t\ge k$ use $\max a\,((2F_{n-t}-1)r_{\max}+r'_{\max})$ with terminal maximum one. These checks cover all inputs. 

\paragraph{Certified bounds.} At depths 12 and 14, the 609 and 1596 weights give upper bounds on the safe and hit loads of $(12.244794,\allowbreak 12.134966)$ and $(12.330992,\allowbreak 12.345836)$, rounded up. Applying the supporting lines with the unrounded rational bounds gives $4\,196\,636$ and $4\,213\,450$ respectively. At depth 14, the larger of the two load bounds comes from words containing $11$.
\section{Uniform Strong-Until Monitoring at Ten ppm}
Here all valuations are uniform, with budget ten ppm.
\begin{lemma}[Discounting the root]\label{discount}
Take $m$ pure prefix states at a cut and a common random completion with intended label $y$. Let $a_i$ be the expected root error and $b_i$ the expected remaining ideal loss on distinct leaves of the ensuing binary test tree. For $0\le\lambda\le1$ and terminal projective rank $r_y\le m$,
\[
 \sum_{i=1}^m f(\lambda a_i+b_i)
 \ \le\ r_y+(m-r_y)f(\lambda).
\]
\end{lemma}
\begin{proof}
For each tape compress all test effects to the span of the prefix states, of dimension at most $m$. The pulled-back correct root effect compresses to a contraction $Q$ of rank at most $r_y$. Start the subtree proof with cumulative error $\lambda(I-Q)$. At most $r_y$ eigenvalues contribute more than $f(\lambda)$ and each contributes at most one. The same trace decomposition applies to this initial operator. Compression preserves every original expectation. Apply Jensen over tapes. Prefixes may themselves depend on the independent tape if ideal leaves are indexed consistently.
\end{proof}
The excess term scales with the rank shortfall. This dependence is essential for the dimension bound below.

\begin{theorem}\label{until}
Under independent uniform valuations at an error budget of ten ppm, Uright02 requires exactly $2\min(n,8)$ dimensions in both Q and D for every $n\ge2$.
\end{theorem}
\begin{proof}
For $p_1\,\mathrm{U}\,p_2$, write the letter as $p_1+2p_2$. Letter 1 waits, 0 rejects and 2 or 3 accepts while waiting. Remaining undecided at the end rejects. Take $k=\min(n-1,7)$. From waiting, the remaining $h=n-k$ letters return zero with probability $q=(1+2\cdot4^{-h})/3\in[1/3,1/2]$, by conditioning on their first letter. Use one optimal terminal projection pair and a pure initial state. Each rank can be proved separately.

For label $y$ take the $k+1$ prefixes of $i$ waits followed by $k-i$ triggers of $y$, $0\le i\le k$. Choose accepting triggers uniformly from 2 and 3, shared by position. Complete with a uniform suffix conditioned to give $y$ from waiting. Next replace it by one conditioned on $1-y$ to isolate all-wait. For triggered prefixes undo one known trigger at a time. At each earlier cut $t=k-1,\ldots,1$ test with an opposite trigger followed by fresh uniform letters. The first opposite answer identifies the waiting prefix, otherwise $i=0$.

Measure loads in units of $4^k$. The two completion charges are disjoint by suffix label. Each is at most the reciprocal of its conditioning probability, multiplied by $2^{-(k-i)}$ on the accepting code. Earlier queries cost at most one. They contain the first opposite trigger at position $t+1$ and match neither completion. That position and the retained prefix identify the query and leaf. Thus at $h=1$ either side pays at most two. Jensen with $\lambda=1$ gives rank at least
$\lceil(k+1)f(2\eps4^k/(k+1))\rceil=k+1$ for $1\le k\le7$.

For $k=7$ put $B=4^7\eps$ and $u=2/3$. On the rejecting side discount the root by $\lambda=u$. Its peak becomes $u/q\le2$ and the next peak is $1/(1-q)\le2$. If $r_0\le7$, Lemma~\ref{discount} and the unit tangent give $8-2B/d\le7+f(u)$. But
\[
  d(1-f(u))=2\ln(5/3)-2/3>2B.
\]
On the accepting side keep $\lambda=1$ and use tangent weight $u$ only for all-wait. Both completion loads are then at most two, since each triggered prefix has at least one random accept letter. The other seven weights are one. Thus $r_1\ge7+(2\ln(5/3)-2/3-2B)/d>7$. This excludes every rank split in 15 dimensions.

For the upper bound reserve a fresh pair of absorbing slots per step through $s=\min(n,8)$. The pending slot is one of the last pair. Before $s$ swap it into the appropriate fresh slot on a trigger. At $s$ send it to its accepting partner on acceptance, also on waiting if $n>s$. Ignore later inputs. All used earlier slots are fixed. For $n>8$ error is at most $4^{-8}/2<\eps$.
\end{proof}
KMW with $r=1$ also obtains eight on the accepting side. Root charges cost at most six after the factor three. On all-wait the separator is last and costs at most six after doubling. Otherwise the random trigger halves the peak before the interior factor four. Earlier probes cost at most four. Hence rank is at least $\lceil8-6B\rceil=8$. On the rejecting side, the uniform-parameter sequential tests certify rank seven in the long-horizon limit. The following feasible error table establishes the limitation of this rejecting tree. For $n\ge10$ set actual-word error on the eight selected prefixes to $a=1/20$ on suffixes with waiting-state label zero and $b=1/210$ on the others. Set all other errors to zero. Then $8(qa+(1-q)b)\le13/80<B$ since $q\le11/32$. Earlier queries contain a 2 or 3, so the only positive charges are $a,b$ in the first two positions. Oppositely inclined lines give total success
\[
 8(1-a)\big(\sqrt{(1-a)(1-b)}-\sqrt{ab}\big)^2<6.960.
\]
Thus even the optimal universal marginal rule on these rejecting paths cannot certify the eighth rank. The accepting tree has only eight leaves. This obstruction fixes these trees, unlike Theorem~\ref{uniform}.
\paragraph{Numerical verification.}
For the uniform ten-ppm Uright02 comparison we evaluate the loads of all $4^7$ prefixes under both continuation labels. Multiply each load inequality by that label's probability. All terms are affine in $q$, so both endpoints suffice. For the sequential comparison we used OV with Jensen and KMW with the same two trees, varying a common $r$ from 0.10 to 4 in steps of 0.01 and conservatively charging earlier tests as interior. The root is first and the second test is last for all-wait. The tree bound uses the individual errors on the original states and is independent of this parameter search.

\paragraph{Control instances for conjunction monitoring.}
Both GFand formulas require $G(p_1)$ and eventual occurrence of each other proposition. At 16 steps we certify Q dimension in $[12,16]$ and D dimension exactly 17. A two-step rotation reduces memory by one bit relative to deterministic output by spending error on the last four surviving patterns. The argument uses a determinant bound on contiguous violations, independent of the new potential (Appendix~\ref{gf}). The distinction concerns output determinism within the same reversible model.
\section{General Load Bounds and Asymptotic Analysis}\label{scale}
We compute the maximum normalized load by dynamic programming over prefix classes and suffix truth tables. For binary run tasks the state can also track the number of ones and the length of the final run. The asymptotic comparison at the end of this appendix uses an error budget that varies with the horizon.
\paragraph{One path per charged input.}
In the experiments a one has probability $1/v$. Compute $\Gamma/v^n$ in source units and write $a_w$ for the weight of each selected word with $w$ ones. Compute suffix tables backwards by pulling a terminal Boolean mask through each letter. Record their integer masses. Residual classes can be computed either by equality of the mask columns or by backwards partition refinement. For each child choose the letter maximizing selected count, then mass, then bit. Count completions backwards by number of ones.

A vertex at cut $t$ stores an eligible prefix class $i$, its one-count $w$, and a suffix truth table $r$ for the \emph{charged} word. On bit $b$ follow an eligible edge, increase the count by $b$, and require $r=r'\circ f_b$. All tables are realizable. If a continuation loses eligibility its subsequent cost is zero. At a test of parents $S$ with $i\in S$ let $N_j$ count code continuations using the edge under test with $j$ ones. When $r$ matches the test up to complementation and its suffix class has integer mass $H$, charge (coefficient $c=1$ for the tree rule)
\[
 c\,\frac{\sum_j N_j a_{w+j}}{(v-1)^{t-w}H}.
\]
Each replacement retains the identical prefix and the probability of its sampled suffix cancels against the denominator of the load. The terminal query uses the empty suffix. Sum all charges at the vertex. Every word realizes one consistent walk. Conversely every walk extends to a word since its last table has a realizing suffix and the edges enforce inverse images. With nonnegative charges one may stop early. The checker requires each potential to cover the charge and every possible successor potential, and the bound to cover all roots. Thus it accepts loose as well as tight witnesses.

The implementation enumerates realizable tables by inverse image, merges complementary tests, and attaches the backwards completion counts. For uniform alphabets of size $b$ replace the prefix denominator by one and use $b^n$ as the global factor. For a refined prior also track the trailing run of ones. If the code continuation is all ones add the current run, otherwise use its own trailing run. An extra Boolean records whether a smaller cut has a probe, locating the actual last test on each path. The dynamic program takes time linear in the expanded arcs and charge entries once constructed. There can be exponentially many truth tables in the reference size. Fixed small specifications make this trade useful.

We refined the prior by the trailing run length $r$ and solved a cutting-plane relaxation for each of the 48 run tasks. Variables are box weights indexed by $(w,r)$ and an upper bound on worst path charge. Maximize weighted count minus that bound with a linear inequality per charged path. The separation routine solves a longest-path problem. We retained the best iterate among at most 140 proposals. A path omitted in the relaxation can inflate its objective, so each returned prior is priced on the full graph. For ID43 the last iterate of an earlier 70-step search gave a trivial certificate. Incumbent retention and the larger budget recovered a proof. Each reported gain from grouping is certified by a prior evaluated on the full graph.

\subsection{Asymptotic separation of tree and pathwise certificates}
Let $\varphi=(1+\sqrt5)/2$, $\alpha=2/(\varphi\sqrt5)$ and $t=1/5$. Set $\eps_n=t M_n/(\alpha n2^n)$. This varies the budget with the horizon, as fixed positive error eventually permits a constant answer.
\begin{theorem}
Normalized by $M_n$, the balanced tree proof tends to $f(t)$, whereas the optimal marginal-list path proof of Section~\ref{sec:adaptive} tends to $h(t)$, including separate ranks. Infinitely many horizons give a bit separation. The exact path limit concerns lists alone. For repeated-word identities on a fixed tape the alternating-line bound $e^{-4t}$ suffices for the bit separation.
\end{theorem}
\begin{proof}
For a subtree with $l$ letters left and last bit $s$, the contribution of zero-parent demands divided by the number of leaves is
\[
 \sum_{i=0}^{l-1} F_{i+1-s}(2F_{l-i}-1)/F_{l+2-s},
\]
apart from skipping the root demand. Binet's formula gives $\alpha l+O(1)$ uniformly: replacing either Fibonacci factor by its leading exponential incurs geometrically summable errors from the two ends. The subtracted ones, unit demands, any incoming demand and leaf charges contribute $O(1)$ after division. Thus the root and largest subtree averages are both $\alpha n+O(1)$. Jensen with balanced routing yields the stated positive limits for $f$ and $h$.

For a uniformly sampled codeword, the length of the final run after a hit has an exponentially decaying tail, since the count with final run $r\ge2$ is $F_{n-r+1}$. The remaining safe string ends zero. Its number of ones in length $l$ has generating polynomial $\sum_j \binom{l-j}{j}z^j$ with recurrence $P_l=P_{l-1}+zP_{l-2}$ and $P_0=P_1=1$. The dominant root $(1+\sqrt{1+4z})/2$ is separated near one. Differentiating the log of $P_l(e^u)$ at zero gives mean $l/(\varphi\sqrt5)+O(1)$ and variance $O(l)$ (the second root contributes exponentially little). Hence the fraction of 00 pairs converges in probability to $1-2/(\varphi\sqrt5)=1/\sqrt5$. These count the charged zero probes in the uniform safe-word witness. At most two additional probes contribute. Since $M_n/F_{n+2}\to2/\varphi$, the total loss converges to $t$ and each endpoint vanishes. The alternating construction already gives limiting ceiling $e^{-4t}<1/2$. More precisely, the decreasing single-path upper witness $U(k)$ in Appendix~\ref{more} tends in probability to $h(t)$. Apply Lemma~\ref{optimal} and bounded convergence, with at most two units for rounding. This matches balanced OV. The same safe-word witness and lemma with reward $f(kz)$ bound the ordinary unweighted additive tree proof by $f(t)+o(1)$ after normalization. This comparison optimizes certificates over the error relaxation. Finally $h(1/5)=4/9< f(1/5)<1$ and $f(1/5)>1/2$. The fractional parts of $\log_2 M_n=n\log_2\varphi+\mathrm{const}+o(1)$ are dense, since no positive power of $\varphi$ is a power of two (take algebraic conjugates). Infinitely often the largest power of two below $M_n$, divided by $M_n$, lies in a closed interval of positive length strictly between $1/2$ and $f(t)$. The two certificates then lie on opposite sides.
\end{proof}

\section{Additional Bounds for Pathwise Decoding}\label{more}
We first compute the minimum success probability for equal individual errors. We then compare the resulting dimension bound with a bound obtained from conditional mutual information along an adaptive transcript.
For $k$ projections with equal individual errors $z$, the minimum success on a single state is, with the zero-test convention $U(0)=1$,
\[
 U(k)=
 \begin{cases}
 (1-z)((1-kz)/(1+(k-2)z))^2 & kz<1,\ k\ge1,\\
 0 & kz\ge1.
 \end{cases}
\]
For the lower direction use the projection argument of~\cite[Sec.~3.3]{ov}. Purify the state to $u$, write $v_i=P_i\cdots P_1u$, $s=\|v_k\|^2$, $a=1-z$. The first inner product is $a$, the final one has magnitude at most $\sqrt{as}$, and each intermediate change has magnitude at most $\sqrt z\|v_i-v_{i-1}\|$. Thus $a\le\sqrt{as}+\sqrt{(k-1)z(a-s)}$. Squaring after subtracting the first term and cancelling $1-\sqrt{s/a}$ when positive gives the formula. The degenerate endpoints follow directly.

For tightness take $k\ge2$, $0<kz\le1$. As in the three-dimensional geometry of~\cite[Sec.~3.6]{ov}, choose planes in real dimension three. Here we enforce constant drops in the overlap to minimize joint success. Set $r=2a/(a+(k-1)z)$. Each normal has inner product $\sqrt z$ with $u$. From step two require inner product $r\sqrt z$ with the preceding unnormalized vector. After $i$ steps its squared norm and overlap are $s_i=a-(i-1)r^2z$ and $\alpha_i=a-(i-1)rz$. The next normal exists precisely when
$z(r-\alpha_i)^2\le a(s_i-\alpha_i^2)$,
by projecting onto $u^\perp$. On $1\le i\le k-1$ the bracket on the right is concave and equals $az$ at both ends. Also $|r-\alpha_i|\le a$ since $r\le2a$ and $\alpha_{k-1}=r-a$. Substitution gives $s_k=U(k)$. Above the threshold, take a weighted direct sum of the constructions for $1/k$ and one. Insert identity at zero charges for an upper witness. This last step only asserts an upper bound with interspersed free tests. At 13 ppm the unrounded-branch sum rounded once is at most $4\,176\,338$.

\paragraph{An information-theoretic comparison.}
For a prior on ideal leaves, the chain rule for the transcript and data processing lower-bound its information in the original state by the sum of conditional mutual informations with individual binary probe outputs, weighted by node reach probabilities~\cite{online}. This sum cannot exceed $\ln W$. At the witness, with conditional safe probability $q$, the increment is $H((1-z)q)-qH(z)$ in nats. Maximize the exponentiated sum instead of adding the two child rewards. For child values $A,B$ the split becomes
\[
 \max_q A^q B^{1-q}\exp(H((1-z)q)-qH(z))
 =
 \begin{cases}
 A & Az\ge B,\\
 B+(1-z)A(zA/B)^{z/(1-z)} & Az<B .
 \end{cases}
\]
Differentiate the concave logarithm or check the endpoint $q=1$. Nonempty stops score one. Maximizing over the same actions and arbitrary prior gives exponent ceilings $3\,954\,909$ and $3\,449\,967$ at 10 and 13 ppm. This concerns the specified classical-output chain. The observer has access to the public tape. By data processing, discarding the tape preserves the upper bound.

Under the scaling in the text this normalized ceiling tends to zero. Remove constant tests. A path has at most $2(n+1)$ splits. If prior entropy is at most $n\ln(\varphi)/2$ the assertion follows immediately. Otherwise nodes with $q$ between $.01$ and $.99$ carry total reach mass $\Omega(n)$ since $2H(.01)<\ln(\varphi)/2$. Each loses at least $qz\ln((1-q+qz)/(qz))$ from $H(q)$, of order at least $(\ln n)/n$. Prior entropy is at most $\ln M_n$ by Lemma~\ref{optimal} with unit reward. Exponentiation proves the assertion.

\section{Conjunctions with Auxiliary Conditions}\label{gf}
In GFand02 and GFand03 the side event has probability $p=(1-2^{-n})^r$, $r=1,2$. Fix satisfying side streams with conditional first-stream error at most $\eps/p$. This is a time-dependent conjunction program of the same width. Put $m=n+1$ and $a=1-\eps2^n/p>0$. Gauge away the one gates by moving coordinates along the all-one trajectory. Write $V_i$ for the cumulative product of the first $i$ zero gates, $V_0=I$, and $u$ for a pure initial state. For accept effect $M$, $s=u^*Mu\ge a$, set $w_i=V_i^*u$ and $v_i=V_i^*Mu/\sqrt s$. Then $\|v_i\|\le1$, $|v_i^*w_i|^2=s$. For $j<i$, Cauchy with $M$ bounds $|v_i^*w_j|^2$ by the error on the word with exactly positions $j+1,\ldots,i$ zero. These words are distinct. Therefore $\delta_i=\sum_{j<i}|v_i^*w_j|^2$ sums to at most $s-a$, accounting separately for all ones.

For $c=m/a$, adding $cw_iw_i^*$ to $I+c\sum_{j<i}w_jw_j^*$ multiplies its determinant by at least $1+cs/(1+c\delta_i)$ by the determinant lemma and weighted Cauchy. Its logarithm is convex decreasing in $\delta_i$. Jensen and the trace upper bound give
$(1+m)^m\le(1+m^2/(aW))^W$.
In D every word on this slice must be right, so the triangular matrix of overlaps has rank $m$. For the upper construction start and accept at slot zero. On each zero swap it with a fresh slot for the step, ignoring side streams and paying $(1-p)2^{-n}$.

\begin{center}
{\small\setlength{\tabcolsep}{3.5pt}\begin{tabular}{rrrrr}\toprule $n$ & Q dimensions & D dimensions & Q bits & D bits\\\midrule
9 & 10 & 10 & 4 & 4\\
10 & 11 & 11 & 4 & 4\\
11 & 12 & 12 & 4 & 4\\
12 & 13 & 13 & 4 & 4\\
13 & 14 & 14 & 4 & 4\\
14 & 14--15 & 15 & 4 & 4\\
15 & 14--16 & 16 & 4 & 4\\
16 & 12--16 & 17 & 4 & 5\\
17 & 1 & 1 & 0 & 0\\
\bottomrule\end{tabular}}
\end{center}
The table covers both specifications at ten ppm. At 16, on a first-stream zero swap slot zero with the step's fresh slot for fourteen steps. The last two steps rotate slots zero and fifteen by respectively $(3,1)$ and $(2,0)$ units of $\pi/8$ for input $(0,1)$. Start and accept at zero. Summing the four surviving patterns and integrating the side streams gives
$2^{-16}(2-(1+p)\sqrt2/2)$, at most 8.939 ppm. The density check integrates every letter. For the two faulty variants we also enumerate first streams explicitly. At 17 and later constant rejection suffices. The table makes no claim at seven or eight. For GFand02 in D each uniform word then exceeds the budget, forcing exact recognition. The formulas, transitions and label convention are pinned independently of the certificates.

\paragraph{A shared exceptional word in GFand02.}
Under uniform inputs at ten ppm, GFand02 has minimum dimension 35 in both models at seven steps. At eight steps the minimum in D is 44. The exact dimension in Q at eight steps and the corresponding GFand03 dimensions at these horizons remain open. Encoding each letter as $p_1+2p_2$, GFand02 accepts precisely the words over $\{1,3\}$ containing at least one $3$. Fix a pure initial state and a complementary

readout optimal for the full input law. At seven steps the sum of word
errors is at most $Z=4^7/10^5$. Start with
$A_0=B_0=\{\epsilon\}$ and form
\[
 A_j=A_{j-1}3\cup\{1^j\},\qquad B_j=B_{j-1}0\cup A_j .
\]
Let $a_j,b_j$ be the respective minimum Gram eigenvalues at cut $j$.
Let $x_j$ sum the errors of $B_j3\,1^{6-j}$ for $0\le j\le6$,
$q$ the error of $1^7$ and $r$ the sum on $B_6 0$.
These 113 words are distinct by the last 3 and the final symbol. In particular $x_{6}$ covers the loss on $A_6\,3$.
Thus $q+\sum x_j+r\le Z$.

Adding $1^{j+1}$ to $A_j3$ and testing with trailing ones gives
$a_{j+1}\ge G(a_j,x_j,q)$ for $j<6$. For $x<a(1-q)$ use
\[
 G(a,x,q)=\tfrac12(1+a-\sqrt{(1-a)^2+
 4(\sqrt{x(1-q)}+\sqrt{q(a-x)})^2}),
\]
and zero otherwise. The old sum of outer products dominates $a$ times
its support projection. A unit direction there has error at most $x/a$.
Splitting its overlap with the new vector by test outcome bounds it by
the sine of the sum of the two error angles, below a right angle.
Diagonalize on the projection and residual as in Section~\ref{spec}.
For the union defining $B_j$, testing with $3\,1^{6-j}$ gives
$b_j\ge J(a_j,b_{j-1},x_j)$ for $1\le j\le6$, where
\[
 J(a,b,x)=\tfrac12(a+b-\sqrt{(a-b)^2+4x(a+b-x)})
\]
for $x<\min(a,b)$ and zero otherwise. A closest pair of unit
directions has binary loss at weights $a,b$ at most $x$, by support
domination. Helstrom bounds $ab$ times their squared overlap by
$x(a+b-x)<ab$. The two weighted orthonormal bases have cross Gram
block norm at most $\sqrt{x(a+b-x)}$, giving the formula.
Both arguments accept any certified lower inputs and upper costs.

Use the same $q$ throughout, starting at $a_0=b_0=1$. Round $q,x_j$
down to multiples of $.002$ when debiting the budget and use upper
endpoints in the updates. For fixed $q$ bin index group histories by
total debited units and separately minimize each updated bound over all
incoming bins. Both updates use the incoming $a_j$. Round radicals up
and eigenvalues down on the $10^{-8}$ grid. Subtracting the entire
remaining budget after $x_5$ and $x_6$ gives respectively
$a_6-x_6\ge .05736530$ and $b_6-r\ge .02543634$. A second,
nonuniform grid confirms both signs. Thus $A_{6}\,3$ and $B_{6}\,0$ force
ranks 7 and 28 since losing one dimension costs at least the minimum
Gram eigenvalue. For D at eight even one error is unaffordable, so all
Gram bounds stay one. Matching permutations reserve $1,j,j(j+1)/2$
slots for pending, satisfied and invalid before the end, then
$n,n(n+1)/2$ for the two answers. The largest preimage pool per letter
fits each count, so the injections extend to permutations.
\section{Optimization for Fixed Suffix Probes}\label{word}
\paragraph{Optimal wordwise weights for fixed probes.}
Let $\mathcal E=\{e\in[0,1]^{|\Sigma|^n}:P\cdot e\le\eps\}$. For OV set $V=\min_{e\in\mathcal E}\sum_x h((Be)_x)$. This is the optimal real-valued lower bound from freely chosen leaf support lines with exact capped charging. $h(t)=\max_{0\le u\le4}\{\beta(u)-ut\}$ with $\beta(u)=\inf_{t\ge0}(h(t)+ut)$ concave and continuous. Compact convex minimax exchanges the box of slopes and $\mathcal E$. For $c=B^\top u$ the subtracted cost is
\[
 \max_{e\in\mathcal E}c^\top e
 =\min_{\lambda\ge0}\{\lambda\eps+\sum_y(c_y-\lambda P(y))_+\}.
\]
Sort by $c_y/P(y)$ and fill until the budget runs out, splitting the last item. A feasible error vector gives an \emph{upper} bound on $V$, without representing a program. The same witness upper-bounds the envelope objective evaluated on it.

The ceiling holds uniformly over priors. At a proposed width $W$ subtract the sum of the $W$ largest weights from weighted success. Truncating weights above the $W$-th largest only increases this difference because each success guarantee is at most one. Normalize to $[0,1]$ (fewer than $W$ positive entries cannot exclude). At the witness replace negative guarantees by zero and use unit weights. Hence if the unweighted sum there is at most $W$, this entire proof syntax fails.

\paragraph{Certified optimization at ten ppm.}
We optimize a vector on all $5\,702\,887$ safe words, assigning zero elsewhere. A trie sweep sums sibling masses, a reverse sweep adds the transposed derivatives. For instance each zero edge following zero receives the mean over the sibling starting one, and its derivative contributes uniformly to that sibling. The terminal contributes the word's own error. Projected accelerated steps propose values rounded down in billionths. We use them as data, without assuming convergence. The second verifier uses contiguous lexical blocks and integer prefix sums. It rounds each loss down, sums within each word, evaluates $h$ upwards and uses a lower integer square root for KMW. It checks the budget before the arithmetic. A slope-based bound at the same vector and the independent upper check give
\[
 4\,120\,226<V<4\,123\,282,\qquad V_{\rm envelope}\le4\,123\,283.
\]
The tree has $7\,049\,155$ leaves and $166\,789\,979$ test occurrences. The trie representation evaluates these bounds without materializing a dense error matrix.
\paragraph{Witness checking details.}
An 11-free prefix has a contiguous block of safe completions in lexical order. The block sizes with $l$ remaining and ending bit $s$ are $F_{l+2-s}$. At a zero edge from zero, divide the sibling block mass by $F_l$. At a hit from safe one divide the zero block by $F_{l+1}$. Other probes before the terminal have zero mass on this support. Carry the first nonterminal test in forward order as the last in reverse order, including zero-cost tests. Floor each individual loss in billionths before applying decreasing functions. For entropy factors $t^t(1-t)^{1-t}$ take the larger upper bound at the ends of a containing grid cell of width $1/4096$ by convexity, then multiply rounding up.
For the lower estimate of the OV optimum use $q$ the floored loss clamped at one. In billionths take $w=\lceil 10^9 |h'(q)|\rceil$. Use intercept $\lfloor 10^9 h(q)\rfloor+\lfloor wq\rfloor-1_{q>0}$ and slope $-w$ in the same units. The subtracted unit covers slope rounding since $q\le1$. Sum slope magnitudes on the sibling blocks with upward division. Every word with a hit has unweighted load at most four under uniform probes, hence derivative charge at most sixteen. The capped cutoff among safe words exceeds 49, so these omitted coordinates cannot dominate. This also checks the direction of the optimizer bound. The finite witness certifies feasibility in the relaxed error model.

\section{A Cubic Potential for Binary Test Trees}
For a Hermitian matrix $X\preceq I$, define $\Psi(X)=\tr(X_+^3)$. We establish the splitting inequality
\[
 \Psi(X-E)+\Psi(X-I+E)\le\Psi(X)\qquad(0\preceq E\preceq I).
\]
Using this potential in the proof of Theorem~\ref{tree} gives the alternative leaf bound $W\ge\sum_x(1-L_x)_+^3$.
For $X\preceq I$ replace $X$ by $X_+$, which only increases child traces and preserves the parent. Convexity of the trace of the positive-part cube reduces the effect to a projection $P$. Write $Y=2X-I$, $U=2P-I$. Expanding the signed cubes by cyclicity reduces the splitting inequality to
\[
 \tr|U+Y|^3+\tr|-U+Y|^3\le 2\tr(I+3Y^2).
\]
For $Z=U+Y=A\oplus(-B)$ on its sign spaces write $U$ in blocks $R,D,D^*,-S$ in row order. Then $A\preceq I+R$ and $B\preceq I+S$. Testing the first inequality against $A(I-R)A$ and the second against $B(I-S)B$ gives
\[
 \tr|Z|^3-\tr UZ^3
 \le\tr(A^2-RARA+B^2-SBSB)
 =\tfrac12\|[Z,U]\|_F^2-2\tr ADBD^* .
\]
The identity follows from $U^2=I$. Adding the estimates for $U$ and $-U$ gives the following cancellation. The signed terms total $2\tr I+4\tr Y^2+2\tr UYUY$ and the commutators add $2\tr(Y^2-UYUY)$. This proves the claim. Telescoping as before gives the cubic rule. Its rational lower lines are $s^2(3-2s)-3s^2t$ for $0\le s\le1$.

\section{Forward Spectral Verification}\label{forward}
This appendix develops the forward comparison used in the evaluation. It starts with a public layered graph, gives a sufficient condition for a feasible implementation and then derives lower bounds from local spectral information. The final subsection certifies the limits of that analysis.
\subsection{Public graph and reference states}
Let a layered graph have a root, $n$ steps and a hidden reference set of size $k$. At node $v$ each permitted current symbol determines an edge $a$ with public destination $v'$ and a map $f_a$ on reference states. The initial reference state is zero. Terminal state $i$ at $v$ permits integer answers in $I_{vi}$. Each edge has a probability lower bound $p_a$, and these bounds sum to at most one at each vertex. The common source law given the public node is independent of hidden history. We reason on the corresponding product submeasure. A feasible construction charges every omitted unit as a failure.

An implementation starts with a fixed state in at most $W$ dimensions. On each edge it applies a common isometry, independent of the reference state and the past. Embedding reachable subspaces into a common $W$-space permits unitary extensions. Output is produced only at the end using a node-dependent POVM (model Q). In D the code delivered for each word is deterministic. Error averages over words and measurements. Our objective is to exclude every width at most $W$ when error must be at most $\eps$. A deterministic witness also applies to Q. The bit cost is $\lceil\log_2 W\rceil$.

For clarity we specify the competing inference rules and their ceiling certificate. The local analysis also applies to public graphs. It uses a separate error allowance at each split.
At a cut and a subset of the original reference states, the unnormalized prefix ensemble has an eigenvalue tail $X_i$ beyond rank $i$. A positive tail at $W$ excludes width $W$. Start from the root mass. Transport weighted lower profiles through inverse images at equal rank. Split any subset into two disjoint parts with lower tails $X,Y$ and drops $x_i=X_{i-1}-X_i,y_i=Y_{i-1}-Y_i$. The total probability $h$ of suffixes separating the parts bounds their binary discrimination error by $E=\eps/h$ by pulling back each suffix. For $h=0$ add the tails. Otherwise allow at every rank $d$ every price $b\ge0$ and the update
\[
 X_d+Y_d+\sum_{i=1}^d F_b(x_i,y_{d+1-i})-bE,\quad
 F_b(x,y)=\min_{0\le p\le1}\{x f_b(p)+y f_b(1-p)\},
\]
where $f_b(p)=(1+b-\sqrt{(1-b)^2+4bp})/2$. This rule follows by compressing the discrimination projection onto a best retained space, pairing opposite ranks and applying trace rearrangement. Take maxima, including free addition. At opposite terminal subsets allow the error lower bound $\min_{0\le j\le W}(X_j+Y_{W-j})$. Exclusion requires strict excess over $\eps$. The calculus has no finer prefix groups, budget sharing or feedback from a hypothesized width.

\paragraph{A finite obstruction.}
Supply convex decreasing polygonal majorants vanishing by $W$. Check the root, transport and all splits at their knots. For each anti-diagonal pair spend $0\le u\le\min(x,y)$, at most $E$ in total. Replace each $F_b$ by
$G_u+bu$, where $G_u=(x+y-\sqrt{(x-y)^2+4u(x+y-u)})/2$.
This is an upper bound for all prices at once: two pure weighted vectors with squared overlap $u(x+y-u)/(xy)$ have error $u$ and tail $G_u$ beyond rank one. Use continuity on the axes. The price terms cancel or cost less than the deduction. Replacing child tails by majorants is safe by summation by parts after sorting the minimizing $p$'s. The ideal update is convex in rank by nonnegative rectangle differences of $F_b$ (proved in the appendix). Thus chords dominate between knots even if the chosen spending rule lacks convexity. Induction and the terminal tests certify an obstruction for the whole calculus. The appendix derives the rules and includes the equivalent clipped-profile tests.

\paragraph{Check results.}
For each row below a polygon certificate bounds all integer ranks and all prices. Grid points approach both ends of the positive interval. The allocator rounds down a water-level allocation of the form $[(x+y-\alpha\sqrt{x^2+y^2})/2]_0^{\min(x,y)}$ using integer roots, redistributing after saturation. The checker checks feasibility and an upper integer $J$ for each $G_u$ by $J(x+y-J)\ge(x-u)(y-u)$, $0\le J\le\min(x,y)$ in common units $2^{-384}$. For biased bits the separating mass uses actual suffix probabilities. Terminal convolutions require only the knots of one profile and reflected knots of the other. Increasing the error allowance preserves a certificate because every deduction weakens and the final threshold rises.

\begin{table}[htbp]\centering
\caption{Five forward obstructions. Slots and positive lower bounds use ten ppm. A local ceiling at the indicated smaller or equal budget already blocks exclusion of $W$. Positive lower bounds use whole words.}\label{local}
{\small\setlength{\tabcolsep}{3.5pt}\begin{tabular}{rlrrrrr}\toprule ID & Task & Cap ppm & Zero rank & $W$ & LB at 10 & Slots\\\midrule
18 & R2 (24,2) & 7 & 129297 & 131072 & 140874 & 150049\\
21 & R2 (32,2) & 5 & 3926932 & 4194304 & 5201614 & 7049155\\
43 & R3 (24,4) & 10 & 1029162 & 1048576 & 1225090 & 1468189\\
63 & RS (20,2) & 5 & 524218 & 524288 & 524489 & 524800\\
70 & RS (32,4) & 10 & 1027174158 & 1073741824 & 1297521802 & 2147483648\\
\bottomrule\end{tabular}} \space
\end{table}
A positive tail proves exclusion. A vanishing lower profile at the reported rank leaves feasibility unresolved. For 32-step R2 with $\Pr(1)=1/4$ (ID 22), the whole-word certificate determines the bit cost. The local ceiling remains unresolved.

\subsection{Verification of feasible slot allocations}
At each terminal vertex we identify states with identical output intervals. Proceeding backwards, we identify states with equal tuples of successor identifiers. Use a separate grouping at each public vertex. Each occupied slot has an identifier and a guaranteed mass. For each destination identifier, sort incoming slots by mass within each edge, align the lists and sum the weighted masses in each row. When the candidate width is exceeded, discard light rows. The construction records multiplicities for equal masses. The independent check reconstructs the quotient and consumes supplies, indexed by incoming edge, target identifier and source mass. A row of multiplicity $m$ must have $m$ distinct available slots for each nonempty entry. The new count cannot exceed $W$.

For each edge choose these distinct slots in any fixed order, creating a partial injection into the target rows. Complete it to a permutation. The selection depends only on the old slot and the public edge. Induction shows that each retained history reaches a slot with the required residual behavior. At the end choose a permitted answer for that identifier. Ignored words can share slots with successful ones. The checker charges total mass minus guaranteed terminal mass. For a no-drop witness only counts need be propagated, with a separate forward submass calculation. These are sufficient constructions, with no optimality assumption about the sorting heuristic. For small graphs we expand the permutations and replay every word.
\subsection{Spectral information at a cut}

For a set $M$ of reference states at $v$, form $A_{vM}$ by summing the prefix density operators weighted by retained prefix probabilities. For each candidate implementation these are positive semidefinite, with trace at most one. The solver propagates spectral bounds without constructing these matrices explicitly. With eigenvalues in decreasing order and zero padding put
\[
 T_d(A)=\sum_{i>d}\lambda_i(A),\qquad
 C_u(A)=\sum_i\min(u,\lambda_i(A))=\min_{d\ge0}(T_d(A)+du).
\]
The minimum is over integers. We prove lower profiles for $T_d$. A positive value at $W$ proves exclusion.

\paragraph{Transport and tests.}
The minimum discarded trace over rank-$d$ projections is $T_d$. This variational formula gives superadditivity and invariance under isometries. At a join, add weighted predecessor bounds at the same rank on inverse images $f_a^{-1}M$. For disjoint groups $B,C$ at a fixed node, use these letters also for their matrices. Let $h$ be the mass of suffixes on which every answer allowed on one side is disallowed on the other. At the last layer check cross-disjoint intervals. Earlier, push both sets through each map, multiply by the edge probability and add. Pulling the final test back through any separating suffix gives a binary test whose loss is bounded by the program's loss there. Thus for minimum unnormalized binary error $e$,
\[
 he\le\eps,\qquad
 e=\min_{P=P^2=P^\dagger}\tr((I-P)B+PC).
\]
The projection formula follows from binary discrimination~\cite{hel}. With $h=0$ we take only unpriced bounds. We combine the necessary conditions by taking their maximum, since their error contributions may overlap.

\paragraph{Terminal test.}
For disjoint groups with pairwise incompatible answer unions let $M_i$ be their success effects. They sum to at most $I$. Clipping the $i$th matrix at $uI$ bounds success by $u\tr M_i$ plus the removed trace. Hence a lower bound on final error is
\begin{equation}\label{end}
 \sum_{v\ {\rm terminal}}\pos{\sum_i C_{u_v}(A_{vi})-W u_v}.
\end{equation}
Here $i$ indexes selected groups at that vertex. Each vertex can reuse the same width and choose its own threshold. Only a strict excess over $\eps$ proves exclusion.

\subsection{A local bound for retention and discrimination}
Write $X_d,Y_d$ for convex nonincreasing lower profiles, eventually zero. Put $x_i=X_{i-1}-X_i$ and $y_i=Y_{i-1}-Y_i$. Define, for $b\ge0$,
\[
 f_b(p)=\tfrac12(1+b-\sqrt{(1-b)^2+4bp}),\quad
 F_b(x,y)=\min_{0\le p\le1}\{xf_b(p)+yf_b(1-p)\}.
\]
\begin{theorem}[Local transfer]\label{transfer}
For every integer $d\ge0$,
\[
 T_d(B+C)+be\ \ge\ X_d+Y_d+\sum_{i=1}^d F_b(x_i,y_{d+1-i}).
\]
For exact spectra and fixed $d,b$, the right side is the minimum over relative embeddings with unrestricted ambient dimension.
\end{theorem}
\begin{proof}
Let $Q_0$ keep a best $d$-space for the sum, and $P$ accept $B$ in an optimal test. Diagonalize $Q_0 P Q_0$ on that space with eigenvalues $p_1\ge\cdots\ge p_d$. The $i$th smallest cost eigenvalue of $I-Q_0+b(I-P)$ is at least $f_b(p_i)$. Restrict to vectors perpendicular to the first $i-1$ compression eigenvectors. For unit $w$ with $Q_0 w\ne0$, put $z=Q_0w/\|Q_0w\|$. Replacing $Q_0$ by $zz^\dagger$ preserves its expectation on $w$. In the span of $Pz,(I-P)z$ the cost has trace $1+b$ and determinant $b(1-\langle z,Pz\rangle)$ in the nondegenerate case. Its lower root is at least $f_b(p_i)$. At the endpoints the same bound follows directly. Orthogonal directions and $Q_0w=0$ cost at least one. Apply min--max and repeat with $I-P$ for $C$, reversing the order. Beyond index $d$ the cost is at least one.

Trace rearrangement pairs decreasing eigenvalues with increasing costs. For the lower costs $c_i=f_b(p_i)$ through $d$ and one afterwards, the resulting expression is
\[
 c_1 T_0+\sum_{i<d}(c_{i+1}-c_i)T_i+(1-c_d)T_d.
\]
All coefficients are nonnegative. Substitute profile bounds \emph{here}, then expand the differences and minimize the pairs separately. In particular $x_i$ need not bound any individual eigenvalue. At $d=0$ use trace directly.

For equality, give each pair a separate plane. Choose rank-one projections in it with squared overlap a minimizing $p$, then put each input weight along the bottom eigenvector of its respective cost. Zero weights impose no eigenvector requirement. Use independent orthogonal directions outside the planes for the tails and discriminate them perfectly. These projections attain the lower bound and are therefore optimal.
\end{proof}
With $l=\min(x,y)$ and $m=\max(x,y)$ the two square roots in the minimization have constant sum of squares $2(1+b^2)$. Matching their ratio to the weights, or taking an endpoint, gives
\[
 F_b=\begin{cases}
 l\min(1,b)& m|1-b|\ge l(1+b),\\
 ((1+b)(x+y)-\sqrt{2(1+b^2)(x^2+y^2)})/2&\text{otherwise}.
 \end{cases}
\]
A lower rule subtracts $bE$ with $E=\eps/h$. An exact constrained local version follows by distributing $E$ among the pairs. For a single pair at error $u\le l$ the tail is
\[
 G_u(x,y)=\tfrac12(x+y-\sqrt{(x-y)^2+4u(x+y-u)}).
\]
Two pure inputs of overlap $c$ give $u(x+y-u)=xy|c|^2$ by diagonalizing their difference. Diagonalizing their sum gives $G_u$. This decreasing convex function has $\min_u(G_u+bu)=F_b$ by substitution. The convex budget problem has a common multiplier for $E>0$ (ignore zero pairs and take a limit at zero). Theorem~\ref{transfer} and orthogonal planes then sandwich the constrained optimum. This is a local result. The planes may exceed the queried width. A common program need not realize them at all cuts.

\subsubsection{Comparison with a scalar bound}
Let $t_d=X_d+Y_d$, $s_d=\min_{j=0}^d(X_j+Y_{d-j})$ and $a_b=1+b-\sqrt{1+b^2}$. The minimum-weight kernel $a_b\min(x,y)$ is valid by monotonicity and evaluation at equal weights. The sum of paired minima equals $s_d-t_d$: choose the cheaper side of each pair, with a single switch because one sequence decreases and the other increases. This gives the protected update
\begin{equation}\label{prot}
 \sup_{b\ge0}\{(1-a_b)t_d+a_bs_d-bE\}
 =s_d-\ell_E(s_d-t_d),\quad
 \ell_E(z)=\begin{cases}z&z\le E,\\\sqrt{E(2z-E)}&z>E.\end{cases}
\end{equation}
The equality follows by differentiation, taking a limit at zero error. Both arguments have nonnegative coefficients for each price. This explains why the full rule can improve on keeping only the overlap of equal masses.

For certified clips $x\le C_u(B),y\le C_u(C)$ one may propagate
$C_u(B+C)\ge x+y-\ell_E(\min(x,y))$. Clip both inputs in their own bases. This decreases the error of any fixed test, and the sum decreases in positive order. For the clipped spectra $s_d+du\ge x'+y'$ for the two clipped traces $x',y'$, and $s_d-t_d\le\min(x',y')$. Use~(\ref{prot}) and monotonicity ($0\le\ell'_E\le1$ where defined). In D one actual suffix deterministically separates all but mass $E$. Remove those wrong prefixes. The remaining groups are orthogonal, and clipping loses at most the removed trace. This gives the stronger D loss $\min(E,x,y)$.

For incoming edges, the common rank formula gives $C_{\sum p_i u_i}(\sum p_i U_i A_i U_i^\dagger)\ge\sum p_i C_{u_i}(A_i)$. Two clip lines imply $s_d+du\ge x+y$ and $t_d+du\ge\max(x,y)$. Mixing them as in~(\ref{prot}) simulates the direct clip rule.

The Q clip bound is locally tight on $r\le s$ weights of size $u$ on the two sides with $(r+s)u\le1$. Pair $r$ directions with common overlap $\sqrt{E(2ru-E)}/(ru)$ for $E\le ru$, and overlap one thereafter. Each plane contributes clipped trace $u(2-|c|)$ and error $u(1-\sqrt{1-|c|^2})$. The remaining directions cost nothing in error.

\subsection{Sparse propagation of piecewise-linear spectral profiles}
A verified clip $(u,v)$ supplies $T_d\ge v-du$ for all ranks. The pointwise maximum of zero and all verified affine bounds defines a convex lower profile. For the resulting profile,
\[
 \mu_r=X_{r-1}-2X_r+X_{r+1}\ge0,\quad
 X_d=\sum_{r\ge1}\mu_r\pos{r-d},\quad x_i=\sum_{r\ge i}\mu_r .
\]
The inverse conversion is exact for the profile. To lower-bound $C_u$, minimize $X_d+du$ over zero and every positive breakpoint, since between them the expression is affine and the remaining tail is zero. A minimum over a few arbitrary sampled ranks would be unsound. For a general interval $[i,j]$ one can instead use $X_j+iu$ throughout. Every rank must be covered.

\begin{theorem}[Sparse pair propagation]\label{sparse}
For a fixed price the right side of Theorem~\ref{transfer} is a convex profile. Start with masses $\mu+\nu$ from the two inputs. For each pair of positive breakpoints $r,s$, remove
\[
 h_{rs}=F_b(x_r,y_s)-F_b(x_{r+1},y_s)-F_b(x_r,y_{s+1})+F_b(x_{r+1},y_{s+1})
\]
from each of $r,s$ and put that amount at $r+s$. The resulting nonnegative masses represent the entire profile.
\end{theorem}
\begin{proof}
The mixed derivative in the interior is
$\sqrt{(1+b^2)/2}\,xy/(x^2+y^2)^{3/2}\ge0$.
The endpoint pieces are linear and match first derivatives at interior boundaries. Use continuity at the axes and at $b=1$. Thus rectangle increments are nonnegative. Their row sums are at most $\mu_r$ since $F_b$ vanishes on the axes and is 1-Lipschitz in each argument (all minimizing slopes lie in $[0,1]$). The column bound is symmetric. For fixed $r,s$, the number of indices $1\le i\le d$ with $i\le r$ and $d+1-i\le s$ is
$\pos{r+s-d}-\pos{r-d}-\pos{s-d}$. Telescope the rectangles in $F_b$ and exchange sums. The three terms give precisely the asserted moves, charging both sides when $r=s$.
\end{proof}
For the scalar kernel the rectangles reduce to overlaps of intervals of heights, computable by a two-list merge. For full pairing there can be quadratically many sums: choose disjoint sets of ranks $1,\ldots,g$ and $2g,4g,\ldots,2g^2$. At $b=1$ and strictly positive drops the interior rectangles are positive and sums are distinct. We therefore project back to a fixed threshold grid after each group.
\subsection{Upper bounds on the strength of the local analysis}\label{ceiling}
Consider one public vertex per layer and a binary final answer. Fix the original reference states. Start with the root tail. For each reachable reference subset allow same-rank transport, every disjoint bipartition and every integer rank in Theorem~\ref{transfer} with every real $b\ge0$, subtracting $b\eps/h$ using the full separating mass. If $h=0$ allow only free addition at that split. Take maxima, convert between tails, supporting lines and clips, and allow the direct clip rule above. Conclude by a positive tail at $W$ or by~(\ref{end}) on any terminal subsets. This is the \emph{local calculus}. It propagates spectral bounds forward on the fixed reference states, with a separate error budget for each test. Prefix refinements, shared errors, entropy bounds and backward inference from a candidate width would extend the set of inference rules. Its scalar variant replaces the paired update by~(\ref{prot}).

\begin{theorem}[Ceiling certificate]\label{bar}
Let each group have a nonnegative, nonincreasing piecewise-linear convex profile, vanishing from rank $W$ on, majorizing the exact root where applicable. Check at its integral knots, including zero and the zero endpoint, that it dominates transport from parent profiles and free additions. For each priced split at a knot $d$, take the anti-diagonal pairs of drops of the two input profiles. It suffices to exhibit
\[
 0\le u_i\le\min(x_i,y_{d+1-i}),\quad
 \sum_i u_i\le E,\quad
 U_d\ge X_d+Y_d+\sum_{i=1}^d G_{u_i}(x_i,y_{d+1-i}).
\]
If all terminal opposite-label subset pairs satisfy
$\min_{j=0}^W(X_j+Y_{W-j})\le\eps$, the local calculus cannot exclude $W$. In the scalar variant one may instead check~(\ref{prot}) at each knot.
\end{theorem}
\begin{proof}
Take the ideal update, maximizing over all prices. Although individual drops need not be ordered between profiles, the update is monotone in the \emph{tails}. For each price an optimal vector of compression eigenvalues can be sorted: swapping an inversion decreases or preserves both weighted costs since $x_i$ decreases and its partner increases. The summation by parts in Theorem~\ref{transfer} now has nonnegative coefficients for each input. Taking the minimum over sorted vectors and the supremum over prices preserves monotonicity. Thus predecessor upper bounds are legitimate.

For any one pair, two pure weighted vectors with overlap squared $u(x+y-u)/(xy)$ have error $u$ and discarded mass $G_u$. Hence $F_b\le G_u+bu$ simultaneously for all prices, including by continuity on the axes. Sum and subtract $bE$. This is weak duality. The ideal update is convex and nonincreasing by Theorem~\ref{sparse}, including under pointwise maxima and transport. For the scalar update the convolution merges decreasing drops and both coefficients are nonnegative. Chords therefore cover all omitted ranks and the zero endpoint covers all later ranks. This argument applies to arbitrary allocations by induction first on layers and then on subset size. A clip followed by a supporting line cannot exceed the ideal profile. The direct clip rule is already dominated by the scalar update. Finally the maximum common-threshold terminal charge is the displayed convolution: take the largest $W$ drops from both lists, with the threshold between the last taken and first untaken. Equal drops, empty sets and padded zeros are allowed.
\end{proof}

\section{Development Benchmarks and Controlled Comparisons}\label{panel}
\paragraph{Running times and trusted components.}
The free-word search used one Arm64 CPU process, ran for 20.93 seconds and required less than 308 MiB of memory. Checks of the affine constants, word loads and cuts took 0.045, 0.874 and 0.341 seconds. The 190-row grid took 0.485 seconds and the seven-group pricing check 0.704, including startup. The universal price checks, indexed-access extremization and backward signed replay took 0.276, 0.316 and 1.002 seconds. Replay trusts the arithmetic kernels and the proofs connecting them to the model.

\paragraph{Protocol.}
Set the independent probability of one to $1/v$. Our fixed panel comprises R2, occurrence of 111 (R3), and parity of overlapping 11 occurrences (RS), at eight lengths from 6 to 32 and $v=2,4,8$. These are 72 related development instances. We count matching rounded bit bounds. Q lower bounds also apply to D, and feasible D programs work in Q.

\begin{table}[htbp]\centering
\caption{New Q bit decisions relative to the reference portfolio, ten ppm. K uses end-aware sequential prices with final-run groups. Tree uses the same weights with log Jensen. Slots give feasible dimensions. Bits give the final Q decision.}\label{changes}
{\small\setlength{\tabcolsep}{3.5pt}\begin{tabular}{rlrrrrr}\toprule ID & Task $(n,v)$ & Prior & K & Tree & Slots & Bits\\\midrule
14 & R2 (16,8) & 1993 & 2280 & 2313 & 3193 & 12\\
19 & R2 (24,4) & 113784 & 132685 & 134256 & 150049 & 18\\
20 & R2 (24,8) & 59061 & 77830 & 81736 & 131072 & 17\\
21 & R2 (32,2) & 2671430 & 2884099 & 4564734 & 7049155 & 23\\
35 & R3 (12,8) & 473 & 520 & 564 & 979 & 10\\
43 & R3 (24,4) & 1017184 & 1193781 & 1225090 & 1468189 & 21\\
\bottomrule\end{tabular}} \space
\end{table}
\paragraph{Contributions of routing and leaf weights.}
With the archived reference bounds and original constructions, Q decisions rise from 52 to 57. For ID20 a direct slot certificate with $116\,400$ records loses at most $3363729436873429/8^{24}$ of the mass, yielding one additional exact decision. D goes from 57 to 59 including this replacement. At one and one hundred ppm the reference Q counts are 57 and 34. With the replacement and frozen ten-ppm weights for the added Jensen tests they become 59 and 36. These sensitivity runs omit new tangent optimizations.

The six additional decisions raise the number of exact bit counts in model Q to 58. With the corresponding upper witnesses, refined KMW recovers five and balanced OV recovers ID21. Together, these sequential methods reproduce all six decisions on the development panel. At the same fine weights on ID19, OV with the top-weight test gives $129\,953$, below the threshold $131\,072$, whereas the linear endpoint bound exceeds that threshold. For ID21 the same comparison gives $3\,776\,558$ versus $2\,884\,099$. With flat weights and source-conditional suffixes OV and log Jensen give $3\,281\,198$ and $4\,181\,589$. With balanced suffixes and flat weights they give $4\,474\,175$ and $5\,201\,614$. Optimizing the routing alone therefore suffices for this decision. In this ablation the nonlinear proof applies Jensen to weighted loss, then fills the highest prior weights first.

A forward spectral calculus also fails on five cases despite access to all scalar prices and integer ranks under fixed grouping (Appendix~\ref{forward}). Its limits differ from the adaptive comparison.
\section{Proofs of the Universal Certificate Bounds}\label{proofprice}

\subsection{Sharp multiplicative bounds on the error thresholds}\label{app:calculus-ratio}
We use the systems and unnormalized thresholds defined in Section~\ref{sec:added}. The task and input distribution are fixed throughout each comparison, and all tests at width $W$ use one error table and one integer rank split.

For a forced rank $r$ on $m$ leaves with $r<m$ the discounted bound on every subcode is equivalent to charging only positive excess over $f(\lambda)$ with capacity $r(1-f(\lambda))$: restrict to positive leaves, retaining the compulsory root. If $r\ge m$ it is automatic. Here a test includes its selected histories, replacements and
ideal transcript. Zero-mass words remain in the table with errors in $[0,1]$. Include the empty code. Immediate stopping in a whole-space test gives a single empty list with value one. A compulsory root with error $a$ still gives list value $1-a$ on a single leaf. For aligned tape averages pad with identity probes of loss zero. For changing leaf sets only average the separate inequalities. The rank root, if required, is always the first actual probe. All deterministic choices of the tape are included. The system includes all such
tests. Adding a tree test always retains its pathwise counterpart. These systems share the table and the ranks. The joint spectral constraints of Theorem~\ref{main} enter only in the comparison with realizable programs.

We prove Theorem~\ref{thm:price-limits} under the preceding conventions. The comparison concerns the minimum error of a table satisfying each system of inequalities. Physical realizations impose the additional requirement of shared operators.

\paragraph{Ordinary trees.}
Let $c=4d$. For $t\ge 0$ we have $f(ct)\le h(t)$, where
$h(t)=((1-t)_+/(1+t))^2$ is the OV success bound.
On $(0,1/c)$ the derivative of $h(t)-f(ct)$ has the sign of
\[
 (4-2c)+(3-2c)t+(1-3c)t^2-ct^3 .
\]
Since $3/2<c<2$ this polynomial decreases. Both endpoint differences
are nonnegative. Beyond this interval $f(ct)=0$.

Given any passing table, replace each error by $\min(1,ce)$,
preserving the rank split. If $t$ was the summed error of an
individual ideal path, the new sum is at least $\min(1,ct)$.
Thus the new tree reward of this leaf is bounded by its original
path guarantee $h(t)$. This applies simultaneously to every test.
For tapes apply the comparison first per fixed tape, then Jensen to
the tree reward. To avoid any assumption of monotonicity for
individual list tests, the following observation ensures that
the new table also passes the old tests.

\paragraph{Monotonicity for lists alone.}
If $z_i$ increases to $z_i'$ and $z_i<1$, tensor the original
realization with a fresh factor for that occurrence. On the fresh
pure input use a projection of success
$(1-z_i')/(1-z_i)$ at that step only, tensored with its original
projection. All other steps act identically on the new factor.
The new sequential success cannot increase. Doing this for every
occurrence proves that the list minimum is nonincreasing in every
error. The argument needs arbitrary finite dimension on each list,
as specified in the path calculus. Summing, testing arbitrary priors,
and averaging preserves feasibility. The new price is at most
$c$ times the old one. This proves the first upper bound.

\paragraph{Sharpness for ordinary trees.}
In Appendix~\ref{scale} replace the fixed $1/5$ by any fixed
$t\in(0,1/4)$. The balanced lower limit and the path upper limit
still hold. The same subtree counts, charge concentration and
vanishing endpoint terms yield $f(t)$ and $h(t)$ respectively.
Even the alternating upper limit $\exp(-4t)$ suffices here.
For any $0<c'<4d$, choose $t$ small enough that
$\exp(-4t)<f(c't)$ by the derivatives at zero.
Choose a closed interval of positive length strictly between those
values and above $1/2$. Infinitely many $n$ put
$W_n/M_n$ in this interval for the largest power of two $W_n$
below $M_n$, by the density argument in that appendix.
At $\epsilon_n=tM_n/(\alpha n2^n)$ the safe-word table passes
the path rules, including separate rank rounding. At
$c'\epsilon_n$ the balanced tree excludes $W_n$.
Thus no smaller uniform factor suffices. For example at $n=283$, $t=1/1528$, $W_n=2^{197}$, the alternating upper bound with two rounding units, the width and the balanced lower bound at $1.5\epsilon_n$ are respectively below $.997405$, in $(.997411,.997412)$ and above $.997446$, all divided by $M_n$.

\paragraph{Discounted trees.}
For one rank-root list write $a$ for root error, $b$ for the sum
of the remaining errors, and $s$ for the minimum sequential success.
Use $G(x)=2\ln(1+x)-x=d(1-f(x))$ on $[0,1]$, constant thereafter.
We prove, for $0<\lambda\le1$,
\begin{equation}\label{eq:discount-scalar}
 G(2(\lambda a+b))\ \ge\ G(\lambda)(1-s).
\end{equation}
This suffices. After the change $e'=\min(1,2e)$ a capped root
or capped later occurrence already incurs discounted loss at least
$\lambda$. Otherwise the loss is exactly $2(\lambda a+b)$.
The new leaf reward is therefore at most
$f(\lambda)+(1-f(\lambda))s$.
Summing over $m$ leaves and using $\sum s\le r$ gives
$r+(m-r)f(\lambda)$, precisely Lemma~\ref{discount}.
With any nonnegative weights the same comparison gives
$f(\lambda)\sum_i w_i+(1-f(\lambda))\sum_{\mathrm{top}\ r}w_i$
as an upper bound. The case $\lambda=0$ is vacuous. Jensen again handles tape averages.
Ordinary trees follow from $2>4d$, and list monotonicity preserves
the original constraints.

For $3/4\le\lambda\le1$ put $t=a+b$. It suffices by OV to show
$G(2\lambda t)\ge G(\lambda)4t/(1+t)^2$ for $0\le t\le1/2$.
For larger $t$ the left side is already at least $G(\lambda)$.
Write $v=2\lambda$ and $j=4G(\lambda)/v\le1$, using concavity of
$G$ and $G(3/4)<3/8$. The derivative of the difference has the sign of
\[
 (1-j)+(3-v-j(v-1))t+(3-3v+jv)t^2+(1-3v)t^3-vt^4 .
\]
The constant and linear coefficients are nonnegative, all others
nonpositive. There is at most one positive sign change from
increasing to decreasing, and both endpoint values are nonnegative.

For $0<\lambda\le3/4$, put $r=\sqrt{s}$, $u=1-r$ and
$\eta=(1-\sqrt{1-\lambda})/(1+\sqrt{1-\lambda})$.
Telescoping the overlap from just after the first projection and
using Cauchy--Schwarz as in Appendix~\ref{more} gives
$1-a\le r+\sqrt{b(1-a-s)}$. Consequently
\[
 \lambda a+b\ge\lambda u(1-\eta r).
\]
This is immediate for $a\ge u$. Otherwise put $v=u-a$ and use
$v^2/(ur+v)-\lambda v\ge-ur(1-\sqrt{1-\lambda})^2$
by completing a square.
Set $z=2u(1-\eta+\eta u)$. If $z\ge1$ we are done.
For $0\le z\le1$,
\begin{align*}
 G(\lambda z)-zG(\lambda)
 &=2z(1-z)\int_0^\lambda\frac{t\,dt}{(1+t)(1+zt)}\\
 &\ge z(1-z)\lambda^2/(1+2\lambda/3)^2 .
\end{align*}
Use $1+zt\le1+t$ and Jensen with density $2t/\lambda^2$.
Since $G(\lambda)\le\lambda/(1+\lambda)$ by differentiation,
the coefficient after division by $G(\lambda)$ is at least
$\lambda(1+\lambda)/(1+2\lambda/3)^2\ge 2\lambda/3
\ge\eta/(1-\eta)$. Thus
\[
 G(\lambda z)/G(\lambda)\ge z+2\eta u(1-z)
 \ge 2u-u^2=1-s ,
\]
where the last step uses $z\le2u$ and $\eta\le1/3$.
This proves~\eqref{eq:discount-scalar}.

\paragraph{Two steps attain the limiting factor.}
For $m=2^j+1$, $j\ge1$, read a uniform row $i\in[m]$ and then
an independent request. A wildcard $A$ accepts every row.
Request $B_l$, for $l=1,\ldots,m-1$, asks if $i=l$.
The probabilities are $p$ for $A$ and $q=(1-p)/(m-1)$ per other
request. Put $\lambda=p/q\le1$ and $W=2m-2$.

Fix ranks $m-1,m-1$. Give every wildcard word error
$z=1-\sqrt{1-1/m}$ and all others zero. At cut one every
compulsory same-answer completion has at most $m-1$ rows,
except $A$ on the accepting side. At the final cut a branch with
several leaves must have a common last letter to undo before the
first informative probe. The same count therefore applies. At
cut zero there is at most one leaf. On the exceptional branch
with all $m$ rows each leaf requires a further informative test
with zero error. Use a line of success $1-z$ at the root and project
back onto the input line on this later query. Any extra tests can use
independent factors. This gives sequential success at most
$(1-z)^2$ per leaf, hence a sum at most $m-1$.
For ordinary trees the same branch contributes at most $mf(z)\le m-1$:
indeed $mG(z)\ge mz(1-z)=\sqrt{1-1/m}/(1+\sqrt{1-1/m})>d$.
A whole-space tree reduces to two rank branches at its first
informative split. Earlier constant tests do not increase these
upper witnesses. This covers priors since all rewards are in $[0,1]$.
Take bounds per fixed tape before averaging.

If the accepting rank is at most $m-1$, use $A$ as a discounted
root on all rows, then query the $B_l$ once each as needed.
The unit tangent gives total discounted loss at least $G(\lambda)$.
No word is charged twice. The sum of $G$ on the discounted leaf costs must be at least $G(\lambda)$. By concavity their sum of costs is at least $mG^{-1}(G(\lambda)/m)$, using the inverse on $[0,1]$. If the rejecting rank is at most $m-2$,
use $B_1$ on its $m-1$ rejecting rows followed by the other singleton
queries. Here the sum of $G$ on undiscounted costs is at least $d\ge G(\lambda)$.
Pad the latter list of costs by one zero to apply the same Jensen bound. Each unit costs at least $q/m$ in raw probability since $p=\lambda q$. One of these rank deficiencies is necessary. Thus
\[
 T_{\rm P}\le T_{\rm F}\le pz,\qquad
 T_{\rm Dsc}\ge qG^{-1}(G(\lambda)/m)\ge qG(\lambda)/m.
\]
\[
 \frac{qG(\lambda)}{mpz}
 =\frac{G(\lambda)}{\lambda}(1+\sqrt{1-1/m})\longrightarrow2
\]
as $j\to\infty$ with $\lambda=1/m$. Hence even relative to
$T_{\rm F}$ the factor two is sharp. An exact program uses $m$
accepting and $m-1$ rejecting slots. Store distinct rows, inject
each request's two classes into the respective slots, and extend
to a permutation. Width $2m-2$ can instead miss one wildcard row
and pay $p/m$.

For $m=3$ and $p=32$ ppm, the ordinary table costs under $5.872110$
ppm while the discounted lower bound exceeds $10.666211$ ppm.
For $p=1/10$ the respective bounds are $1.836\%$ and $2.861\%$,
separating also at a $2\%$ budget. Both are constructed decision
examples. The threshold bounds suffice to establish both decisions.
At the terminal cut the nine words have two decodable five-word subcodes: a three-row wildcard branch and either pair rejected by one singleton request. For either choice the three wildcard leaves sum to at most two and the two remaining leaves to at most two. The ceiling therefore depends on the structure of the two subcodes as well as their cardinalities.

\paragraph{Binary realization of the lower example.}
Use a flag selecting a special row with probability $1/m$, otherwise an ordinary row given by $j$ fair bits $X$. Read $j$ more fair bits $Y$, then an independent mode, wildcard with probability $p$ or equality with probability $1-p$. Equality accepts ordinary rows with $X=Y$. Before the last bit use the special slot or XOR $X,Y$ into an ordinary slot (swap the special initial slot to zero on the ordinary flag). The same two final injections work. Equal slots cannot be distinguished by any completion or common undo. At every noninitial preterminal cut at most $m$ slots occur and a fixed equality completion permutes them before testing one. At the final cut use the same branch argument as above. Hence the same wildcard table passes F.

At the row cut use one history per row, sampling the special row's unused $X$ fairly. In the accepting deficiency start with the wildcard and uniform $Y$, then ask the equality questions once each. Otherwise use equality to zero as the ordinary compulsory rejecting root on all rows except zero and ask the other equalities once each. The answers distinguish the selected rows. Averaging the unused bits pays $\lambda$ units for the wildcard and one for each equality with the same domination by $m/q$ times source mass. Both lower bounds persist. Biases vary with length.
\subsection{Extremal thresholds for indexed access}\label{app:indexprice}
Fix $W=2^b$, $b\ge1$ an integer. Let the price use \emph{unnormalized}
average loss, without dividing by the probability of any cylinder.
Consider a uniform table $e_x=z$. For a leaf of depth $l\ge1$ put
\[
 u_l=(1-z)\left(\frac{(1-lz)_+}{1+(l-2)z}\right)^2,\quad
 v_l=f(lz),\quad
 w_l=\sup_{0\le\lambda\le1}
 \frac{[f((l-1+\lambda)z)-f(\lambda)]_+}{1-f(\lambda)} .
\]
At $z=1$ take $u_l=0$. Use zero for the quotient at $\lambda=0$. For the path, ordinary,
and discounted systems respectively let $q_l$ be $u_l$,
$\max(u_l,v_l)$, and $\max(u_l,v_l,w_l)$.
Let $z_b$ be the least $z$ in $[0,1/(b+1)]$ with
$2^l q_l(z)\le2^b$ for all $l\ge1$. Write $z_{b,N}$ for the same minimum testing only depths through $N$.

\begin{theorem}\label{thm:indexprice}
In each system the maximum error threshold over finite Boolean tasks and
laws is $z_b$. For $N$ a power of two with $N\ge3(b+2)$ the same
task attains all three maxima: read $N$ uniform independent bits,
then an independent uniform binary address, and return the addressed bit.
At every power-of-two data length $N$, indexed access has exact price $z_{b,N}$.
All three maxima are $1/(b+2\log_2 b+O(1))$ as $b$ grows.
\end{theorem}
\begin{proof}
$u_l$ is the list minimum from Appendix~\ref{app:list}.
Here is a direct derivation. For $0<lz<1$, $l>1$, put
$B=1-z$ and $S=(l-1)z$. After the first projection $s_1=a_1=B$.
Summing the drop costs and applying Cauchy--Schwarz gives
\[
 (B-a_l)^2/S+a_l^2/B\le B.
\]
The lower root $a_l=B(B-S)/(B+S)$ is attained. Interpolate the
overlaps linearly from $a_1$ to this root. In the elimination
criterion of Appendix~\ref{app:list}, $L_i$ is convex quadratic in
$i-1$ and one at both ends. Thus $s_l=a_l^2/B$ is optimal. A single
test or zero error is immediate. At $lz\ge1$ take
$a_i=(1-iz)_+$ for zero success, including equality. All three
rewards vanish for $lz\ge1$,
since $(l-1+\lambda)z\ge\lambda$ there. Thus $1/(b+1)$ works,
and the closed constraints admit a least point.

Give both ranks $2^{b-1}$. Distinct leaves have prefix-free binary
transcripts, so the sum of $2^{-l}$ is at most one, or at most
one half with compulsory fixed root answer. A depth-zero leaf is
trivial. The scalar constraints imply all success sums by multiplication
by $2^b$. For a discounted test first subtract $f(\lambda)$ per leaf,
discard negative remainders and divide by $1-f(\lambda)$. Each resulting
reward lies in $[0,1]$, so the rank sum implies the corresponding
top-rank bound for every prior. This proves the universal upper bound,
including public tape averages. This argument allows independent
occurrences in a path list. It imposes no common realization across
leaves or repeated labels.

To see why the finite truncation suffices, fix an indexed-access
decoder on prefixes of length $t$. Drop all nonbranching tests
except a compulsory root. Any undo on the original prefix removes
only letters common to the surviving histories. Inserted suffixes
are known on this branch. For $t<N$, each probe therefore asks a
constant or one of the $t$ original data bits. Even with a constant
root the reduced length is at most $t+1\le N$.

For $t\ge N$ write $A$ for the original address prefix padded on
the right with zeros, separately for each history. Number the data
bits from zero and use coordinates $Y_j=X_{j\oplus A}$. While all
data remain, a replacement address differs from $A$ by a mask
common to the survivors: the stripped address bits are common.
Thus the question reads one fixed $Y_j$. Once data are removed,
the entire old address is common and again each question reads
one coordinate or a constant. No coordinate splits twice along a
path. A compulsory root on the completed prefixes consumes one
coordinate even when its answer is fixed. If a common block is
removed before starting, start instead at that shorter cut, which
retains distinct histories. Thus the same Kraft argument applies
through depth $N$. Restoring unary probes cannot increase the
minimum list success or tree reward. This also covers $b\ge N$,
where the price is zero.

Conversely take any passing indexed-access table with mean $z$. For each $l\le N$, sample $l$ distinct ordered positions
uniformly and fix all other data by independent fair bits. Use as
histories all $2^l$ assignments on those positions. At the data cut
query the selected addresses in order, restoring the cut between
queries. This is a complete depth-$l$ decoder. For a whole-word
start append the first common address. Under a uniform leaf and the
random choices each queried word has the original law. Convexity of
the list minimum and of $f$ therefore forces the first two applicable
inequalities. For discounting, partition the code by first answer.
Apply the rank test to each half, with the same $\lambda$. The ranks
sum to $2^b$, so addition and Jensen impose the third inequality as well.
For each fixed tape, sum over all leaves first, then divide by $2^l$ and average over tapes.
Each address has marginal $1/N$, independently of the filled word,
although within a tape the questions are dependent. Hence every
passing table costs at least $z_{b,N}$.

For any positive even $j$, if depth $b+j$ is tested, OV gives
$h((b+j)z)\le2^{-j}$, hence
\[
 1/z\le (b+j)(2^{j/2}+1)/(2^{j/2}-1).
\]
Taking $N$ at least the floor of this right side makes every
omitted depth vacuous. Use $j=2$ for the stated bound. For a
fixed positive budget $\eps$, $N\ge\lceil1/\eps\rceil$ suffices
for the decision directly.

For the rate take $b\ge2$ and $K=b+\lfloor2\log_2 b\rfloor-2$.
At $z=1/K$, for $b<l\le K$ let $j=K+1-l$.
Use $u_l\le(1-lz)^2$, $w_l\le f((l-1)z)$ and
$f(t)\le(1-t)_+^2/(2d)$ (integrate $-f'$).
Then $2^{l-b}q_l\le 2^{K+1-b}j^2/(2d K^2 2^j)
\le9/(32d)<1$. Larger depths contribute zero.
Conversely take $l=b+\lceil2\log_2 b\rceil$. By OV,
$h(lz_b)\le b^{-2}$, so $1/z_b\le l(1+2/(b-1))$.
\end{proof}

\paragraph{Comparison with a single cut.}
Every physical implementation, or even one witness implementing all probabilities
at the data cut by states and address effects, is a random access
code~\cite[Thm.~2.3]{nayak99}. We give the average-error argument explicitly. For uniform data $X$, memory $Q$, individual
bit errors $e_i$ and mean $e$, independence, the chain rule and
binary Fano give
\[
 b\ge I(X:Q)\ge\sum_i I(X_i:Q)\ge\sum_i(1-H_2(e_i))
 \ge N(1-H_2(e)).
\]
Here Holevo bounds mutual information by $\log_2 W$.
The chain rule uses $I(X_i:Q\mid X_{<i})\ge I(X_i:Q)$, and measuring
the address effect cannot increase information. Concavity of binary
entropy gives the final inequality. Thus if $b/N\to0$ actual optimal
error tends to $1/2$ (constant guessing suffices), even though the
three prices vanish when also $b\to\infty$.

A stronger finite test follows from Akibue et al.~\cite[Theorem~2,
Eq.~(39)]{akibue}. For even $m\ge2$ and $\eps<1/2$,
\[
 2^b\sum_{k=0}^N \binom{N}{k}(N-2k)^m
 \ge 2^{N+1}[N(1-2\eps)]^m .
\]
Let $R_i$ be the difference of the two address effects
and $Y=\sum_i(-1)^{X_i}R_i$. Mean expectation on the code states
is at least $N(1-2\eps)$. By convexity its positive part raised
to $m$ is bounded by the average trace of $(Y_+)^m$, half the
average trace of $Y^m$ by symmetry. In the expansion only even
multiplicities survive. Each trace is at most $2^b$ in modulus.
Counting the surviving monomials by setting all $R_i=1$ gives
the formula.

\begin{center}
\small
\begin{tabular}{rrrrrrr}\toprule
Data & Error & P & F & Dsc & Entropy & Moment\\\midrule
128 & 2\% & 38 & 39 & 39 & 110 & 111\\
131072 & 10 ppm & 99965 & 99967 & 99967 & 131049 & 131049\\
\bottomrule\end{tabular}
\end{center}
The middle three entries are exact proof ceilings in required bits:
one fewer is excluded and the stated number of bits admits a passing table.
The final two are necessary bits for implementations. Use $m=238$
and $754494$, respectively. The 238th-moment test gives
$110.00238\ldots$ before rounding, also verified by integers. For
the second use symmetry and sum through $k=64$ on one side, bounding
the tail by a geometric series since the successive ratios decrease.
The constructions below give the intervals $111$--$120$ and $131049$--$131068$ for Q memory in bits. The exact average-success bounds of Tan and Jafar~\cite[Thm.~1]{tj26} address compression by one or two bits, whereas these constructions save eight and four.

\paragraph{Pairing across halves.} A smaller feasible upper bound at the stated budgets uses ordinary
two-to-one quantum random access codes~\cite[Sec.~3.3.1]{qrac26}. Choose $m\le N/2$ matching
positions between the first and second halves of the data.
Use one qubit per chosen pair and one per unpaired bit, hence $N-m$
in all. For a pair $(x,y)$ prepare a qubit in the $XZ$ plane at
Bloch angle $(-1)^x\pi/4$ from the positive $Z$ axis toward $X$ when
reading $x$, then apply Pauli $X$ if $y=1$. Thus its $X,Z$ expectations
are $(-1)^x/\sqrt2,(-1)^y/\sqrt2$. The high address bit chooses
between applying Hadamard to every paired qubit (first half) and
swapping ordinary matching positions (second half). The lower address
bits route a qubit in the first half to position zero by XOR
permutations. Measure $Z$. The first bank holds a slot per first-half position. The second holds only unpaired partners. A low address bit set to one swaps the disjoint pairs of first-bank slots differing in that bit, with no address workspace. All operations depend only on time and
current letter. The mean error is $m(1-1/\sqrt2)/N$. Taking $m=8,4$
in the two rows gives upper bounds of $120$ and $131068$ bits.
\paragraph{A feasible program below full storage.}
Partition the data into $D$ equal blocks of size $L=N/D$ for $D$
a power of two. Use one zero-initialized qubit per block.
Rotate its real amplitude vector through $(2X_i-1)\theta/2$
at each letter in that block, with $\sin\theta=1/\sqrt L$ and
$\theta\in[0,\pi/2]$. On each high address bit permute qubit
indices by XOR with the corresponding mask when set. Ignore low
bits and read the first qubit in the $X$ basis, assigning plus
to one. Averaging the other independent signs gives error
$(1-\sin\theta\cos^{L-1}\theta)/2$. Explicit matrix replay on all
64 words at $N=4$ gives $.33762,.25,0$ for $D=1,2,4$, versus
$.5$ for guessing. This construction illustrates the interface,
without claiming optimality. For $1\le b\le N$ take $D=2^{\lfloor\log_2 b\rfloor}$. Then the advantage over guessing is at least $1/(2\sqrt{eL})$ (here $e$ is Euler's number), by $\ln(1+1/(L-1))\le1/(L-1)$ for $L>1$. The entropy bound gives at most $\sqrt{b\ln 2/(2N)}$ by the second derivative of binary entropy.

\paragraph{Numerical certification.}
At both displayed budgets test $b<l<1/\eps$. For two percent
depth 47 rejects P at $b=37$ and F at $38$. At ten ppm depth
99997 rejects P at $99964$ and F at $99966$. At $l>b$
the discounted condition is equivalent to nonnegativity of
\[
 J(\lambda)=G((l-1+\lambda)z)-(1-2^{b-l})G(\lambda).
\]
Depths with $lz\ge1$ are automatic. Otherwise put $c=1-2^{b-l}$
and $x=(l-1)z$. Clearing positive denominators in $J'$ gives
\[
 z(c-z)\lambda^2+[z(1-x-z)+c(1+x-z)]\lambda
 +z(1-x)-c(1+x).
\]
For $0<z<1/l$ this is strictly increasing on $[0,1]$ with
opposite endpoint signs. Evaluate the positive root and $J$ by
192-bit ball arithmetic. At $b=1$ the discounted price changes
from $.1321476\ldots$ at $N=2$ to $.1508156\ldots$ at $N=4$,
already the universal extremum.

\subsection{Sharp additive bounds on certified memory}\label{app:bit-limits}
We prove Theorem~\ref{thm:bits-limits} with $b_S$ as defined in Section~\ref{sec:added}. The systems are nested. Increasing a rank preserves feasibility, and an exact permutation program exists at sufficiently large width.
\begin{proof}

Only marginal lists are used in P. A compulsory rank root of
constant intended answer can be deleted to obtain a whole-space
test: restrict to its histories and start on its common completion,
then run the prescribed continuation without measuring the root. A single remaining leaf may stop immediately and contributes one. The law, including any zero-mass words, has no role in this operation. All remaining undisturbed
errors are unchanged. Work per fixed tape, taking averages afterwards.

For root error $a$ and remaining summed loss $b$, write
\[
 g=\frac{[f(\lambda a+b)-f(\lambda)]_+}{1-f(\lambda)}
    \le f(b),\qquad 0<\lambda\le1.
\]
Here $f$ decreases and takes values in $[0,1]$.
Thus a table passing F at width $W$ passes Dsc at width $2W$,
allocating rank $W$ to each side. The discounted excess
sums to at most $W$ by root deletion, and $\lambda=0$ is vacuous.

For the other direction we claim
\begin{equation}\label{eq:root-budget}
 g\le h(b)+2h(a+b).
\end{equation}
If a table passes P with ranks $r_0+r_1=W$, OV gives sums at most
$W$ on the first term by root deletion and $2r_y$ on the second
for answer $y$. Hence choose ranks $W+2r_y$, summing to $4W$.
The ordinary whole-space inequalities hold too:
$f(t)\le (1-t)^2/(2d(1+t))\le 3h(t)$ for $0\le t\le1$
by integrating $-f'$, and both sides vanish beyond one.
All list inequalities survive padding. At $x=\lambda$ the excess is zero. The case $b=0$ needs no positive denominator other than $1-f(\lambda)$, and $b\ge1$ forces zero excess. As each excess reward lies
in $[0,1]$, total capacity implies the top-rank prior bounds.
Aligned tape averages follow by convexity of the tree rewards for
each fixed discount. With varying leaf sets take the inequalities separately.
There is no requirement to preserve projections while padding: we
keep the scalar errors and enlarge only capacities. Zero-probability
words still have entries and may serve as probes. This proves the bit bounds.

To check~\eqref{eq:root-budget}, only $x=\lambda a+b<\lambda$
matters. Here $t=a+b<1$ and
\[
 G(\lambda)\ge\frac{\lambda}{1+2\lambda},
 \qquad
 G(\lambda)-G(x)\le
 \frac{(\lambda-x)(2-\lambda-x)}{2(1+x)} .
\]
For the first difference the derivative has the sign of
$\lambda(1-2\lambda^2)$ and both endpoints are nonnegative.
For the second, integrate $G'$ using $1+u\ge1+x$.
Write $\delta=1-a-b$, $B=1-b$, $u=\delta/(2-\delta)$,
$v=B/(2-B)$, so $0<u\le v\le1$. For $B\ge5/6$, concavity gives
$g\le1-x/\lambda\le\delta\le2u\le2u^2+1/2\le2u^2+v^2$.
Otherwise put $K=(1-\lambda)/(\lambda\delta)$. Substitution in
the two bounds above gives
\[
 g\le\frac{3\delta^2[1+2BK-(1-B^2)K^2]}
              {2[2-\delta+(2-B)\delta K]} .
\]
The factor three replaces $1+2\lambda$. To bound this by $2u^2+v^2$ it suffices to show
\[
 1+2BK-(1-B^2)K^2\le H[1+(2-B)uK],\qquad
 H=(1+u)(2+v^2/u^2)/3.
\]
$H$ decreases in $u\le v$ so $H\ge1+v$, and
$H(2-B)u\ge (2-B)(2u+v^2/u)/3\ge 2\sqrt{2}B/3\ge 9B/10$.
Now $11BK/10-(1-B^2)K^2\le v$ by completing the square,
since $121B(2-B)/100\le121/100<11/9\le4(1-B^2)$.

For attainment use uniform INDEX with $N=32$ and error $1/27$.
By Theorem~\ref{thm:indexprice}, the path capacity
$\max_{l\le32} 2^l u_l$ is $436207616/7203$ at $l=24$
(check the 26 nonzero rational terms), strictly between
$2^{15}$ and $2^{16}$. At the same depth
$2^{24}f(8/9)>139228>2^{17}$. The inequalities above now
force $(b_{\rm P},b_{\rm F},b_{\rm Dsc})=(16,18,18)$.
The nine-word example at ten ppm has $b_{\rm F}\le2$
and $b_{\rm Dsc}\ge3$, giving the other equality. The three-row test restricted to the two singleton requests has P success sum at least $3-12\eps/q>2$ for both examples below, by Gao's inequality. This excludes one bit. Dsc excludes two, and the five-slot injection uses three bits in both D and Q.
\begin{center}
\begin{tabular}{lrrrrr}\toprule
Wildcard and budget&P&F&Dsc&Q bits&D bits\\\midrule
32 ppm, 10 ppm&2&2&3&3&3\\
$.1$, $.02$&2&2&3&3&3\\
\bottomrule\end{tabular}
\end{center}
\end{proof}
\section{Information Preserved across Cuts}
We characterize the information about a prefix ensemble needed to preserve the average error under all continuations. We then apply the characterization to independent letters and analyze how correlations affect the resulting summaries.

\subsection{Linear summaries preserving average loss}\label{app:signed}
We characterize the linear information needed to preserve the average loss under every continuation. Fix a Boolean specification $g$ and a probability law $\mu$ on words of a fixed length, allowing correlations between letters.

The monitor reads each letter once and may use a separate unitary for
each step and letter. At a proper, nonterminal cut write $x,z$ for the
prefix and suffix. Factor the real matrix
\[
 H(x,z)=\mu(xz)(1-2g(xz))=(LR)(x,z),\qquad r=\operatorname{rank}H,
\]
with $r$ columns in $L$. For prefix densities $\rho_x$ form the $r$
Hermitian matrices
\[
 S_i(\rho)=\sum_x L(x,i)\rho_x .
\]
The matrices need not be positive. They are verifier data only.

\begin{proposition}\label{prop:signed}
In dimension $D\ge2$ (local dimension notation), fix a terminal acceptance rank
$1\le b<D$. Two families of normalized prefix densities give equal
average error for every common continuation of rank $b$ if and only
if their $S_i$ agree. Among summaries consisting of fixed real scalar
linear combinations of the densities with Hermitian outputs, $r$ matrices are necessary
to guarantee this equivalence for arbitrary input families, even
families of pure states. This last claim allows freely specified
families at the cut, without requiring a common past implementation.
\end{proposition}
\begin{proof}
Set $\Delta_z=\sum_x H(x,z)(\rho_x-\sigma_x)$, which has trace zero.
A suffix product $U_z$ and terminal projector $E$ give error difference
\[
 \sum_z\operatorname{tr}(E U_z\Delta_z U_z^\dagger).
\]
Hence matching summaries suffice. For necessity isolate one suffix
$z_0$. Use identity for all letters along $z_0$, and independent uniform
cyclic permutations of the computational basis for all other
time--letter pairs. Choose $E$ diagonal of rank $b$ and first conjugate
the states by any common unitary, folded into the first suffix step.
For $z\ne z_0$ at least one independent permutation makes the expected
contribution $b\operatorname{tr}(\Delta_z)/D=0$. Each fixed draw gives
a legal deterministic continuation. Aligning the largest $b$ eigenvectors
of $\Delta_{z_0}$ with $E$ therefore tests the sum of its top $b$
eigenvalues. A nonzero traceless Hermitian matrix has strictly positive
sum there. All $\Delta_z$ must vanish, equivalently all summaries agree
by full row rank of $R$.

With fewer than $r$ scalar weight vectors choose a real vector $v$
annihilated by them but with $v^\top H\ne0$. Rescale to $|v_x|\le1$.
On two axes choose the states with components
$(\sqrt{(1+v_x)/2},\sqrt{(1-v_x)/2})$ and their swaps.
Their density differences are $v_x\operatorname{diag}(1,-1)$.
The proposed summaries coincide but some continuation distinguishes
the families. This proves the restricted minimality claim.
\end{proof}

\paragraph{Composition and quantitative control.}
Write $\kappa_b(A)$ for the sum of the largest $b$ eigenvalues of a
traceless Hermitian matrix. For the largest \emph{signed} change $J$
over all such continuations, the proof gives
\[
 \max_z\kappa_b(\Delta_z)\ \le\ J\ \le\
 \sum_z\kappa_b(\Delta_z)\ \le\frac12\sum_z\|\Delta_z\|_1 .
\]
Here $\|\cdot\|_1$ is trace norm. The last expression also bounds
absolute change, even for an arbitrary binary effect. A convenient
upper bound, avoiding suffix enumeration, is
$\sum_i\|R_{i,:}\|_1\|S_i(\rho)-S_i(\sigma)\|_1/2$.

Divide a trajectory into contiguous blocks, each with a common unitary
on every step and letter inside it. Require the first block to start
from a single fixed input state and the last to use one terminal
measurement. At each join allow one common basis change $V$,
absorbed into the next updates, comparing $V\rho_xV^\dagger$ on the
left with the proposed $\sigma_x$ on the right. Insert blocks from
right to left. Each replacement faces an actual suffix program, so
the change in error is at most the displayed absolute bound for
that join. Add these bounds. In particular exact matches reproduce
the last block's average price. Conversely a real program supplies
all the blocks. Thus the achievable minimum in Q is recovered by
matching summaries with a consistent choice of blocks. Independent
existence of a different pair of blocks for each join would not suffice.
This argument preserves neither a prescribed word table nor D's
per-word determinism in general.

\paragraph{Application to independent input letters.}
For independent full-support letters the rank is at most the number
of Boolean residuals, since a row is a prefix probability times the
signed residual weighted by the common suffix law. In strong until,
the two settled signs are opposites and pending has a nonconstant
residual. Exactly two summaries suffice at every internal cut:
the probability-weighted rejected density sum minus the accepted
one, and the probability-weighted pending sum. Thus one can recover
the optimal average loss even with separate one-step checks by
sharing these two matrices in a common frame. A change of basis must
be the same for both. For U1 or U2 at cuts $t=2,\ldots,7$, take the
left part of a witness omitting $t+1$ and the right part of one
omitting $t$, for any common affordable table in dimension 16.
For \emph{every} alignment the sum of the two trace-norm
discrepancies divided by two exceeds $.4185 C-\epsilon$, by
Theorem~\ref{main}. The two deficits exceed 1.6658 and 3.5179 ppm,
respectively. Both bounds quantify the mismatch between witnesses under a common alignment.

\paragraph{An exact mismatch for the displayed constructions.}
For these particular left and right witnesses of Appendix~\ref{app:links},
the best sum of half trace norms is $w_1-\prod_{i=1}^t w_i$.
The left settled matrix has positive eigenvalues equal
to first-rejection masses by step, and negative ones equal to
negated first-acceptance masses. The right has each sign collapsed
to its total. The respective largest masses occur on step one.
Pairing sorted spectra minimizes trace distance. To see this for
Hermitian $A,B$, use $A\preceq B+(A-B)_+$ and eigenvalue monotonicity.
The sum of positive sorted eigenvalue differences is at most
$\operatorname{tr}(A-B)_+$, and similarly in reverse.
Matching the eigenbases attains both bounds and the pending axes
can coincide in the zero spaces. The residual cost is exactly the
mass settling on steps two through $t$, e.g., $.1875$ and $.217959$
at cut two. This quantity measures the distance between the two witnesses. A second
integer replay used the product distribution on the four axes,
matching all $7\cdot4^9$ time--word pairs.

\paragraph{Dependence on source correlations.}
A source with $s$ hidden states carrying all prefix--suffix dependence
multiplies the residual count bound by at most $s$, by conditioning
on the boundary state. Arbitrary correlation can be expensive. For
equal-length binary halves and constant label zero, a positive mixture
of the uniform law and a uniform copy $z=x$ has full cut rank if
both mixing weights are positive. Always rejecting still solves that
task in one dimension. Interface rank is neither a lower bound on
monitor width nor a statement about the best algorithm for one fixed
continuation. The rank factorization and linear-state propagation are
standard operations in weighted automata and tensor trains~\cite{liwa}. In contrast to ranks of acceptance series under bounded words and shared generators~\cite[Prop.~2.3]{zhao}, here the matrix is fixed by the specification and source, before choosing any program. The
additional point is that actual time-dependent suffix unitaries
already distinguish every nonzero signed difference.

\paragraph{Test of the interface.}
For example take pending and rejected first letters each of mass
$r$, with the two accepting letters of mass $1/2-r$ each. Map
pending to axis zero, the two accepting letters to different axes
of a plane and rejection to either axis. The two signed summaries
are individually unitarily equivalent across choices. The trace of
their product differs by $r^2$, so no common alignment exists.
Identity updates and accepting axis one give a loss difference $r$.

We propagated terminal sign observables backward, doubling each update and computing modulo $Z^8+1$ for $Z=\exp(i\pi/8)$. For independent strong-until inputs, the two settled observables are negatives of each other, so one settled observable and the pending observable suffice. After removing positive row and column factors, the rational rank of the residual sign matrix at every internal cut is 2 for strong until and 3 and 5 for the two GFand tasks. All 80 losses agree exactly with forward propagation, including four budget violations.

\paragraph{Equal interface rank and different feasibility decisions.}
Under $P_s$ (Appendix~\ref{app:interaction}), the signed matrix at cut eight has rank two. Only the acceptance class of the final letter matters. A settled accepting row is constant, whereas the pending row changes sign.

Consider two 16-axis programs that reject histories pending after step eight. On letter $0$ at step eight, the second also swaps $R_7$ and $R_8$, exchanging the axes of rejected prefixes $W^6RR$ and $W^7R$. Both prefixes have mass $C$, so the summaries under independence coincide. The signed columns of $H$ assign them opposite perturbations.

On a final accepting letter, both programs rotate $(R_8,A_8)$ by $\left(\begin{smallmatrix}7&-1\\1&7\end{smallmatrix}\right)/\sqrt{50}$ and measure the accepting subspace. The rotation reduces the pending error by a fraction $1/50$ and adds $C/50$ on $A_8$. On $R_8$, the mass of the rejected prefix with an accepting completion changes from $C(1+s)/2$ to $C(1-s)/2$. The errors $C[(1-s)/2+(1+s)/50]$ and $C[(1-s)/2+1/50]$ both equal $17.43225\ldots$ ppm at $s=0$. At $s=9/20$, they straddle the ten-ppm budget at $10.191162$ and $9.889450$ ppm, respectively.

\end{document}